\documentclass[%
reprint,
nobibnotes,
amsmath,amssymb,
aps,
prl
]{revtex4-2}

\usepackage{graphicx}
\usepackage{bm}
\usepackage{booktabs}
\usepackage{amsthm}
\usepackage[colorlinks=true,linkcolor=blue,anchorcolor=blue,citecolor=blue,urlcolor=blue]{hyperref}

\theoremstyle{plain}
\newtheorem{theorem}{Theorem}[section]
\newtheorem{lemma}[theorem]{Lemma}
\newtheorem{proposition}[theorem]{Proposition}

\theoremstyle{definition}
\newtheorem{definition}[theorem]{Definition}
\newtheorem{assumption}{Assumption}[section]
\theoremstyle{remark}
\newtheorem{remark}[theorem]{Remark}

\newcommand{\Tr}{\operatorname{Tr}}
\newcommand{\ad}{a^{\dagger}}
\newcommand{\ket}[1]{|#1\rangle}
\newcommand{\bra}[1]{\langle #1|}
\newcommand{\av}[1]{\langle #1\rangle}
\newcommand{\dd}{\mathrm{d}}
\newcommand{\nbar}{\bar n}
\newcommand{\Nc}{N_{\mathrm{c}}}
\newcommand{\Nh}{N_{\mathrm{h}}}
\newcommand{\Nmax}{N_{\max}}
\newcommand{\Sset}{\mathbf{S}}
\newcommand{\Gmap}{\mathcal{G}}
\newcommand{\Zmap}{\mathcal{Z}}
\newcommand{\Psuc}{P_{\mathrm{succ}}}
\newcommand{\dEC}{\delta_{\mathrm{EC}}}
\newcommand{\PLOB}{K_{\mathrm{PLOB}}}
\newcommand{\Kcorr}{K_{\mathrm{corr}}}
\newcommand{\proj}{\Pi}
\newcommand{\Eset}{\mathbb{E}}

\makeatletter
\renewcommand*\l@section[2]{\vspace{1.5pt}\@dottedtocline{1}{0em}{2.8em}{#1}{#2}}
\renewcommand*\l@subsection{\@dottedtocline{2}{1.1em}{2.4em}}
\renewcommand*\l@subsubsection{\@dottedtocline{3}{3.0em}{2.8em}}
\makeatother

\begin{document}
	\title{Twin-Field Quantum Key Distribution using Gaussian-Modulated Coherent States
	}
	
	\author{Mingze Wu$^{1}$}
	\author{Jiale Mi$^{1}$}
	\author{Junhui Li$^{1}$}
	\author{Song Yu$^{1}$}
	\author{Bingjie Xu$^{2}$}
	\email{xbjpku@163.com}
	\author{Yichen Zhang$^{1,3}$}
	\email{zhangyc@bupt.edu.cn}
	\affiliation {$^{1}$State Key Laboratory of Information Photonics and Optical Communications, School of Electronic Engineering, Beijing University of Posts and Telecommunications, Beijing 100876, China\\
		$^{2}$National Key Laboratory of Security Communication, Institute of Southwestern Communication, Chengdu 610041, China\\
		$^{3}$Beijing Key Laboratory of Optical Quantum Information Network, Beijing University of Posts and Telecommunications, Beijing 100876, China
	}

	\date{\today}

	\begin{abstract}
		Twin-field quantum key distribution replaces the linear loss scaling of direct transmission with a square-root law by interfering two phase-coherent signals at an untrusted relay, but all demonstrations so far have encoded the key in discrete variables. We show that this advantage persists with Gaussian-modulated coherent states: both users send independent Gaussian-modulated coherent states to an untrusted relay, which announces the click pattern; only single clicks are retained, and a public shift merges the two users' phase sectors into one key string. Asymptotic and composable security against collective attacks is established from measured moments via entanglement-based equivalence, dimension reduction, and semidefinite programming. Simulations show that secret-key rates exceed the repeaterless bound at distances beyond 300 km. These results demonstrate that the twin-field advantage extends to continuous-variable quantum cryptography.

	\end{abstract}

	\maketitle

	\textit{Introduction}--- Quantum key distribution (QKD) allows two distant users to share a secret key whose security is based on the fundamental principles of quantum mechanics \cite{1984Quantum,pirandola2020advances,xu2020secure,portmann2022security}. According to the encoding dimension of the information, QKD protocols are classified into discrete-variable (DV) QKD and continuous-variable (CV) QKD \cite{grosshans2002continuous,zhang2024continuous,usenko2025continuous}. Regardless of the encoding used, the secret-key capacity of a repeaterless link is subject to a fundamental limit: for a link with transmissivity $\eta$, the secret-key capacity is upper bounded by $-\log_2(1-\eta)$, known as the PLOB bound \cite{pirandola2017fundamental}. Because $\eta$ decays exponentially with distance, direct-transmission QKD is limited to a few hundred kilometres. Overcoming this limit requires an architecture that halves the effective loss, such as a quantum repeater or an untrusted relay that measures in the middle.
	
	Twin-field (TF) QKD realizes this architecture \cite{lucamarini2018overcoming}. Alice and Bob send phase-coherent signals to an untrusted relay, which interferes them on a balanced beam splitter and announces only the measurement outcome pattern. Because the amplitudes add before detection, the interference, and therefore the key rate, scales as $\sqrt{\eta}$ rather than $\eta$, halving the loss exponent. Various encodings and security proofs have been developed for TF-QKD \cite{ma2018phase,wang2018twin,cui2019twin,curty2019simple,yu2019sending,hu2019sending,xu2020sending,curras2021tight}, and experiments have now reached distances of hundreds of kilometres \cite{liu2019experimental,chen2020sending,zhong2021proof,chen2021twin,liu2021field,clivati2022coherent,wang2022twin,li2023twin,zhou2023twin,liu2023experimental,du2024twin,zheng2026large,li2026free,yuan2026twin}. However, all these schemes are discrete-variable, so whether continuous-variable schemes are feasible is a natural question.
	
	In this Letter, building on the CV-TF-QKD protocol recently introduced in Ref.~\cite{ishihara2026digital}, we further perform dimension reduction and composable security analysis that do not assume a Gaussian channel, and show that the twin-field advantage persists under Gaussian modulation. Alice and Bob independently prepare Gaussian-modulated coherent states and send them to an untrusted relay, where they are mixed on a balanced beam splitter. The relay records two on-off outcomes, and only single-click patterns are retained. Each user bins the modulation phase into $m$ sectors, and a public shift of $m/2$ in Bob's symbol merges the two patterns into a single key string; all remaining events are discarded. 
	
	Inspired by discrete-modulated CV-QKD \cite{coles2016numerical,lin2019,upadhyaya2021dimension,kanitschar2023finite}, the security analysis of the protocol is established in three steps. The first is an entanglement-based equivalence in which each preparation is a heterodyne measurement of a two-mode squeezed vacuum, leaving a conditional state that is the difference of two Gaussians. The second is a dimension reduction with a certified tail bound, which confines the state to a truncated Fock subspace and turns the rate into a semidefinite programming (SDP) constrained by statistical moments, solved by Frank–Wolfe iteration with an explicit optimality certificate \cite{winick2018reliable}. The third is a finite-size extension in which the same program is rerun on confidence intervals with smoothing and parameter-estimation corrections. The bound is composable against collective attacks and assumes no channel model.
	
	Simulations show that, in both the asymptotic and finite-size regimes, the secret-key rate can exceed the PLOB bound over distances of hundreds of kilometres. This advantage is conditional on the excess-noise level and, in the finite-size regime, requires a large number of pulses, with post-selection limiting the usable click rate. These results demonstrate that the twin-field advantage can be extended to Gaussian-modulated continuous-variable quantum cryptography. The protocol retains some of the practical advantages of CV-QKD by using coherent-state sources and room-temperature detectors operated in on-off mode. Neither party requires a single-photon source, squeezing, or quantum memory.
	
	\begin{figure*}[t]
		\centering
		\includegraphics[width=16cm]{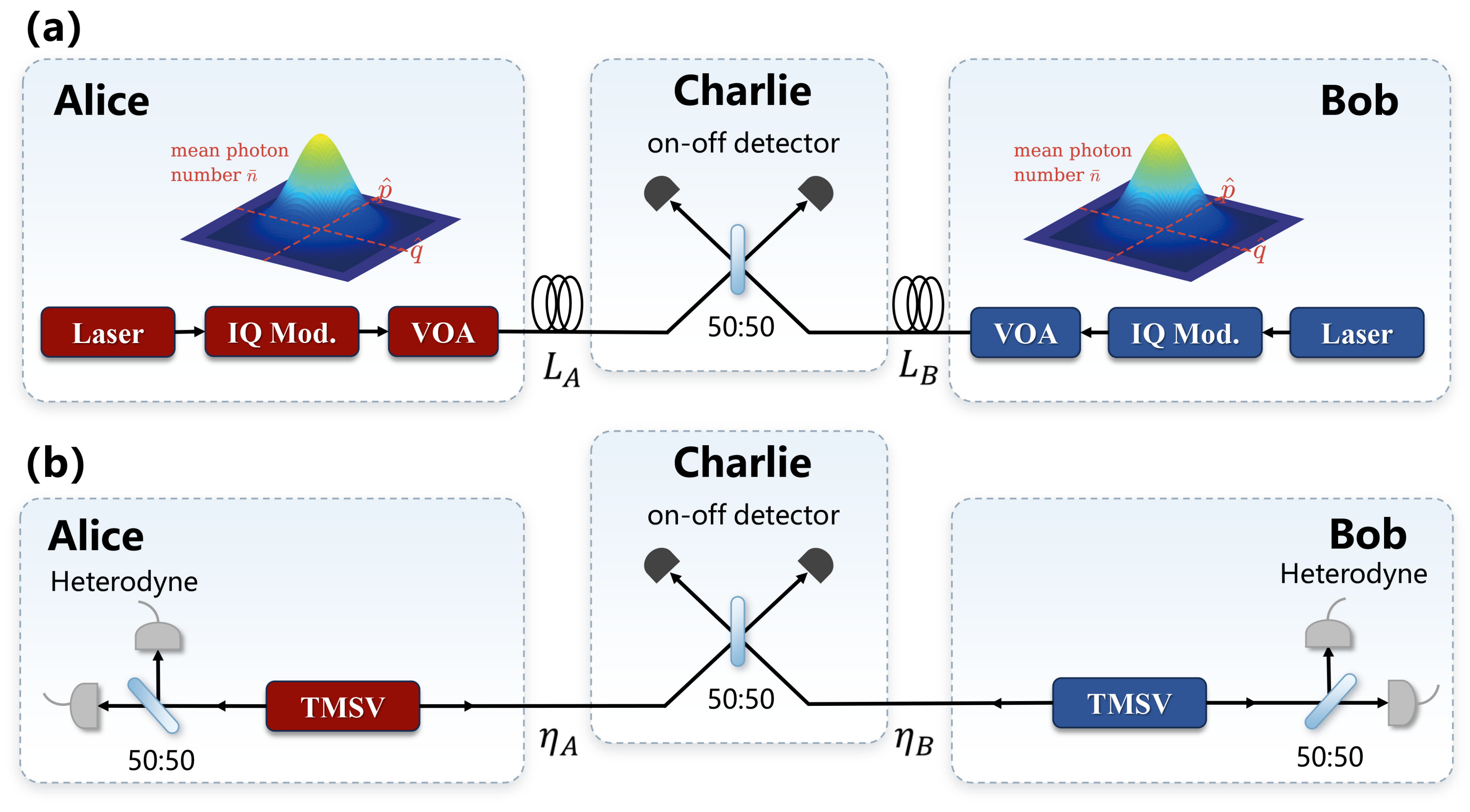}
		\caption{Schematic of the CV-TF-QKD protocol. (a) Prepare-and-measure protocol. IQ Mod., IQ modulator; VOA, variable optical attenuator. Alice and Bob independently draw complex Gaussian amplitudes and prepare coherent states with mean photon number $\bar n$, then send them through quantum channels with transmissivity $\eta_A$ and $\eta_B$ to an untrusted relay, Charlie. Charlie mixes the two modes on a 50:50 beam splitter, records the two outputs with on-off detectors, and announces which one fired. Alice and Bob distill the key from the single-click events; no-click and double-click events are discarded. (b) Entanglement-based protocol. Alice and Bob each prepare a two-mode squeezed vacuum (TMSV) and perform a heterodyne measurement on one mode. The remainder of the protocol follows the PM scheme unchanged.}
		\label{protocol}
	\end{figure*}

	\textit{Protocol}---The prepare-and-measure (PM) protocol as shown in Fig. \ref{protocol} runs in the following steps.

	\emph{Step 1 (Preparation).} Alice and Bob independently prepare Gaussian-modulated coherent states $|\alpha\rangle$ and $|\beta\rangle$ with zero-mean complex Gaussian amplitudes and mean photon number $\bar n$, each keeping a record of its own phase.
	
	\emph{Step 2 (Transmission).} The states are sent to Charlie, an untrusted relay, through arbitrary quantum channels characterized by transmissivities $\eta_A$ and $\eta_B$.
	
	\emph{Step 3 (Interference).} Charlie mixes the two fields on a balanced beam splitter, records the two outputs with on-off detectors, and announces one of the four patterns $10$, $01$, $11$, $00$. With $A=\sqrt{\eta_A}\alpha$ and $B=\sqrt{\eta_B}\beta$ the amplitudes that reach him, the mean photon numbers in the outputs are $\langle\hat n_c\rangle=|A+B|^2/2$ and $\langle\hat n_d\rangle=|A-B|^2/2$, so the pattern reveals the sign of $\cos\Delta\phi$, with $\Delta\phi=\arg\alpha-\arg\beta$: the $c$ output is bright for $\Delta\phi\simeq0$ and the $d$ output for $\Delta\phi\simeq\pi$.
	
	\emph{Step 4 (Post-selection).} Only the single-click patterns $10$ and $01$ are kept. The no-click pattern $00$ is discarded because it is strictly independent of $\Delta\phi$, and $11$ because it is dominated by multiphoton components and dark counts. A click needs one photon at the node, so the success probability is first order in the two arm transmissivities, $P_{\rm succ}\simeq\eta_c(\eta_A+\eta_B)\bar n$.
	
\begin{figure}[t]
		\centering
		\includegraphics[width=6.5cm]{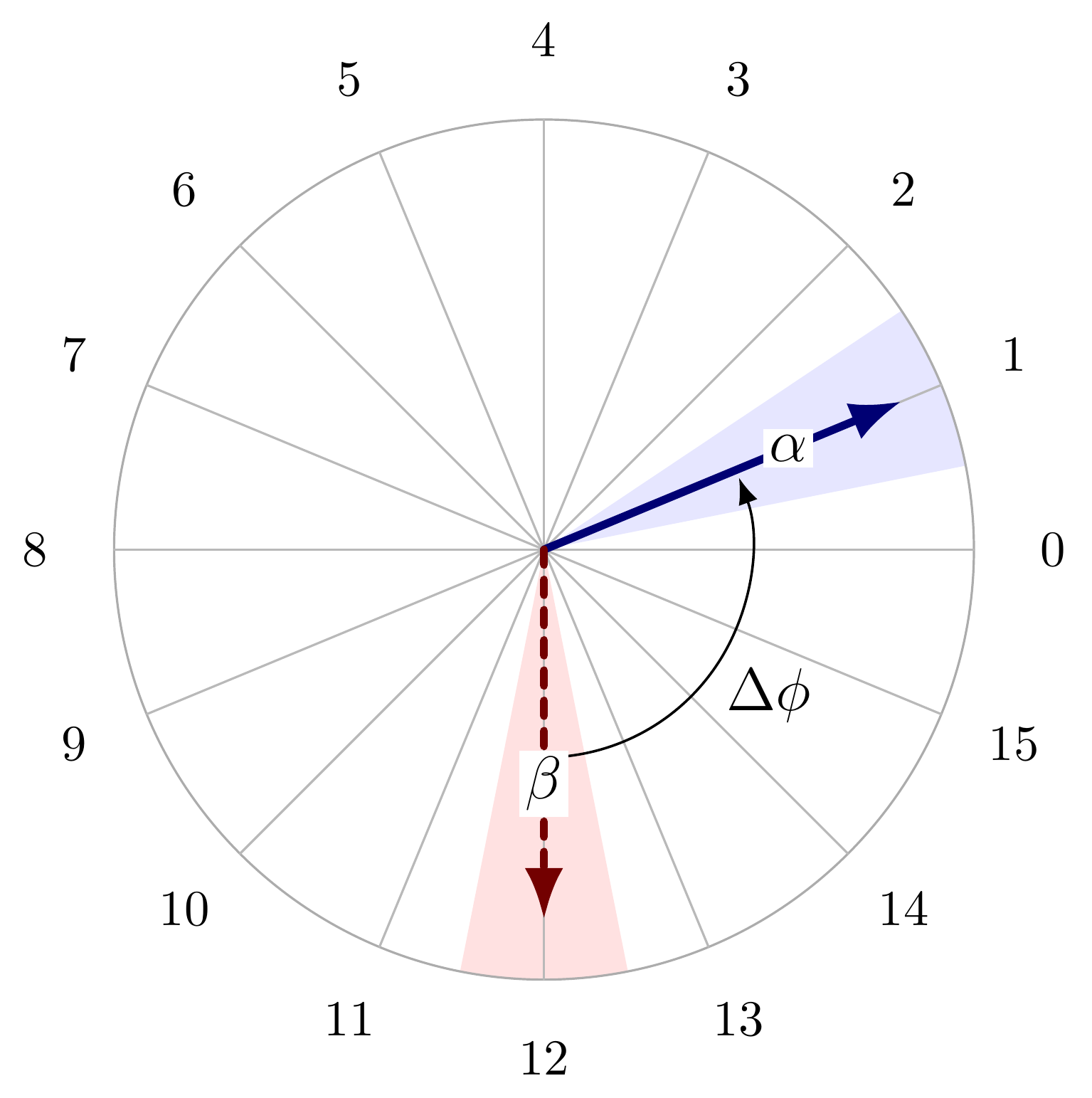}
		\caption{Key mapping divides the phase into \(m=16\) equal sectors of width \(2\pi/m\). The \(j\)-th sector covers the range from \(\frac{2j-1}{m}\pi\) to \(\frac{2j+1}{m}\pi\). Alice and Bob encode their symbols as \(X=\lfloor m\arg\alpha/(2\pi)\rfloor\) and \(Y\), respectively. In this example, \(\alpha\) falls in sector 1 and \(\beta\) in sector 12. Because patterns \(01\) and \(10\) predict opposite phase relations, Bob applies a public shift of \(m/2\) to his classical symbol for pattern \(01\) and leaves it unchanged for \(10\). Patterns \(00\) and \(11\) are discarded. This shift aligns the phase reference for all retained events and merges them into a single key string.}
		\label{map}
	\end{figure}

	\emph{Step 5 (Key map).} Each user bins its own modulation phase into one of $m$ sectors of width $2\pi/m$ and takes the sector index as its symbol, $X=\lfloor m\arg\alpha/2\pi\rfloor$ for Alice and $Y$ for Bob. We set $m=16$ in this work as shown in Fig. \ref{map}.  
	
	\emph{Step 6 (Frame alignment).} The two single-click patterns predict opposite phase relations, so for pattern $01$ Bob shifts his symbol by $m/2$, $Y\to(Y+m/2)\bmod m$, and for pattern $10$ he leaves it unchanged. After this public shift every retained event refers to the same relative phase and the symbols form one key string. The shift acts on classical data and carries no secret, and since the modulation and the dark counts are phase independent the symbols are uniform.
	
	\emph{Step 7 (Error correction and privacy amplification).} The users reconcile their symbol strings and apply privacy amplification with a two-universal hash.

	\textit{Entanglement-based equivalence and conditional state}---Replace each prepared state by one mode of a two-mode squeezed vacuum (TMSV) of mean photon number $\bar n$, retaining the other mode. A heterodyne measurement on the retained mode, yielding outcome $\beta$, leaves the signal mode in the coherent state $\lvert g\beta^*\rangle$, where $g=\sqrt{\bar n/(\bar n+1)}$. The heterodyne outcome distribution makes $g\beta^*$ Gaussian with variance $\bar n$, exactly matching the modulation distribution. The two protocols are therefore statistically indistinguishable.
	
	Charlie's detectors answer whether light was detected. Each is characterized by a detection efficiency $\eta_c$ and a dark-count probability $p_{\rm DC}$ per pulse, and is modeled as an ideal threshold detector preceded by a loss of transmissivity $\eta_c$. Its no-click operator on the incoming mode is
	\begin{equation}\label{eq:noclick}
		\hat N=(1-p_{\rm DC})(1-\eta_c)^{\hat n},
	\end{equation}
	where the first factor represents the absence of a dark count and the second the absence of a photon. For a weak coherent state of mean photon number $\mu$, the click probability is $\eta_c\mu+p_{\rm DC}$, so that a click signals at most one photon provided that $p_{\rm DC}\ll\eta_c\mu\ll1$. A dark count can fire on an otherwise empty pulse. Such events add to the success probability but carry no phase information, and they enter the analysis only through the vacuum probabilities below. Because both arms carry the same detector loss, $\eta_c$ can be commuted through the 50:50 beam splitter and absorbed into the arms. The identity is exact and state independent: an attenuator of transmissivity $\eta_c$ on each output port leaves the same joint state of the two outputs as an attenuator of the same transmissivity on each input port, because the two added vacuum modes recombine at the beam splitter into a pair of vacuum modes. This is bookkeeping that spares us from carrying a separate loss in front of each detector, and it leaves the statistics of the clicks unchanged. 
	
	The four modes $(A, B, c, d)$ are in some state $\rho_{ABcd}$ fixed by the users' sources, the two links, and the beam splitter of the relay; that state need not be Gaussian, and its Gaussianity is nowhere assumed below. The retained event, $c$ clicking and $d$ not, is described by the POVM element $(\hat I-\hat N_c)\otimes\hat N_d=\hat N_d-\hat N_c\hat N_d$, and conditioning on it is a map on $\rho_{ABcd}$ alone. Projecting $d$ onto vacuum leaves the operator $\varrho_d=\langle 0|_d\,\rho_{ABcd}|0\rangle_d$ on $AB$, and projecting both modes onto vacuum leaves $\varrho_{cd}=\langle 00|_{cd}\rho_{ABcd}|00\rangle_{cd}$, so that
	\begin{equation}\label{rhoAB}
		\rho_{AB}=\frac{(1-p_{\rm DC})\varrho_d-(1-p_{\rm DC})^2\varrho_{cd}}{P_{10}},
	\end{equation}
	with $P_{10}=(1-p_{\rm DC})\operatorname{Tr}\varrho_d-(1-p_{\rm DC})^2\operatorname{Tr}\varrho_{cd}$ and $P_{\rm succ}=2P_{10}$. The normalised conditional states are $\sigma_d=\varrho_d/w_d$ and $\sigma_{cd}=\varrho_{cd}/w_{cd}$, with the vacuum weights $w_d=\operatorname{Tr}\varrho_d$ and $w_{cd}=\operatorname{Tr}\varrho_{cd}$.
	Eq. (\ref{rhoAB}) is the technical heart of the protocol. The operator is a legitimate state, $\rho_{AB}\succeq0$, because it is the state conditioned on a real click. The difference form, however, means that neither its entropy nor the size of the Fock space it occupies can be read directly from the modulation. The click acts as a weak photon subtraction. It depletes the vacuum component of the relay modes and, because these modes are perfectly correlated with the retained ones, leaves $AB$ with an effective photon number of order unity rather than of order $\bar n$. The probability is small, since $P_{\rm succ}$ is first order in the mean detected photon number $\mu$ but the state it selects is qualitatively different from the one that was sent. Its entropy must therefore be optimised over the full set of states compatible with the data, not over a Gaussian family.
	
	\textit{Asymptotic security}---Based on the Devetak-Winter formula \cite{devetak2005distillation}, the asymptotic key rate can be rewritten as \cite{lin2019}
	\begin{equation}
		K=P_{\rm succ}\Bigl[\min_{\rho\in\mathcal{S}_\infty}D\bigl(\mathcal{G}(\rho)\,\big\Vert\,\mathcal{Z}\mathcal{G}(\rho)\bigr)-\delta_{\rm EC}\Bigr],
		\label{eq:rate}
	\end{equation}
	with \(P_{\rm succ}\) the success probability, \(\mathcal{S}_\infty\) the set of states compatible with the measured data, and \(\delta_{\rm EC}\) the classical reconciliation cost. The map \(\mathcal{G}\) is an isometry defined by the single Kraus operator
	\begin{equation}
		K=\sum_{j=0}^{m-1}|j\rangle_R\otimes I_A\otimes\sqrt{R_j},
		\label{eq:keymap}
	\end{equation}
	such that \(\mathcal{G}(\rho)=K\rho K^\dagger\). Here, \(R_j\) is the region operator describing the coarse-graining of Bob's heterodyne outcome into \(m\) regions as shown in Fig. \ref{map},
	\begin{equation}
		R_j = \frac{1}{\pi} \int_{0}^{\infty} \gamma \, \mathrm{d}\gamma \int_{\theta_j}^{\theta_j+2\pi/m} \mathrm{d}\theta \, |\gamma e^{i\theta}\rangle\langle\gamma e^{i\theta}|,
		\label{R}
	\end{equation}
	with $\theta_j = \frac{(2j - 1)\pi}{m}$. Finally, the map \(\mathcal{Z}\) dephases the key register according to
	\begin{equation}
		\mathcal{Z}(\sigma) = \sum_{j=0}^{m-1} Z_j \sigma Z_j, \qquad Z_j = |j\rangle\langle j|_R \otimes I_A \otimes I_B.
		\label{eq:Z}
	\end{equation}
	
	Since the relative entropy is jointly convex and $\mathcal{G}$ and $\mathcal{Z}$ are completely positive, the objective function in Eq.~\eqref{eq:rate} is convex in \(\rho\), so the minimum is global. The feasible set is fixed by the nine operators $\{\hat I,\hat q,\hat p,\hat q^2,\hat p^2,$ $\hat Q_{(2,1)},\hat P_{(2,1)},\hat Q_{(3,2)},\hat P_{(3,2)}\}$, with
	\begin{gather*}
		\hat Q_{(m,n)}=(\hat a^\dagger)^m\hat a^n+(\hat a^\dagger)^n\hat a^m,\\
		\hat P_{(m,n)}=i\big[(\hat a^\dagger)^m\hat a^n-(\hat a^\dagger)^n\hat a^m\big],
	\end{gather*}
	which yield the \(81\) joint moments $\gamma_{ij}=\operatorname{Tr}[\rho(\hat O_i\otimes\hat O_j)]$, so that
	\begin{equation}
		\mathcal{S}_\infty=\left\{\rho\succeq0:\ \operatorname{Tr}\rho=1,\ \operatorname{Tr}[\rho(\hat O_i\otimes\hat O_j)]=\gamma_{ij}\right\}
		\label{eq:feasible}
	\end{equation}
	for $i,j=1,\dots,9$.
	Each $\gamma_{ij}$ is the expectation of the antinormal symbol of $\hat O_i\otimes\hat O_j$ under the joint \(Q\) function of the heterodyne data, hence a sample average of recorded outcomes. The nine operators are chosen so that their moments are directly accessible with heterodyne detection and together constrain the first two moments of the state. Nothing in Eqs.~\eqref{eq:rate} and~\eqref{eq:feasible} refers to a channel model. The moments are the only interface between the experiment and the proof, and $\mathcal{S}_\infty$ contains every state that reproduces them.
	
	\textit{Dimension reduction}---Since the optimization problem is defined in an infinite-dimensional Fock space, it cannot be solved directly by numerical means. As we want to avoid relying on a non-rigorous photon number cutoff assumption, dimension reduction is necessary. We remove the cutoff by letting \(\Pi\) project onto \(\mathrm{span}\{|n_A,n_B\rangle \text{ with } n_A,n_B \le N_{\mathrm c}\}\) and \(\bar{\Pi}=I-\Pi\). 
	
	Dimension reduction replaces the cutoff with a tail bound \(W\ge\max_{\rho\in\mathcal{S}_\infty}\operatorname{Tr}[\rho\bar{\Pi}]\), a finite-dimensional relaxation \(\mathcal{S}_{N_{\mathrm c}}\) that contains the projected feasible set, and the continuity of the conditional entropy,
	\begin{equation}
		\Delta(W)=s\log_2 m+(1+s)\,h\!\left(\frac{s}{1+s}\right),
		\label{eq:delta}
	\end{equation}
	with \(s=\sqrt{2W-W^2}\) and \(h\) the binary entropy. Then, for \(\rho_{N_{\mathrm c}}=\arg\min_{\mathcal{S}_{N_{\mathrm c}}}f\),
	\begin{equation}
		K_{\rm corr}=P_{\rm succ}\bigl[f(\rho_{N_{\mathrm c}})-\Delta(W)-\delta_{\rm EC}\bigr]\le K .
		\label{eq:Kcorr}
	\end{equation}
	The finite-dimensional problem uses the 81 quadrature moments plus 12 local moments \(\langle\hat n_A^k\rangle,\langle\hat n_B^k\rangle\) (\(k\le6\)), which are diagonal in the Fock basis and hence relaxed by \(W\) directly. Noncommuting moments cannot be handled in this way. For each normalized \(\Gamma_i\), the block bound
	\begin{equation}
		\begin{aligned}
			&\bigl|\operatorname{Tr}(\rho\Gamma_i)-\operatorname{Tr}(\rho\Pi\Gamma_i\Pi)\bigr|\\
			&\quad\le2\|\Pi\Gamma_i\bar{\Pi}\|_\infty\sqrt W
			+\|\bar{\Pi}\Gamma_i\bar{\Pi}\|_\infty W
		\end{aligned}
		\label{eq:block}
	\end{equation}
	supplies the relaxation \(\epsilon_i\) used in the strict version. The tail bound itself is estimated by an SDP that maximizes \(\operatorname{Tr}[\rho\bar{\Pi}_{N_{\mathrm c}}]\) over the \(81+12\) moments in an auxiliary space \(N_{\rm max}=15\), plus a sixth order Markov residual \((\langle\hat n_A^6\rangle+\langle\hat n_B^6\rangle)/(N_{\rm max}+1)^6\) that controls the neglected high photon population.

	\textit{Composable security}---Following the composable finite-size framework of Ref.~\cite{renner2008security,kanitschar2023finite}, we split the total error into a correctness part \(\varepsilon_{\mathrm{cor}}=\varepsilon_{\mathrm{EC}}\) and a secrecy part
	\begin{equation}
		\varepsilon_{\mathrm{sec}}=\max\Bigl\{\tfrac12\varepsilon_{\mathrm{PA}}
		+\bar\varepsilon,\ \varepsilon_{\mathrm{PE}}+\varepsilon_{\mathrm{AT}}
		+\varepsilon_W\Bigr\},
		\label{eq:eps}
	\end{equation}
	where \(\varepsilon_{\mathrm{EC}}\) bounds the probability of an error-correction failure, \(\varepsilon_{\mathrm{PA}}\) is the privacy-amplification error, \(\bar\varepsilon\) is the AEP smoothing parameter, \(\varepsilon_{\mathrm{PE}}\) and \(\varepsilon_{\mathrm{AT}}\) are the failure probabilities of parameter estimation and the acceptance test, respectively, and \(\varepsilon_W\) bounds the failure of the tail-weight estimate. 
	
	With \(n_{\mathrm{key}}=(1-r_{\mathrm{pe}})P_{\mathrm{succ}}N\) and \(n_{\mathrm{pe}}=r_{\mathrm{pe}}P_{\mathrm{succ}}N\), the finite-size key length is bounded by
	\begin{equation}
		\begin{aligned}
			\ell\le{}&n_{\mathrm{key}}\bigl[S_{\min}(\varepsilon_{\mathrm{PE}})
			-\Delta(W_\varepsilon)-\delta_{\mathrm{AEP}}(\bar\varepsilon)\bigr]\\
			&-\mathrm{leak}_{\mathrm{EC}}-2\log_2\frac{1}{\varepsilon_{\mathrm{PA}}},
		\end{aligned}
		\label{eq:keylength}
	\end{equation}
	where \(N\) is the total number of sent pulses, \(r_{\mathrm{pe}}\) is the fraction of successful events allocated for parameter estimation, \(n_{\mathrm{key}}\) and \(n_{\mathrm{pe}}\) are the numbers of events used for key generation and parameter estimation respectively, \(S_{\min}(\varepsilon_{\mathrm{PE}})\) is the smooth min-entropy of Bob's string conditioned on Eve's information, \(\Delta(W_\varepsilon)\) is the dimension-reduction correction depending on the tail bound \(W_\varepsilon\), \(\delta_{\mathrm{AEP}}(\bar\varepsilon)\) is the finite-size correction from the asymptotic equipartition property, and \(\mathrm{leak}_{\mathrm{EC}}=n_{\mathrm{key}}\delta_{\mathrm{EC}}\) is the classical information leaked during reconciliation with \(\delta_{\mathrm{EC}}\) being the leakage per symbol.
	
	The smooth min-entropy satisfies \(S_{\min}(\varepsilon_{\mathrm{PE}})=\min_{\rho\in\mathcal{S}_\varepsilon}D\bigl(\mathcal{G}(\rho)\,\big\Vert\,\mathcal{Z}\mathcal{G}(\rho)\bigr)\le\min_{\rho\in\mathcal{S}_\infty}D\bigl(\mathcal{G}(\rho)\,\big\Vert\,\mathcal{Z}\mathcal{G}(\rho)\bigr)\), evaluated over the finite-size feasible set \(\mathcal{S}_\varepsilon\). This set is obtained by replacing the exact moments with their confidence intervals \(|\operatorname{Tr}(\rho\Gamma_i)-\hat\gamma_i|\le t_i\), where \(\hat\gamma_i\) is the estimated moment, and adding the constraint \(W\le W_\varepsilon\). The AEP correction is
	\begin{equation}
		\delta_{\mathrm{AEP}}(\bar\varepsilon)
		=2\log_2(m+3)\sqrt{\frac{\log_2(2/\bar\varepsilon)}{n_{\mathrm{key}}}},
		\label{eq:aep}
	\end{equation}
	with \(m\) being the number of phase sectors. The confidence widths \(t_i\) follow from Hoeffding's inequality over the \(n_{\mathrm{pe}}\) estimation events,
	\begin{equation}
		t_i=B_i\sqrt{\frac{\ln(2M/\varepsilon_{\mathrm{PE}})}{2n_{\mathrm{pe}}}},
		\label{eq:hoeffding}
	\end{equation}
	where \(B_i\) is the range of the \(i\)-th constraint operator, and $M$ is the total number of moment constraints.

	\begin{figure}[t]
		\centering
		\includegraphics[width=9cm]{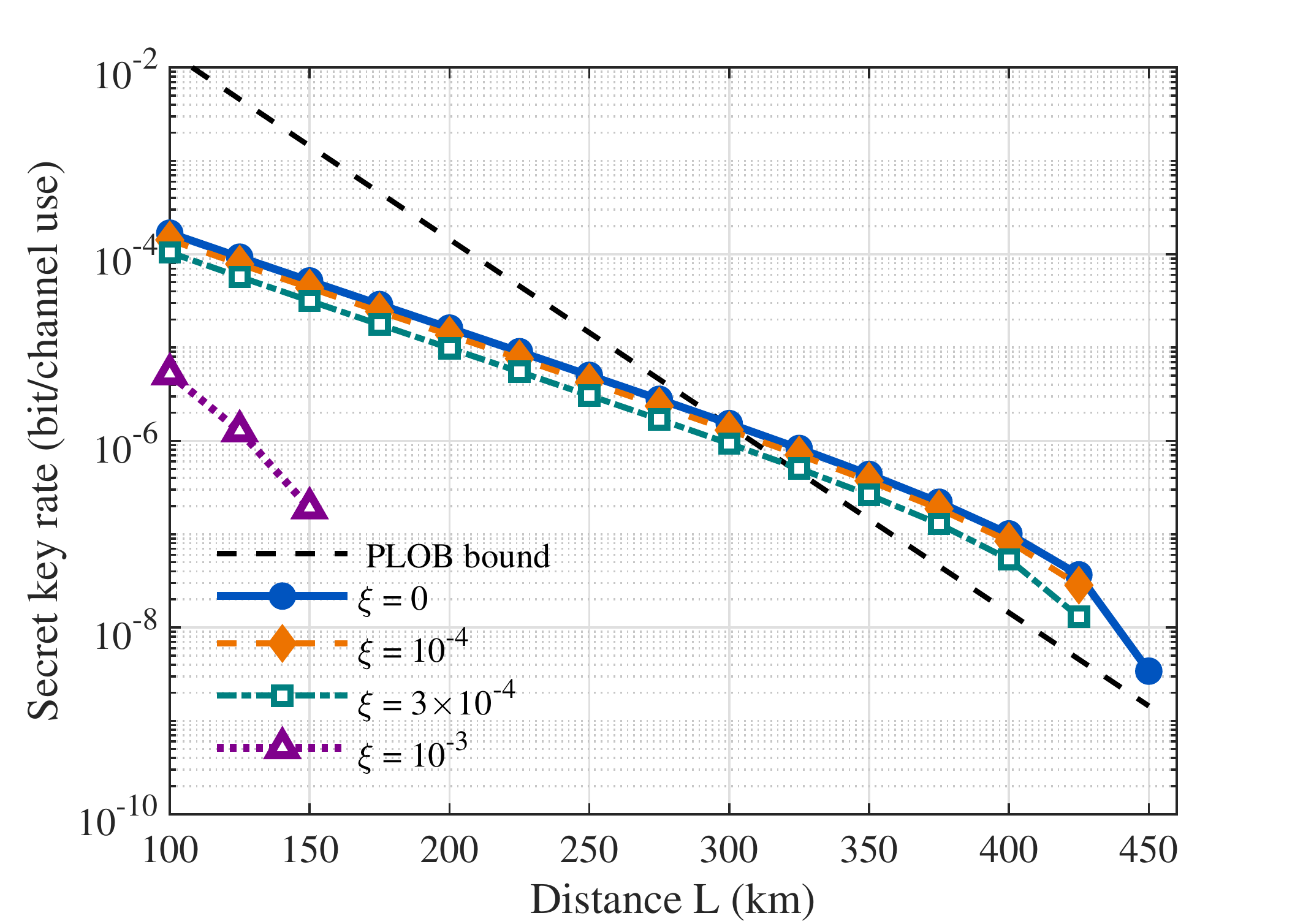}
		\caption{Asymptotic key rate with dimension reduction versus distance for excess noise $\xi=0$, $10^{-4}$, $3\times10^{-4}$ and $10^{-3}$, compared with the PLOB bound $-\log_2(1-\eta)$. The curves use a fixed tail weight $W=10^{-6}$, a photon-number cutoff $N_{\mathrm c}=8$, mean photon number $\bar n=0.012$, detector efficiency $\eta_{\mathrm c}=0.7$ and dark-count probability $p_{\mathrm{DC}}=10^{-8}$.}
		\label{rate1}
	\end{figure}

	\textit{Simulations}---To model a realistic fibre link in the absence of Eve, the quantum channel is described by a Gaussian channel with an excess noise \(\xi\), and transmittance \(\eta=10^{-0.02L}\), which corresponds to a fiber loss of 0.2 dB/km,  $\eta_A=\eta_B=\sqrt{\eta}$ is the transmittance of each arm. The setup assumes a detector efficiency \(\eta_{c}=0.7\), a dark count probability \(p_{\mathrm{DC}}=10^{-8}\), and a reconciliation efficiency \(\beta=0.95\). The Frank-Wolfe iteration \cite{winick2018reliable} yields the optimal solution to the SDP together with a dual certificate.
	
	Figure~\ref{rate1} shows the asymptotic secret-key rate versus fibre length for four excess-noise levels, $\xi=0$, $10^{-4}$, $3\times10^{-4}$ and $10^{-3}$, together with the PLOB bound. At $\xi=0$ the curve crosses PLOB near 300~km and remains above it to 450~km; the underlying analytic rate is $1.31$ times the bound at 300~km and vanishes at 466~km. The curves are computed with $W=10^{-6}$ and a Fock cutoff $N_{\mathrm c}=8$; the tail weight is currently set by hand rather than independently calibrated, so the truncation error is not yet certified. Excess noise enters as an almost distance-independent multiplicative penalty: at 300~km the rate falls by $12\%$ at $\xi=10^{-4}$ and by $83\%$ at $\xi=10^{-3}$, and the $\xi=10^{-3}$ curve is positive only below about 150~km. The implication is that Gaussian modulation preserves the $\sqrt{\eta}$ advantage of TF-QKD, but that the advantage is conditional on noise.
	
	\begin{figure}[t]
		\centering
		\includegraphics[width=9cm]{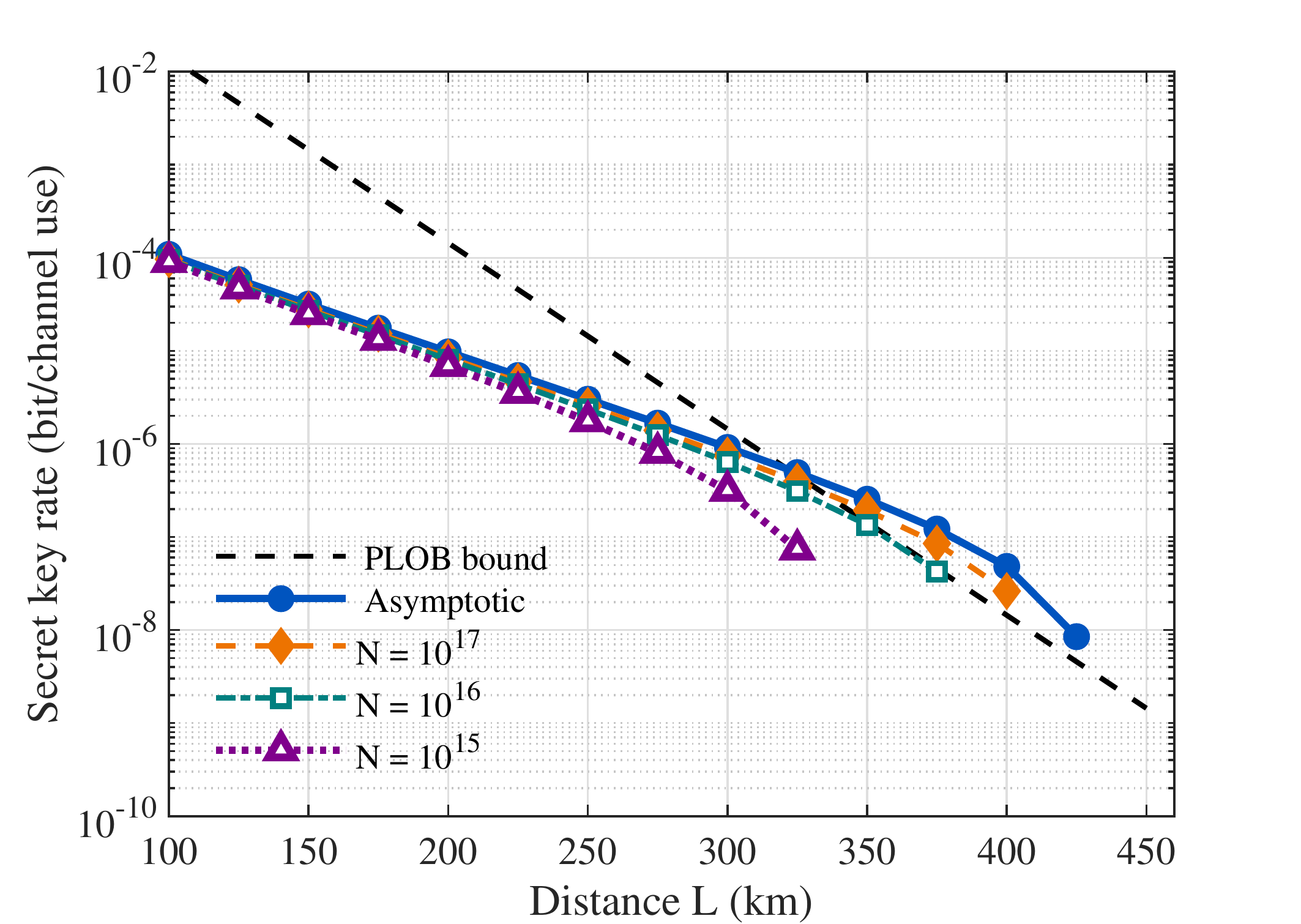}
		\caption{Composable finite-size key rate versus distance at $\xi=10^{-4}$ and $\bar n=0.0149$, with a fraction $r_{\mathrm{pe}}=0.1$ of the retained events used for parameter estimation, for block lengths $N=10^{15}$, $10^{16}$ and $10^{17}$ pulses and in the asymptotic limit, detector efficiency $\eta_{\mathrm c}=0.7$ and dark-count probability $p_{\mathrm{DC}}=10^{-8}$.}
		\label{rate2}
	\end{figure}
	
	Figure~\ref{rate2} shows how a finite block length modifies this picture. It plots the composable finite-size rate at $\xi=10^{-4}$ versus distance for $N=10^{15}$, $10^{16}$ and $10^{17}$ pulses, together with the asymptotic limit and PLOB. Among the finite-size curves, only $N=10^{17}$ crosses PLOB, at 334~km, and reaches $1.87$ times the bound at 375~km; $N=10^{16}$ approaches but never reaches the bound. The thresholds are statistical rather than structural: the AEP term alone needs only $N\approx4.7\times10^{10}$ pulses at 300~km, while the Hoeffding width of the 93 moment constraints requires $N\approx3\times10^{14}$. Consequently, overcoming the statistical precision required for the moment constraints, rather than simply increasing the block length, remains the primary practical challenge for demonstrating this finite-size advantage.

	\textit{Discussion}---Based on the protocol in Ref.~\cite{ishihara2026digital}, we  further dimension reduction and the finite-size analysis, demonstrating that the Gaussian-modulation protocol can still retain the twin-field advantage. However, several limitations remain. The security proof covers collective attacks only, and the extension to coherent attacks via the entropy accumulation theorem is outlined in the Conclusions but is not established here. The analysis also assumes ideal compensation of phase, polarization, and frequency drifts. The residual errors of the pilot-tone, polarization-tracking, and timestamp-based methods are not modeled. Moreover, the fully strict relaxation of the noncommuting moment constraints in Supplemental Material Sec.~VIII is not yet tight. With the current $81$-moment construction, its worst-case block bound renders the rate negative at $300$~km, whereas an independently calibrated tail restores a positive rate. Achieving this relaxation fully strictly without additional assumptions, for example by using additional operators or higher-order moments, remains an important open problem. Two numerical limitations also remain. The tail weight $W$ is chosen by hand, with $W=10^{-6}$ in Fig.~\ref{rate1} and $W=6.07\times10^{-7}$ in Fig.~\ref{rate2}, rather than independently calibrated. Furthermore, the finite-size analysis in Fig.~\ref{rate2} does not yet incorporate the full dimension-reduction step. It uses a fixed cutoff $N_{\mathrm c}=5$ and the fixed $W$ only in the tail term $\Delta$ evaluated at $W$, without the tail-estimation SDP or the condition $W\le W_\varepsilon$. The finite-size rates are therefore provisional.
	
	\textit{Conclusions}---We have shown that the twin-field advantage survives Gaussian modulation and proved both asymptotic and composable security against collective attacks. The protocol employs coherent-state sources and on-off detectors, requiring no single-photon source, squeezing, or quantum memory. The untrusted relay only needs to announce the click pattern. Its security relies on no channel assumptions, while still enabling key rates that exceed the repeaterless bound over long distances. Furthermore, the security can be extended to coherent attacks via the marginal-constrained entropy accumulation theorem \cite{dupuis2020entropy,arqand2026marginal,navarro2026effective,kamin2026unconditional}. These results lay the groundwork for extending continuous-variable quantum communication over long distances, utilizing accessible sender configurations and a non-Gaussian relay that requires no trust.

	\textit{Acknowledgments}---This research was supported by the National Cryptologic Science Fund of China (2025NCSF02050), the National Natural Science Foundation of China (U24B20135), the Stability Program of National Key Laboratory of Security Communication
	(WD202508), and the Fundamental Research Funds for the Beijing University of
	Posts and Telecommunications (2026TSQY07).

	
	\makeatletter
	\let\sm@addtoc\addcontentsline
	\def\addcontentsline#1#2#3{}

	\let\addcontentsline\sm@addtoc
	\makeatother
	
	\clearpage
	\onecolumngrid
	\makeatletter
	\let\sm@addtoc\addcontentsline
	\def\addcontentsline#1#2#3{}
	\section*{Supplemental Material}
	\let\addcontentsline\sm@addtoc
	\makeatother
	\twocolumngrid
	\setcounter{secnumdepth}{3}
	\setcounter{tocdepth}{1}
	\tableofcontents
	\noindent
	This Supplemental Material provides the derivations, proofs, and numerical
	details behind the results of the main text.  The material is organized as follows. Section~\ref{sec:S1} details the click statistics, the
	interference, the phase sectors, and the compensation of drifts on the classical
	data. Section~\ref{sec:S2} fixes the theoretical framework and the feasible set.
	Section~\ref{sec:S3} discusses the role of the channel model.
	Section~\ref{sec:S4} proves the entanglement-based equivalence and the
	two-Gaussian-difference form of the conditional state. Section~\ref{sec:S5}
	treats the key map and the convex program. Section~\ref{sec:S6} lists the
	Fock-space matrix elements of all operators. Section~\ref{sec:S9} derives the analytic closed forms of the honest state.
	Section~\ref{sec:S7} proves the
	dimension-reduction theorem and the tail and block bounds.
	Section~\ref{sec:S8} describes the numerical implementation and the resulting certified scans.
	Section~\ref{sec:S11} extends the analysis to finite keys and composable
	security. Section~\ref{sec:S10} explains how to estimate the SDP inputs from
	experimental data.

	\section{Protocol details and drift compensation}\label{sec:S1}
	
	\subsection{Detector response and the weak-light regime}\label{sec:S1-1}
	
	Charlie's two detectors are on-off (threshold) detectors: they answer whether
	light was detected, not how much. For a pulse containing $n$ photons, each
	detected with probability $\eta_{\mathrm c}$ and with a dark-count probability
	$p_{\mathrm{DC}}$ per pulse, the probability of at least one click is
	\begin{equation}
		P(\text{click}\mid n)=1-(1-p_{\mathrm{DC}})(1-\eta_{\mathrm c})^{n}.
	\end{equation}
	Averaging over the photon-number distribution $p_n$ with probability-generating
	function $G(z)=\sum_np_nz^n$ gives
	\begin{equation}
		P(\text{click})=1-(1-p_{\mathrm{DC}})\,G(1-\eta_{\mathrm c}),
		\label{eq:S1-1}
	\end{equation}
	and for a coherent state of mean photon number $\mu$, where
	$G(z)=e^{-\mu(1-z)}$,
	\begin{equation}
		P(\text{click})=1-(1-p_{\mathrm{DC}})(1-\eta_{\mathrm c})^{\mu}
		\simeq\eta_{\mathrm c}\mu+p_{\mathrm{DC}}.
		\label{eq:S1-2}
	\end{equation}
	The linearization requires (i) $\eta_{\mathrm c}\mu\ll1$, so that at most one
	photon is detected and two-photon events are $\mathcal{O}[(\eta_{\mathrm
		c}\mu)^2]$, and (ii) $p_{\mathrm{DC}}\ll\eta_{\mathrm c}\mu$, so that clicks are
	driven by signal photons. At the 300~km operating point
	$\eta_{\mathrm c}\mu\sim10^{-5}$ and $p_{\mathrm{DC}}=10^{-8}$, so both hold.
	The detector itself remains binary: the mean photon number is inferred from the
	click statistics of many pulses, and once $\eta_{\mathrm c}\mu$ approaches unity
	the linear relation fails and the exact closed form of Sec.~\ref{sec:S4-4} must
	be used.
	
	\subsection{Interference and the asymmetry of the two outputs}\label{sec:S1-2}
	
	Let $A=\sqrt{\eta_A}\alpha$ and $B=\sqrt{\eta_B}\beta$ be the field amplitudes
	reaching Charlie, with annihilation operators $\hat a,\hat b$ for the two
	arrival modes. Coherent states are eigenstates, so
	$\hat a\ket{A}\ket{B}=A\ket{A}\ket{B}$ and likewise for $B$. With
	$\hat c=(\hat a+\hat b)/\sqrt2$,
	\begin{equation}
		\begin{aligned}
			\av{\hat n_c}&=\tfrac12|A+B|^2=\tfrac12\bigl(|A|^2+|B|^2+2\mathrm{Re}\,(AB^*)\bigr),\\
			\av{\hat n_d}&=\tfrac12|A-B|^2=\tfrac12\bigl(|A|^2+|B|^2-2\mathrm{Re}\,(AB^*)\bigr).
		\end{aligned}
		\label{eq:S1-3}
	\end{equation}
	The cross term $2\mathrm{Re}(AB^*)=2\sqrt{\eta_A\eta_B}|\alpha||\beta|
	\cos\Delta\phi$, with $\Delta\phi=\arg\alpha-\arg\beta$, is the interference
	term. Adding the two lines cancels it,
	\begin{equation}
		\av{\hat n_c}+\av{\hat n_d}=|A|^2+|B|^2=\eta_A|\alpha|^2+\eta_B|\beta|^2,
		\label{eq:S1-4}
	\end{equation}
	so the total intensity depends only on how many photons the users sent, while
	subtracting them isolates the interference:
	\begin{equation}
		\av{\hat n_c}-\av{\hat n_d}=2\sqrt{\eta_A\eta_B}\,|\alpha||\beta|\cos\Delta\phi .
		\label{eq:S1-5}
	\end{equation}
	Which detector clicks therefore reveals the sign of $\cos\Delta\phi$: for
	$\Delta\phi\simeq0$ the $c$ output is bright and $D_1$ clicks; for
	$\Delta\phi\simeq\pi$ the $d$ output is bright and $D_2$ clicks; for
	$\cos\Delta\phi=0$ the two intensities are equal and the pattern carries no
	phase information. In the symmetric case the normalized difference
	\begin{equation}
		\frac{\av{\hat n_c}-\av{\hat n_d}}{\av{\hat n_c}+\av{\hat n_d}}=\cos\Delta\phi
		\label{eq:S1-6}
	\end{equation}
	is the interference visibility, i.e.\ the fringe measured in the experiment. A
	single event cannot resolve $\cos\Delta\phi$; the fringe appears only after
	averaging many successful events against the phases recorded by the users.
	
	Note that the sum and difference in Eqs.~\eqref{eq:S1-4}--\eqref{eq:S1-5} are
	algebraic combinations of \emph{mean} photon numbers, i.e.\ of count rates
	accumulated over many events, not operations performed on individual pulses.
	Experimentally $D_1$ and $D_2$ always record independently, each event yielding
	only the click pattern.
	
	\subsection{Why only single-click events are kept}\label{sec:S1-3}
	
	The three classes of events scale differently. In the weak-light limit
	\begin{equation}
		P(10)\simeq\frac{\eta_{\mathrm c}}{2}|A+B|^2,\qquad
		P(01)\simeq\frac{\eta_{\mathrm c}}{2}|A-B|^2,
		\label{eq:S1-7}
	\end{equation}
	both of order $\mathcal{O}(\mu)$, and their difference is proportional to
	$\cos\Delta\phi$. The no-click probability is $1-\mathcal{O}(\mu)$ and, for
	coherent states, is \emph{strictly} independent of $\Delta\phi$, because the
	total photon number does not depend on the relative phase; conditioned on no
	click, $X$ and $Y$ therefore remain approximately independent and no key can be
	extracted. Double clicks occur with probability $\mathcal{O}(\mu^2)$, arise
	mostly from multiphoton components and dark counts, and do not determine the
	relative phase either. Only single-click events are thus both frequent enough
	and faithful carriers of the phase.
	
	A frequent misreading should be excluded: because the click probability is
	proportional to the photon number, one might think that a click selects the
	high-amplitude coherent states. It does not. In the weak-light regime a click
	means that exactly one photon arrived, and the phase information resides in the
	superposition of this photon over the two arms: the single-photon component of
	each weak coherent state is combined at the beam splitter into one photon
	spanning both arms, whose relative phase decides whether it leaves through $c$
	or $d$, while the amplitude only fixes the probability $\propto\mu$ that such a
	photon exists. Quantitatively, conditioned on a click the posterior mean of
	$|\alpha|^2$ rises only from $\nbar$ to about $1.5\nbar$. The retained state is
	not a coherent state either: in the EB picture it is a difference of two
	Gaussian states (Sec.~\ref{sec:S4-4}), entangled with Charlie's and Eve's modes,
	non-Gaussian and with an increased variance. The click operator is approximately
	proportional to $\hat n_c$ in the weak-light regime and acts like a weak photon
	subtraction on the two-mode squeezed state. This is why the conditional state
	carries an effective photon number well above $\nbar$, and why the subspace
	dimension must be fixed by a convergence study rather than estimated from
	$\nbar$.
	
	For $L=300$~km and $\nbar=0.012$ the single-arm photon number at Charlie is
	$\eta_A|\alpha|^2\simeq1.2\times10^{-5}$; multiplying by
	$\eta_{\mathrm c}=0.7$ gives a single-arm click probability of about
	$8.4\times10^{-6}$, hence $\Psuc\simeq1.7\times10^{-5}$. About $99.998\%$ of the
	pulses are discarded: this is the price of the $\sqrt{\eta}$ scaling, in which
	only the rare pulses with a photon arriving simultaneously at the node
	contribute. The dark-count probability $10^{-8}$ is two orders of magnitude
	below the signal at 300~km and matters only close to the maximum distance.

	\subsection{Phase sectors and key symbols}\label{sec:S1-4}
	
\begin{figure}[h!]
		\centering
		\includegraphics[width=0.4\textwidth]{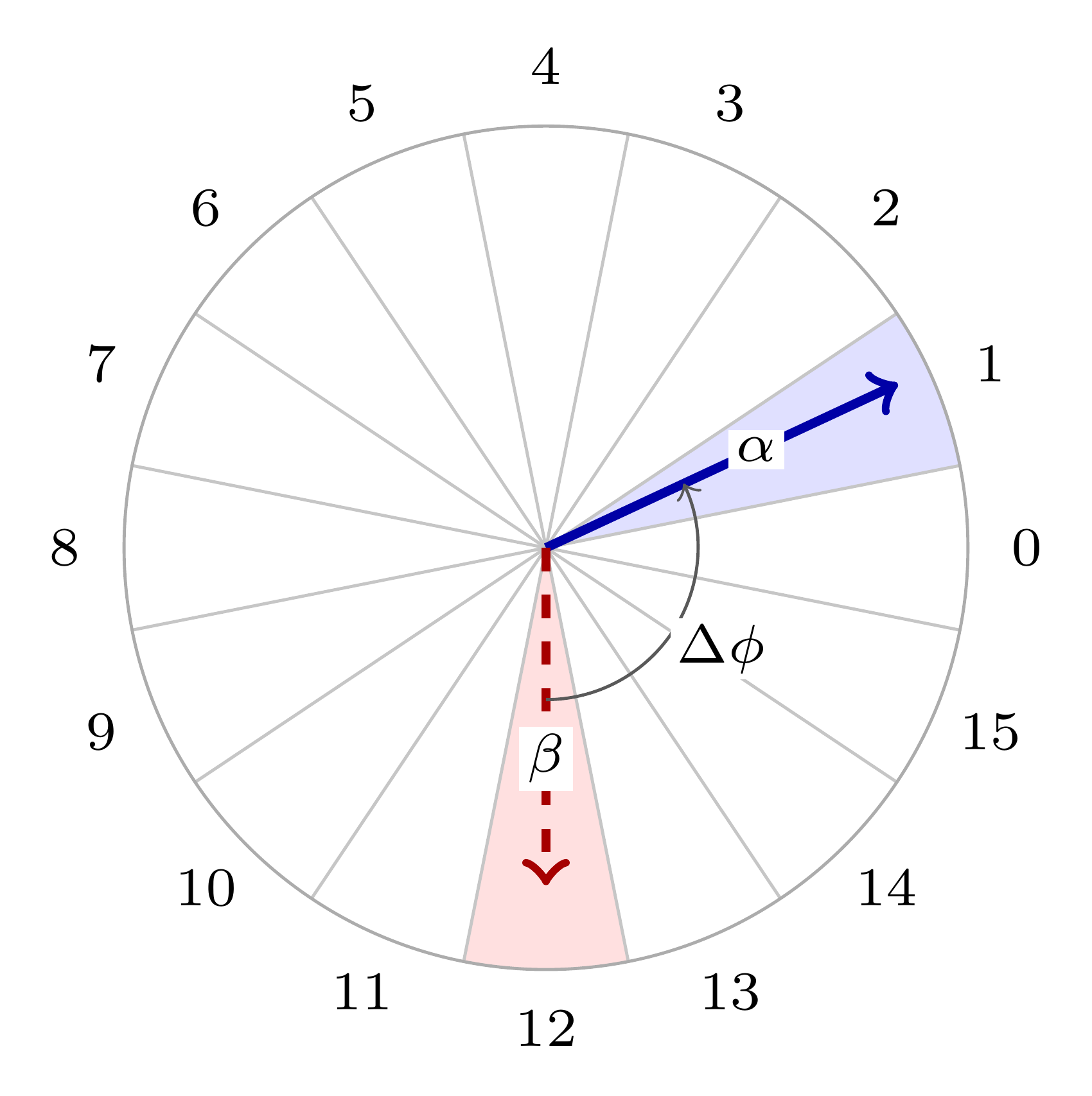}
		\caption{Phase sectors of key map with $m=16$. Each modulation phase is
			assigned to one of $m$ equal sectors; the $j$-th covers
			$\theta\in[(2j-1)\pi/m,(2j+1)\pi/m)$ and has width $2\pi/m=22.5^\circ$.
			Alice's symbol is $X=\lfloor m\arg\alpha/(2\pi)\rfloor$ and Bob's is $Y$,
			defined analogously; the example has $\alpha$ in sector $1$ ($X=1$) and
			$\beta$ in sector $12$ ($Y=12$), with relative phase
			$\Delta\phi=\arg\alpha-\arg\beta$. Because the two click patterns predict
			opposite phase relations, Bob shifts his \emph{classical} symbol by $m/2$ for
			pattern $01$ and leaves it unchanged for pattern $10$; patterns $00$ and $11$
			are discarded. After this public shift all retained events refer to the same
			phase and are merged into one key string.}
		\label{fig:S1-sectors}
	\end{figure}

	Each modulation phase is assigned to one of $m$ equal sectors as shown in Fig.~\ref{fig:S1-sectors}, the $j$-th
	covering $\theta\in[(2j-1)\pi/m,(2j+1)\pi/m)$ and having width
	$2\pi/m=22.5^\circ$ for $m=16$. Alice's symbol is
	$X=\lfloor m\arg\alpha/(2\pi)\rfloor$ and Bob's is $Y$, defined analogously.
	Because the two click patterns predict opposite phase relations, Bob shifts his
	\emph{classical} symbol by $m/2$,
	\begin{equation}
		Y\longmapsto Y+m/2 \pmod m
		\quad\text{for pattern }01,
		\label{eq:S1-8}
	\end{equation}
	and leaves it unchanged for pattern $10$. After this public shift all successful
	events refer to the same phase and can be merged into a single key string.
	Patterns $00$ and $11$ are discarded.
	
	The shift is applied to classical data, does not depend on any secret, and
	leaves every statistic of the retained events unchanged up to a relabeling of
	Bob's symbols. Since $p_{\mathrm{DC}}$ and the modulation are phase independent,
	the symbols are uniformly distributed and $H(\bm Y)=\log_2m=4$~bit per event,
	independently of the signal-to-noise ratio.
	
	\subsection{Drift compensation on the classical data}\label{sec:S1-5}
	
	Two independent lasers, fibre birefringence, and a frequency offset all drift
	slowly. The protocol measures these drifts on co-propagating pilots and removes
	them from the classical data instead of stabilizing the optical path.
	
	\emph{Relative phase.} Let the laser phases be $\phi_A,\phi_B$, so that the
	states arriving at Charlie are $\ket{\alpha e^{i\phi_A}}$ and
	$\ket{\beta e^{i\phi_B}}$. The pilots give
	$\Delta\phi=\phi_A-\phi_B$, and it suffices to reinterpret the partner's data as
	$\alpha\to\alpha e^{i\Delta\phi}$, which is equivalent to shifting all sector
	boundaries by $\Delta\phi$. Because the modulation is continuous and Gaussian, a
	phase rotation of the data and a rotation of the state are statistically
	indistinguishable.
	
	\emph{Polarization.} Fibre birefringence applies a $U(2)$ transformation. Both
	users run the protocol independently on two polarization modes and, after
	measuring the transformation with polarization-known pilots, recombine the
	classical data linearly. The product of the two Gaussian modulation
	distributions is invariant under $U(2)$, so the recombined statistics coincide
	with those of the unstabilized protocol.
	
	\emph{Frequency.} A frequency difference $\delta\omega$ imprints the phase
	$e^{-i\delta\omega t}$ at detection time $t$, which is again a known rotation;
	as long as the detector timing resolution is much shorter than the pulse width,
	the frequency components are indistinguishable at the detection time and
	interference still occurs. Bob then interprets his data as
	$\beta e^{i\delta\omega t}$.
	
	None of the three operations changes the state preparation; all act on the
	classical record, and the drift parameters are estimated on public pilots, so
	they carry no side information. The residual errors after compensation are of
	two kinds: additive noise independent of the signal (mode mismatch, Raman
	scattering, intensity fluctuations), which is absorbed into the excess noise
	$\xi$, and a residual random phase error, which acts as a random phase unitary
	on the sent mode. Both only change the description of the channel, not any step
	of the protocol.

	\section{Theoretical framework}\label{sec:S2}
	
	\subsection{Model assumptions}\label{sec:S2-1}
	
	\begin{assumption}\label{as:model}
		\begin{enumerate}
			\item[(A1)] The modulation is complex Gaussian with known variance $\nbar$, and
			the two users modulate independently.
			\item[(A2)] Each of Charlie's detectors is described by an efficiency
			$\eta_{\mathrm c}$ and a dark-count probability $p_{\mathrm{DC}}$, and does not
			resolve photon number.
			\item[(A3)] Charlie is untrusted: Eve may control the beam splitter and the
			detectors, but the announced pattern must follow from the POVM family specified
			in (A2), and the classical announcement is authentic.
			\item[(A4)] The classical channel is authenticated; the reconciliation
			efficiency is abstracted into the single parameter $\beta$.
			\item[(A5)] Attacks are collective.
		\end{enumerate}
	\end{assumption}
	
	Assumption~\ref{as:model} delimits the framework. The quantum channel is
	\emph{not} constrained: $\Lambda_A,\Lambda_B$ are arbitrary quantum channels
	chosen by Eve, neither loss only nor Gaussian (Sec.~\ref{sec:S3}).
	
	\subsection{The asymptotic secret-key rate}\label{sec:S2-2}
	
	The analysis in this section is asymptotic (infinite block length) and addresses
	collective attacks: the channel is memoryless, Eve applies the same quantum
	operation to every signal, and holds a purification before classical
	postprocessing. In this setting the Devetak--Winter theorem
	gives the achievable
	reverse-reconciliation rate
	\begin{equation}
		K=\Psuc\bigl[\beta I(\bm X;\bm Y)-\chi(\bm Y;E)\bigr],
		\label{eq:S2-2}
	\end{equation}
	where $\beta$ is the reconciliation efficiency, $I(\bm X;\bm Y)$ the mutual
	information between the symbol strings, and
	$\chi(\bm Y;E)=S(\rho_E)-\sum_yp_yS(\rho_E^y)$ the Holevo information between
	Bob's symbols and Eve's system. Using
	$S(\bm Y|E)=H(\bm Y)-\chi(\bm Y;E)$ this becomes
	\begin{equation}
		\begin{split}
			K&=\Psuc\bigl[S(\bm Y|E)-\dEC\bigr],\\
			\dEC&=H(\bm Y)-\beta I(\bm X;\bm Y),
		\end{split}
		\label{eq:S2-3}
	\end{equation}
	which separates the quantum part $S(\bm Y|E)$ from the purely classical
	reconciliation cost $\dEC$.

	\subsection{Feasible set and the variational rate}\label{sec:S2-3}
	
	Eve's information is a functional of the true state $\rho_{ABE}$, while the
	experiment provides only finitely many measurable numbers. Let
	$\hat O_i$, $i=1,\dots,9$, be the operators selected in Sec.~\ref{sec:S2-4} and
	$\gamma_{ij}=\Tr[\rho_{AB}(\hat O_i\otimes\hat O_j)]$ the values computed from
	the honest state. All states compatible with the data form
	\begin{equation}
		\begin{gathered}
			\Sset_\infty=\Bigl\{\rho\succeq0,\ \Tr\rho=1,\\
			\Tr\bigl[\rho(\hat O_i\otimes\hat O_j)\bigr]=\gamma_{ij},\ i,j=1,\dots,9
			\Bigr\}.
		\end{gathered}
		\label{eq:S2-4}
	\end{equation}
	Since Eve may realize any state compatible with the observed data, security
	requires the bound to hold for \emph{all} $\rho\in\Sset_\infty$:
	\begin{equation}
		K=\Psuc\Bigl[\min_{\rho\in\Sset_\infty}S(\bm Y|E)_\rho-\dEC\Bigr].
		\label{eq:S2-5}
	\end{equation}
	Equation~\eqref{eq:S2-5} is the point of departure of the analysis: it converts a
	\emph{security} statement into a \emph{convex optimization} problem, because
	$S(\bm Y|E)_\rho$ is convex in $\rho$ (Sec.~\ref{sec:S5-2}).
	
	\subsection{The nine operators and the measurability of the moments}\label{sec:S2-4}
	
	The constraint operators are
	\begin{equation}
		\begin{split}
			\hat O\in\bigl\{\hat I,\ \hat q,\ \hat p,\ \hat q^2,\ \hat p^2,\hat Q_{(2,1)},\ \hat P_{(2,1)},\ \hat Q_{(3,2)},\ \hat P_{(3,2)}\bigr\},
		\end{split}
		\label{eq:S2-6}
	\end{equation}
	with
	\begin{equation}
		\begin{gathered}
			\hat Q_{(m,n)}={\ad}^{\,m}\hat a^{\,n}+{\ad}^{\,n}\hat a^{\,m},\\
			\hat P_{(m,n)}=i\bigl({\ad}^{\,m}\hat a^{\,n}-{\ad}^{\,n}\hat a^{\,m}\bigr),
		\end{gathered}
		\label{eq:S2-7}
	\end{equation}
	which together with $\hat I$ give $9\times9=81$ joint moments
	\begin{equation}
		\gamma_{ij}=\Tr\bigl[\rho_{\mathrm{honest}}(\hat O_i\otimes\hat O_j)\bigr].
		\label{eq:S2-8}
	\end{equation}
	The operator $\hat I\otimes\hat I$ fixes $\Tr(\rho)=1$ and is not listed
	separately.
	
	These quantum expectation values are in fact \emph{classical} moments. By the
	relation between the $Q$ function and antinormal ordering,
	\begin{equation}
		\gamma_{ij}=\Eset_{Q}\bigl[f_i(\alpha_X,\bar\alpha_X)\,f_j(\alpha_Y,\bar\alpha_Y)\bigr],
		\label{eq:S2-9}
	\end{equation}
	where $f_i$ is the antinormal symbol of $\hat O_i$ and
	$(\alpha_X,\alpha_Y)$ are the complex heterodyne outcomes of the two users. The sample average
	\begin{equation}
		\hat\gamma_{ij}=\frac{1}{N_{\mathrm{pe}}}\sum_{k=1}^{N_{\mathrm{pe}}}
		f_i(z_k,\bar z_k)\,f_j(w_k,\bar w_k)
		\label{eq:S2-10}
	\end{equation}
	is the estimator. Hermitian operators have real antinormal symbols, so the
	sample mean is automatically real; if a complex intermediate representation is
	used, its imaginary part must average to zero and serves as a consistency check.
	The constraints of Eq.~\eqref{eq:S2-4} are therefore experimentally accessible
	rather than model assumptions; the estimation procedure is detailed in
	Sec.~\ref{sec:S10}.
	
	\begin{remark}[Moments versus truncation]
		The values $\gamma_{ij}$ of Eq.~\eqref{eq:S2-8} are exact expectation values in
		the infinite-dimensional space: the honest state is a difference of two Gaussian
		states (Sec.~\ref{sec:S4-4}), and all its moments are fixed by the covariance
		matrices and Wick's theorem, so no photon-number truncation is involved. Only
		when the operators are represented in a finite-dimensional SDP is a truncation
		introduced, and its error is then accounted for by the tail weight $W$ and the
		per-operator bounds $\epsilon_i$ of Sec.~\ref{sec:S7}.
	\end{remark}

	\section{Channel model}\label{sec:S3}
	
	\subsection{Security does not depend on the channel model}\label{sec:S3-1}
	
	The protocol specifies only that each user sends a Gaussian-modulated coherent
	state and that Charlie interferes the two arrivals and reports on-off clicks.
	The two links are controlled by Eve, so $\Lambda_A$ and $\Lambda_B$ are arbitrary
	trace-preserving completely positive maps: they may contain loss, gain, added
	noise, mode mismatch, and may hand auxiliary modes to Eve.
	
	The security statement uses only two ingredients: the detector model
	(A2) and the $81$ joint moments $\gamma_{ij}$ obtained from the measured data.
	The logic is as follows. Eve chooses the channels, which produce some bipartite
	state $\rho_{AB}$; as long as $\rho_{AB}$ is compatible with the measured
	moments it belongs to the feasible set $\Sset_\infty$ of Eq.~\eqref{eq:S2-4}, and
	the rate~\eqref{eq:S2-5} is minimized over that set. What the channel actually is
	therefore does not enter the security proof: neither loss-only behaviour nor
	Gaussianity is a premise.
	
	Gaussianity is needed in exactly two places, and both belong to
	\emph{evaluation} rather than to the proof: (i) the closed form of
	Sec.~\ref{sec:S4-4} requires Gaussian input states at the beam splitter, hence
	Gaussian $\Lambda_{A/B}$; (ii) the numerical examples need the honest-state
	moments and the classical statistics. For a non-Gaussian channel the bound of
	Sec.~\ref{sec:S5-4} still holds, provided the $\gamma_i$ are replaced by their
	experimental estimates (Sec.~\ref{sec:S10}); the price is that the honest state
	no longer has a closed form and $K_{\mathrm{ana}}$ cannot be computed.
	
	\subsection{Gaussian channels and the composition of transmittances}\label{sec:S3-2}
	
	A Gaussian channel is characterized by a power transmittance $\eta$ and an
	input-referred excess noise $\xi$. With the shot-noise convention of
	Sec.~\ref{sec:S1-2}, it acts on the covariance matrix as
	\begin{equation}
		V\longmapsto\eta\bigl(V+\tfrac{\xi}{2}I\bigr)+\frac{1-\eta}{2}I
		=\eta V+\frac{1-\eta}{2}I+\frac{\eta\xi}{2}I,
		\label{eq:S3-1}
	\end{equation}
	i.e.\ it attenuates by $\eta$ and injects Gaussian noise of variance
	$\eta\xi/2$. Equivalently, the signal is mixed on a beam splitter with a thermal
	state of mean photon number
	\begin{equation}
		\bar n_{\mathrm{anc}}=\frac{\eta\xi}{2(1-\eta)},
		\label{eq:S3-2}
	\end{equation}
	which is the state of the environment modes in the six-mode construction of
	Sec.~\ref{sec:S8-1}; $\xi=0$ reduces Eq.~\eqref{eq:S3-1} to pure loss,
	$V\mapsto\eta V+\tfrac{1-\eta}{2}I$. Because $\eta\xi/2$ is the number of extra
	photons \emph{reaching the receiver}, folding it back to the input gives $\xi$,
	so $\xi$ and $\eta$ are independently calibrated parameters.
	
	\begin{lemma}[Composition of two Gaussian channels]\label{lem:gcomp}
		Let $\Lambda_1=(\tau_1,\xi_1)$ be followed by $\Lambda_2=(\tau_2,\xi_2)$. The
		composite channel is
		\begin{equation}
			\Lambda_2\circ\Lambda_1=\Bigl(\tau_1\tau_2,\ \xi_1+\frac{\xi_2}{\tau_1}\Bigr).
			\label{eq:S3-3}
		\end{equation}
		In particular, if $\Lambda_2$ is pure loss ($\xi_2=0$), as for a detector
		efficiency $\eta_{\mathrm c}$, then $\xi$ is unchanged and $\tau$ is multiplied
		by $\tau_2$.
	\end{lemma}
	
	\begin{proof}
		Applying Eq.~\eqref{eq:S3-1} twice,
		\begin{equation}
			\begin{aligned}
				V_1&=\tau_1\Bigl(V+\tfrac{\xi_1}{2}I\Bigr)+\tfrac{1-\tau_1}{2}I,\\
				V_2&=\tau_2\Bigl(V_1+\tfrac{\xi_2}{2}I\Bigr)+\tfrac{1-\tau_2}{2}I\\
				&=\tau_1\tau_2\Bigl(V+\frac{\xi_1+\xi_2/\tau_1}{2}I\Bigr)
				+\frac{1-\tau_1\tau_2}{2}I,
			\end{aligned}
		\end{equation}
		where the constant term uses
		$\tau_2(1-\tau_1)/2+(1-\tau_2)/2=(1-\tau_1\tau_2)/2$.
	\end{proof}
	
	Lemma~\ref{lem:gcomp} explains a convenient feature of the numerics: after the
	detector efficiency $\eta_{\mathrm c}$ is folded into the channel, each arm has
	total transmittance $\tau=\eta_A\eta_{\mathrm c}=\sqrt{\eta}\,\eta_{\mathrm c}$
	while the input-referred excess noise $\xi$ keeps its value. The two statements
	are consistent because $\xi$ is referenced to the input, and a subsequent pure
	loss changes only the transmittance and not that reference value.
	
	\subsection{Input- versus output-referenced noise}\label{sec:S3-3}
	
	The placement of the excess noise matters. In Eq.~\eqref{eq:S3-1} the noise is
	injected \emph{before} the beam splitter, so it commutes with the $50{:}50$
	splitter and with the detector losses. If instead the noise is referenced to the
	output (after the splitter, at the detectors), it cannot be commuted past the
	splitter and must be absorbed into the detector POVM. The two models differ by a
	factor $\tau$ in the noise variance and must not be mixed. This work uses the
	input-referenced model throughout, which is also the convention in which
	$\tau=\sqrt{\eta}\,\eta_{\mathrm c}$ and $\xi$ is independent of
	$\eta_{\mathrm c}$. Two further points are worth recording: the two arms need
	not have equal $(\tau,\xi)$, since the four-mode covariance is computed directly
	from the two values and asymmetry only changes numbers; and residual phase noise
	after the compensation of Sec.~\ref{sec:S1-5} is modelled separately as a
	random phase unitary, since a unitary rotation does not reduce the interference
	visibility in the same way as thermal noise.

	\section{EB equivalence and the conditional state}\label{sec:S4}
	
	\subsection{Source replacement}\label{sec:S4-1}
	
	Alice prepares a two-mode squeezed vacuum (TMSV)
	\begin{equation}
		\ket{\mathrm{TMSV}}=\sum_{n=0}^{\infty}\sqrt{p_n}\,\ket n\ket n,
		\qquad
		p_n=\frac{\nbar^n}{(1+\nbar)^{n+1}},
		\label{eq:S4-1}
	\end{equation}
	sends one mode $A'$ to Charlie and retains the other mode $A$; Bob obtains
	$(B,B')$ in the same way. The covariance matrix of the TMSV is
	\begin{equation}
		\begin{gathered}
			V_{\mathrm{TMSV}}=
			\begin{pmatrix}vI_2 & zD\\ zD & vI_2\end{pmatrix},
			\\[2pt]
			v=\nbar+\tfrac12,\quad z=\sqrt{\nbar(\nbar+1)},\quad
			D=\mathrm{diag}(1,-1).
		\end{gathered}
		\label{eq:S4-2}
	\end{equation}
	
	\begin{lemma}[Conditional state of the retained mode]\label{lem:source}
		Heterodyning mode $A$ of the TMSV with outcome $\beta$ leaves mode $A'$ in the
		coherent state
		\begin{equation}
			\ket{g\beta^*},\qquad g=\sqrt{\frac{\nbar}{\nbar+1}},
			\label{eq:S4-3}
		\end{equation}
		and the marginal distribution of $\beta$ makes $\alpha=g\beta^*$ Gaussian with
		variance $\nbar$.
	\end{lemma}
	
	\begin{proof}
		Expanding in the Fock basis and using
		$\bra{\beta}n\rangle=e^{-|\beta|^2/2}\beta^{*n}/\sqrt{n!}$,
		\begin{equation}
			\begin{split}
				\bra{\beta}\mathrm{TMSV}\rangle
				&=\frac{e^{-|\beta|^2/2}}{\sqrt{1+\nbar}}
				\sum_{n}\frac{(g\beta^*)^n}{\sqrt{n!}}\ket n_{A'}\\
				&=\frac{e^{(|\alpha|^2-|\beta|^2)/2}}{\sqrt{1+\nbar}}\ket{\alpha},
			\end{split}
		\end{equation}
		with $\alpha=g\beta^*$, so the conditional state is $\ket{g\beta^*}$.
		Heterodyning a thermal mode of mean photon number $\nbar$ yields a complex
		Gaussian of variance $\nbar+1$, so $g\beta^*$ has variance
		$g^2(\nbar+1)=\nbar$ and $\Eset[\alpha^2]=0$, which is exactly the modulation
		distribution of Eq.~\eqref{eq:S1-2}.
	\end{proof}
	
	Lemma~\ref{lem:source} states that ``TMSV plus heterodyne on the retained
	mode'' and ``draw a coherent state from a Gaussian distribution'' are
	statistically indistinguishable. Given the heterodyne outcome, the mode that is
	sent is exactly a coherent state whose amplitude follows the modulation
	distribution. Every preparation of the prepare-and-measure protocol can
	therefore be read as one heterodyne projection of an EB protocol: both produce
	the same marginal state and the same click statistics, while the EB version
	additionally provides the entangled retained mode. Since the joint state that
	includes the retained mode can only give Eve \emph{more} information, security
	of the EB version implies security of the prepare-and-measure version. This is
	the standard source-replacement argument of Gaussian-modulated CV-QKD.
	
	\begin{remark}
		Only the azimuth is used for the key, so the radial calibration does not affect
		any classical quantity. The variance of the retained mode is
		$\nbar+\tfrac12$ (after loss $\tau(\nbar+\tfrac12)+\tfrac{1-\tau}{2}$), whereas
		the coherent-state amplitude has variance $\nbar$; the numerical implementation
		must distinguish the two and remain consistent with the modulation distribution.
	\end{remark}
	
	\subsection{Detector model and folding of the efficiency}\label{sec:S4-2}
	
	The no-click operator is
	\begin{equation}
		\begin{gathered}
			\hat N=(1-p_{\mathrm{DC}})(1-\eta_{\mathrm c})^{\hat n}
			=(1-p_{\mathrm{DC}})\,{:}e^{-\eta_{\mathrm c}\hat n}{:},
			\\[2pt]
			\hat C=I-\hat N,
		\end{gathered}
		\label{eq:S4-4}
	\end{equation}
	where ${:}\cdot{:}$ denotes normal ordering. The no-click probability of an
	$n$-photon state is $(1-p_{\mathrm{DC}})(1-\eta_{\mathrm c})^n$, which coincides
	with that of a loss of transmittance $\eta_{\mathrm c}$ followed by an ideal
	threshold detector and Poissonian dark counts of mean
	$\mu=-\ln(1-p_{\mathrm{DC}})$.
	
	\begin{lemma}[The efficiency can be folded into the channel]\label{lem:eff}
		For a loss channel $\Lambda_\tau$ of transmittance $\tau$,
		\begin{equation}
			\Tr\bigl[\Lambda_\tau(\rho)\ket0\bra0\bigr]
			=\Tr\bigl[\rho\,(1-\tau)^{\hat n}\bigr].
			\label{eq:S4-5}
		\end{equation}
	\end{lemma}
	
	\begin{proof}
		The loss channel has Kraus operators
		$B_k=\sum_n\sqrt{\binom{n+k}{k}\tau^n(1-\tau)^k}\ket n\bra{n+k}$ (Sec.~\ref{sec:S6-3}),
		and $\bra0B_k=(1-\tau)^{k/2}\bra k$, so
		\begin{equation}
			\bra0\Lambda_\tau(\rho)\ket0=\sum_k(1-\tau)^k\bra k\rho\ket k
			=\Tr\bigl[\rho(1-\tau)^{\hat n}\bigr].\qedhere
		\end{equation}
	\end{proof}
	
	Lemma~\ref{lem:eff} allows the detection efficiency to be moved \emph{in front
		of} the beam splitter. Both detectors have the same efficiency
	$\eta_{\mathrm c}$, so the two equal losses commute with the $50{:}50$ splitter;
	afterwards the detectors may be treated as ideal threshold detectors (retaining
	only dark counts) and each arm has total transmittance
	\begin{equation}
		\tau=\sqrt{\eta}\,\eta_{\mathrm c},
		\label{eq:S4-6}
	\end{equation}
	with the input-referred excess noise $\xi$ unchanged
	(Lemma~\ref{lem:gcomp}). This step reduces a six-mode problem to four modes and
	is the premise of every closed form below.
	
	\subsection{Conditional state for a single-pattern event}\label{sec:S4-3}
	
	The union event and the single-pattern event are
	\begin{equation}
		\hat E_{\mathrm{succ}}=\hat C_c\hat N_d+\hat N_c\hat C_d,\qquad
		\hat E_{10}=\hat C_c\hat N_d=\hat N_d-\hat N_c\hat N_d,
		\label{eq:S4-7}
	\end{equation}
	where $c,d$ are the two output modes ($c$ feeds $D_1$, $d$ feeds $D_2$),
	$\hat N_c=\hat N\otimes I_d$ and $\hat N_d=I_c\otimes\hat N$ are the no-click
	operators acting on the respective modes, and $\hat C_c=I-\hat N_c$,
	$\hat C_d=I-\hat N_d$. The subscripts follow ``$D_1$ first, $1$ for a click,
	$0$ for no click'', so $\hat E_{10}$ is ``$D_1$ clicks and $D_2$ does not'' and
	$\hat E_{01}=\hat N_c\hat C_d$ is the converse. Taking the trace against the
	splitter output state $\rho_{cd}$ gives the probabilities
	$P_{10}=\Tr[\hat E_{10}\rho_{cd}]$ and
	$\Psuc=\Tr[\hat E_{\mathrm{succ}}\rho_{cd}]$. Note that $\hat N$ and $\hat C$
	are not orthogonal projectors ($\hat N+\hat C=I$ but
	$\hat C\hat N\ne0$), so $\hat E_{10}$ is a positive but not a projection
	operator. By the exchange symmetry of the two arms, $P_{10}=P_{01}$ and hence
	$\Psuc=2P_{10}$.
	
	\begin{theorem}[Difference of two Gaussians]\label{thm:twogauss}
		Assume a Gaussian channel $(\sqrt{\eta},\xi)$ per arm, with the detector
		efficiency already folded in as in Lemmas~\ref{lem:eff} and~\ref{lem:gcomp}, so
		that the total transmittance is $\tau=\sqrt\eta\,\eta_{\mathrm c}$ and $\xi$ is
		unchanged. Let $\rho_{ABcd}$ be the four-mode Gaussian state of the retained
		modes $A,B$ and the splitter outputs $c,d$, with $Q$-covariance
		$S=V+\tfrac12I$ computed from Eq.~\eqref{eq:S3-1}. Let $S_{dd}$ and
		$S_{cd,cd}$ be the principal blocks of the $d$ mode and of the pair $(c,d)$, and
		set $w_d=1/\sqrt{\det S_{dd}}$, $w_{cd}=1/\sqrt{\det S_{cd,cd}}$. Then the
		two-mode state after a single-pattern event is
		\begin{equation}
			\rho_{AB}=\frac{1}{P_{10}}\Bigl[
			(1-p_{\mathrm{DC}})\,w_d\,\sigma_d
			-(1-p_{\mathrm{DC}})^2\,w_{cd}\,\sigma_{cd}\Bigr],
			\label{eq:S4-8}
		\end{equation}
		where $\sigma_d$ is the conditional Gaussian of the three-mode state $(A,B,d)$
		at vacuum in $d$, and $\sigma_{cd}$ is the conditional Gaussian of the four-mode
		state at vacuum in $c$ and $d$. As normalized density operators their
		covariances are $V_{K|C}=S_{K|C}-\tfrac12I$, with
		\begin{equation}
			S_{K|C}=S_{KK}-S_{KC}S_{CC}^{-1}S_{CK},
			\label{eq:S4-9}
		\end{equation}
		$K$ the set of retained modes and $C\subseteq\{c,d\}$ the projected set. All
		states have zero mean, so the conditional means vanish.
	\end{theorem}
	
	\begin{proof}
		\emph{(i) Event operator and partial trace.} Substituting
		$\hat E_{10}=\hat N_d-\hat N_c\hat N_d$ into
		$\rho_{AB}=\Tr_{cd}[\hat E_{10}\rho_{ABcd}]/P_{10}$ gives
		\begin{equation}
			\rho_{AB}=\frac{1}{P_{10}}\Bigl(
			\Tr_{cd}[\hat N_d\rho_{ABcd}]
			-\Tr_{cd}[\hat N_c\hat N_d\rho_{ABcd}]\Bigr),
			\label{eq:S4-10}
		\end{equation}
		with $P_{10}=\Tr[\hat E_{10}\rho_{ABcd}]$.
		
		\emph{(ii) Folding in the detector efficiency.} By Lemma~\ref{lem:eff},
		$\hat N=(1-p_{\mathrm{DC}})(1-\eta_{\mathrm c})^{\hat n}
		=(1-p_{\mathrm{DC}})\Lambda_{\eta_{\mathrm c}}^*(\ket0\bra0)$, i.e.\ a loss of
		transmittance $\eta_{\mathrm c}$ followed by ideal threshold detection. The two
		losses are equal and commute with the $50{:}50$ splitter, so they can be moved
		in front of it; afterwards the state is $\rho_{ABcd}$, whose $Q$-covariance $S$
		already contains $\tau=\sqrt\eta\,\eta_{\mathrm c}$ and $\xi$, and the detectors
		are ideal: $\hat N=(1-p_{\mathrm{DC}})\ket0\bra0$ and $\hat C=I-\hat N$. Equation
		\eqref{eq:S4-10} becomes
		\begin{equation}
			\begin{aligned}
				\rho_{AB}=\frac{1}{P_{10}}\Bigl[&(1-p_{\mathrm{DC}})\Tr_d[\rho_{ABcd}\ket0\bra0_d]\\
				&-(1-p_{\mathrm{DC}})^2\Tr_{cd}[\rho_{ABcd}\ket{00}\bra{00}_{cd}]\Bigr].
			\end{aligned}
			\label{eq:S4-11}
		\end{equation}
		
		\emph{(iii) Both terms are Gaussian operators with weights.} Define
		$\omega_d=\Tr_d[\rho_{ABcd}\ket0\bra0_d]$, a positive operator on $A,B,c$. By the
		relation between the $Q$ function and the vacuum projector
		(Sec.~\ref{sec:S6-5}), its $Q$ function equals the joint Gaussian $Q$ restricted
		to the subspace $\alpha_d=0$:
		\begin{equation}
			Q_{\omega_d}(\alpha_A,\alpha_B,\alpha_c)
			=\pi\,Q(\alpha_A,\alpha_B,\alpha_c,0).
			\label{eq:S4-12}
		\end{equation}
		The restriction of a Gaussian to an affine subspace is again Gaussian, so
		$\omega_d$ is a Gaussian operator; tracing over $c$ (integrating over
		$\alpha_c$) preserves this. Hence
		\begin{equation}
			\omega_d=w_d\,\sigma_d,\qquad
			w_d=\Tr\omega_d=\av{0|\rho_d|0}=\frac{1}{\sqrt{\det S_{dd}}},
			\label{eq:S4-13}
		\end{equation}
		where $\sigma_d$ is a normalized Gaussian state whose $Q$-covariance is the
		Schur complement $S_{AB|d}$ of Eq.~\eqref{eq:S4-9}. Similarly, projecting $c$
		and $d$ jointly onto vacuum gives
		\begin{equation}
			\begin{aligned}
				&\Tr_{cd}[\rho_{ABcd}\ket{00}\bra{00}_{cd}]=w_{cd}\,\sigma_{cd},\qquad
				w_{cd}=\frac{1}{\sqrt{\det S_{cd,cd}}},\\
				&S_{AB|cd}=S_{AB,AB}-S_{AB,cd}S_{cd,cd}^{-1}S_{cd,AB}.
			\end{aligned}
			\label{eq:S4-14}
		\end{equation}
		
		\emph{(iv) Normalization.} Substituting Eqs.~\eqref{eq:S4-13}--\eqref{eq:S4-14}
		into Eq.~\eqref{eq:S4-11} and noting that the success probability is
		\begin{equation}
			P_{10}=(1-p_{\mathrm{DC}})w_d-(1-p_{\mathrm{DC}})^2w_{cd},
			\label{eq:S4-15}
		\end{equation}
		yields Eq.~\eqref{eq:S4-8}.
	\end{proof}
	
	Theorem~\ref{thm:twogauss} marks the boundary with standard CV-QKD: $\rho_{AB}$
	is a \emph{difference of two Gaussian operators}, not a Gaussian state. Since the
	Wigner function is linear in the state,
	\begin{equation}
		W_{\rho_{AB}}=\frac{(1-p_{\mathrm{DC}})w_d\,W_{\sigma_d}
			-(1-p_{\mathrm{DC}})^2w_{cd}\,W_{\sigma_{cd}}}{P_{10}},
		\label{eq:S4-16}
	\end{equation}
	a weighted difference of two Gaussian Wigner functions that is negative in some
	regions of phase space. First and second moments therefore do not determine it,
	Gaussian optimality does not apply, and one must
	return to the variational form~\eqref{eq:S2-5}.
	
	\subsection{Success probability}\label{sec:S4-4}
	
	Tracing Eq.~\eqref{eq:S4-8} gives
	\begin{equation}
		P_{10}=(1-p_{\mathrm{DC}})\,w_d-(1-p_{\mathrm{DC}})^2\,w_{cd},
		\qquad
		\Psuc=2P_{10}.
		\label{eq:S4-17}
	\end{equation}
	This is a difference of two $\mathcal{O}(1)$ quantities whose difference is of
	order $10^{-5}$, so the numerical evaluation must be done carefully
	(Sec.~\ref{sec:S8-6}). In the weak-light limit, the two arms deliver
	$2\nbar\sqrt{\eta}$ signal photons to Charlie, the channel adds
	$2\cdot\sqrt\eta\,\xi/2=\sqrt\eta\,\xi$ noise photons, and the detection
	efficiency multiplies the total, so that $\tau(2\nbar+\xi)$ photons are
	detectable and
	\begin{equation}
		\Psuc\simeq2\tau\Bigl(\nbar+\frac{\xi}{2}\Bigr)=2\nbar\tau+\tau\xi .
		\label{eq:S4-18}
	\end{equation}
	For $L=300$~km, $\nbar=0.012$, $\eta_{\mathrm c}=0.7$, and $\xi=0$ this gives
	$\Psuc\simeq1.68\times10^{-5}$, in agreement with Eq.~\eqref{eq:S4-17} to three
	significant digits. Equation~\eqref{eq:S4-18} also shows that excess noise
	\emph{raises} the click rate, because it supplies extra photons that the on-off
	detectors cannot distinguish from signal photons. This must not be read as
	``noise is harmless'': the additional click events carry diluted phase
	information, and the net effect is a lower key rate
	(Sec.~\ref{sec:S4-4} and Sec.~\ref{sec:S9-3}).
	
	\subsection{Why the click pattern must enter the postprocessing}\label{sec:S4-5}
	
	\begin{proposition}[The union event annihilates the phase correlation]\label{prop:union}
		Let $T=e^{i\pi\hat n_B}$ be the $\pi$ phase rotation on Bob's retained mode and
		let $\rho_{10},\rho_{01}$ be the conditional states of the two patterns. Then
		\begin{equation}
			T\,\rho_{10}\,T^\dagger=\rho_{01},
			\label{eq:S4-19}
		\end{equation}
		so the union state $\rho_{\mathrm{union}}=\tfrac12(\rho_{10}+\rho_{01})$
		satisfies $T\rho_{\mathrm{union}}T^\dagger=\rho_{\mathrm{union}}$, all odd
		moments in $B$ vanish, and in particular
		\begin{equation}
			\av{\hat q_A\hat q_B}_{\mathrm{union}}
			=\av{\hat q_A\hat p_B}_{\mathrm{union}}=0 .
			\label{eq:S4-20}
		\end{equation}
	\end{proposition}
	
	\begin{proof}
		Consider the phase flip $e^{i\pi\hat n_{B'}}$ acting on Bob's sent mode $B'$.
		The TMSV is invariant under $(B,B')\to(-B,-B')$, loss channels commute with
		phase rotations, and on-off detection is phase insensitive. At the beam splitter
		the sign flip of $B'$ maps
		$\hat c\to(\hat a-\hat b)/\sqrt2=\hat d$ and $\hat d\to\hat c$, i.e.\ it
		interchanges $c$ and $d$, so pattern $10$ becomes $01$. On the retained mode
		this operation is exactly $T=e^{i\pi\hat n_B}$, which proves
		Eq.~\eqref{eq:S4-19}. Under $T$,
		$\av{\hat q_B}_{T\rho T^\dagger}=-\av{\hat q_B}_\rho$ and likewise for
		$\hat p_B$, while $\hat q_A$ is invariant; averaging the two states gives
		Eq.~\eqref{eq:S4-20}.
	\end{proof}
	
	Physically, the two patterns predict opposite phase relations, so without the
	announcement the two phase references cancel and the correlation is erased.
	This is also why $\rho_{AB}$ is a \emph{difference} of two terms: it describes a
	single pattern. In the protocol Bob shifts his \emph{classical} symbol according
	to the public pattern, which is equivalent to moving the $\rho_{01}$ data into
	the reference frame of $\rho_{10}$; the two classes can then be combined without
	loss of correlation. The pattern is public and the shift depends on no secret,
	so no side information is introduced.

	\section{Key map, relative entropy, and convex optimization}\label{sec:S5}
	
	\subsection{The key map is a single Kraus operator}\label{sec:S5-1}
	
	Bob's measurement is the $m$-ary POVM $\{R_y\}_{y=0}^{m-1}$ of region operators
	(Sec.~\ref{sec:S6-4}). The key map and the dephasing channel are
	\begin{equation}
		\Gmap(\rho)=K\rho K^\dagger,\qquad
		K=\sum_{y=0}^{m-1}\ket{y}_R\otimes I_A\otimes\sqrt{R_y}_B,
		\label{eq:S5-1}
	\end{equation}
	\begin{equation}
		\Zmap(\sigma)=\sum_{j=0}^{m-1}Z_j\sigma Z_j,\qquad
		Z_j=\ket j\bra j_R\otimes I_A\otimes I_B .
		\label{eq:S5-2}
	\end{equation}
	Here $K$ is a \emph{single} Kraus operator and not a sum of Kraus operators.
	Since $\sum_yR_y=I$,
	\begin{equation}
		K^\dagger K=I_A\otimes\sum_yR_y=I_{AB},
		\label{eq:S5-3}
	\end{equation}
	so $K$ is an isometry, $\Gmap$ is trace preserving and spectrum preserving, and
	$S(\Gmap\rho)=S(\rho)$. If $\Gmap$ were instead written as the channel
	$\sum_yK_y\rho K_y^\dagger$ with $K_y=\ket y\bra y_R\otimes I_A\otimes\sqrt{R_y}$,
	it would become block diagonal; comparing it with $\Zmap\Gmap$ would then give a
	vanishing relative entropy and a completely different, incorrect optimization
	problem. The distinction is essential in any numerical implementation.
	
	\subsection{Decomposition of the conditional entropy}\label{sec:S5-2}
	
	\begin{proposition}[Relative-entropy decomposition]\label{prop:relent}
		\begin{equation}
			S(\bm Y|E)=D\bigl(\Gmap\rho\,\big\|\,\Zmap\Gmap\rho\bigr)
			=H(\bm p)+\sum_{y=0}^{m-1}p_yS(\varrho_y)-S(\rho),
			\label{eq:S5-4}
		\end{equation}
		with
		\begin{equation}
			\begin{gathered}
				p_y=\Tr\bigl[(I_A\otimes R_y)\rho\bigr],\\[2pt]
				\varrho_y=\frac{M_y\rho M_y^\dagger}{p_y},\\[2pt]
				M_y=I_A\otimes\sqrt{R_y}.
			\end{gathered}
			\label{eq:S5-5}
		\end{equation}
	\end{proposition}
	
	\begin{proof}
		The block of $\Gmap\rho$ with register indices $y,y'$ is
		$(\Gmap\rho)_{yy'}=M_y\rho M_{y'}^\dagger$, and $\Zmap$ keeps only the diagonal
		blocks, $\Zmap\Gmap\rho=\sum_yp_y\ket y\bra y\otimes\varrho_y$. Because $K$ is an
		isometry, $S(\Gmap\rho)=S(\rho)$; because the state is block diagonal,
		$S(\Zmap\Gmap\rho)=H(\bm p)+\sum_yp_yS(\varrho_y)$. Subtracting gives
		Eq.~\eqref{eq:S5-4}.
	\end{proof}
	
	Two properties of Eq.~\eqref{eq:S5-4} matter. First, $f(\rho)\equiv
	D(\Gmap\rho\|\Zmap\Gmap\rho)$ is \emph{convex} in $\rho$: the relative entropy is
	jointly convex and $\Gmap,\Zmap$ are completely positive. Second, it replaces a
	relative entropy of $md\times md$ matrices by one $d\times d$ entropy and $m$
	conditional entropies of $d\times d$ matrices, which reduces the computational
	cost by two orders of magnitude and avoids evaluating a logarithm at
	near-zero eigenvalues.
	
	\subsection{Convex program and gradient}\label{sec:S5-3}
	
	Collecting the $81$ constraint operators into a single index
	$\Gamma_i=\hat O_j\otimes\hat O_k$, $i=1,\dots,M$ with $M=81$ and
	$\gamma_i=\Tr(\rho_{\mathrm{honest}}\Gamma_i)$, the feasible set of
	Eq.~\eqref{eq:S2-4} reads
	\begin{equation}
		\Sset=\bigl\{\rho\succeq0\ \big|\ \Tr(\rho\Gamma_i)=\gamma_i,\ i=1,\dots,M\bigr\},
		\label{eq:S5-6}
	\end{equation}
	with $\Gamma_1=\hat I\otimes\hat I$ fixing the trace, and the security problem is
	\begin{equation}
		\begin{aligned}
			\text{minimize}\quad & D\bigl(\Gmap\rho\,\big\|\,\Zmap\Gmap\rho\bigr)\\
			\text{subject to}\quad & \Tr(\rho\Gamma_i)=\gamma_i,\quad i=1,\dots,M,\\
			& \rho\succeq0 .
		\end{aligned}
		\label{eq:S5-7}
	\end{equation}
	The objective is a composition of the quantum relative entropy with linear maps;
	it is convex, the constraints are linear matrix equalities, and the feasible set
	is the intersection of the positive semidefinite cone with an affine subspace.
	Equation~\eqref{eq:S5-7} is therefore a nonlinear SDP with a reliable global
	optimum.
	
	The gradient follows from the isometry. Let $B$ be the $md\times d$ matrix
	obtained by stacking the blocks $M_y=I_A\otimes\sqrt{R_y}$, so that
	$\Gmap(\rho)=B\rho B^\dagger$ and $B^\dagger B=I$. Since
	$\Gmap^*(X)=B^\dagger XB$ and $B^\dagger\log(B\rho B^\dagger)B=\log\rho$,
	\begin{equation}
		\begin{gathered}
			\nabla f(\rho)=\frac{1}{\ln2}\Biggl[\log\rho
			-\sum_{y=0}^{m-1}M_y^\dagger\log D_{yy}\,M_y\Biggr],
			\\[2pt] D_{yy}=M_y\rho M_y^\dagger .
		\end{gathered}
		\label{eq:S5-8}
	\end{equation}
	The factor $1/\ln2$ accounts for $f$ being measured in bits. Evaluating
	Eq.~\eqref{eq:S5-8} requires one $d\times d$ and $m$ block logarithms instead of
	a logarithm of the $md\times md$ matrix $\Gmap\rho$, which for $m=16$ and
	$d=36$ has $540$ zero eigenvalues that are numerically truncated to
	$\log\epsilon$; the reduced form is both faster and stable.
	
	\subsection{Frank--Wolfe iteration and dual certificate}\label{sec:S5-4}
	
	Equation~\eqref{eq:S5-7} is solved by Frank--Wolfe iteration. At
	a feasible point $\rho_k$ the objective is linearized,
	\begin{equation}
		X_k=\arg\min_{X\in\Sset}\Tr\bigl[\nabla f(\rho_k)X\bigr],
		\label{eq:S5-9}
	\end{equation}
	a linear SDP over the same affine slice, followed by an exact one-dimensional
	search
	\begin{equation}
		\begin{gathered}
			t_k=\arg\min_{t\in[0,1]}f\bigl((1-t)\rho_k+tX_k\bigr),\\[2pt]
			\rho_{k+1}=(1-t_k)\rho_k+t_kX_k .
		\end{gathered}
		\label{eq:S5-10}
	\end{equation}
	The standard Frank--Wolfe rate is $\mathcal{O}(1/k)$. The dual gap
	\begin{equation}
		\mathrm{gap}_k=-\Tr\bigl[\nabla f(\rho_k)(X_k-\rho_k)\bigr]\ \ge\ f(\rho_k)-f^*
		\label{eq:S5-11}
	\end{equation}
	certifies a lower bound, $f^*\ge f(\rho_k)-\mathrm{gap}_k$, so that both a
	feasible value and a certified value can be reported:
	\begin{equation}
		\begin{gathered}
			K_{\mathrm{upper}}=\Psuc\bigl[f(\rho_k)-\dEC\bigr],\\[2pt]
			K_{\mathrm{lower}}=\Psuc\bigl[f(\rho_k)-\mathrm{gap}_k-\dEC\bigr].
		\end{gathered}
		\label{eq:S5-12}
	\end{equation}
	The two bracket the optimum and coincide as the iteration converges. For the
	hard-cutoff calculation with $60$ iterations the gap is $3$--$6\times10^{-4}$ in
	$f$, which translates into $0.4\%$ of $K$ at 300~km and about $3\%$ at 450~km.

	\section{Fock-space representation of operators}\label{sec:S6}
	
	\subsection{Basic operators}\label{sec:S6-1}
	
	This section collects the matrix elements of all operators used in the main
	text in the photon-number basis $\{\ket n\}_{n=0}^{\infty}$, together with the
	explicit forms of the region operators, the beam splitter, the loss channel, and
	the Gaussian channel with transmittance and excess noise. We use
	$\hat a\ket n=\sqrt n\ket{n-1}$, $\ad\ket n=\sqrt{n+1}\ket{n+1}$, and
	$\hat n\ket n=n\ket n$, with the quadratures
	$\hat q=(\hat a+\ad)/\sqrt2$ and $\hat p=-i(\hat a-\ad)/\sqrt2$, so that the
	shot noise is $1/2$. This yields
	\begin{align}
		\bra m\hat a\ket n&=\sqrt n\,\delta_{m,n-1},\label{eq:S6-1}\\
		\bra m\ad\ket n&=\sqrt{n+1}\,\delta_{m,n+1},\\
		\bra m\hat q\ket n&=\tfrac{1}{\sqrt2}\bigl(\sqrt n\,\delta_{m,n-1}\notag\\
		&\qquad+\sqrt{n+1}\,\delta_{m,n+1}\bigr),\label{eq:S6-2}\\
		\bra m\hat p\ket n&=\tfrac{i}{\sqrt2}\bigl(\sqrt{n+1}\,\delta_{m,n+1}\notag\\
		&\qquad-\sqrt n\,\delta_{m,n-1}\bigr).\label{eq:S6-3}
	\end{align}
	The second-order operators are expanded as
	$\hat q^2=\tfrac12(\hat a^2+{\ad}^2+2\hat n+1)$ and
	$\hat p^2=\tfrac12(2\hat n+1-\hat a^2-{\ad}^2)$, which gives
	\begin{equation}\label{eq:S6-4}
		\bra m\hat q^2\ket n=
		\begin{cases}
			n+\tfrac12, & m=n,\\[2pt]
			\tfrac12\sqrt{(n+1)(n+2)}, & m=n+2,\\[2pt]
			\tfrac12\sqrt{(m+1)(m+2)}, & n=m+2,\\[2pt]
			0, & \text{otherwise},
		\end{cases}
	\end{equation}
	\begin{equation}\label{eq:S6-5}
		\bra m\hat p^2\ket n=
		\begin{cases}
			n+\tfrac12, & m=n,\\[2pt]
			-\tfrac12\sqrt{(n+1)(n+2)}, & m=n+2,\\[2pt]
			-\tfrac12\sqrt{(m+1)(m+2)}, & n=m+2,\\[2pt]
			0, & \text{otherwise}.
		\end{cases}
	\end{equation}
	The photon-number moments $\hat n^k$ are diagonal in the Fock basis,
	$(\hat n^k)_{nn}=n^k$.
	
	\subsection{Higher-order and constraint operators}\label{sec:S6-2}
	
	For $m,n\ge0$, using $\hat a^{\,n}\ket l=\sqrt{l!/(l-n)!}\,\ket{l-n}$ for
	$l\ge n$, one obtains
	\begin{equation}\label{eq:S6-6}
		\bra k{\ad}^{\,m}\hat a^{\,n}\ket l
		=\frac{\sqrt{k!\,l!}}{(l-n)!}\,\delta_{k,\,l-n+m},
		\qquad l\ge n,
	\end{equation}
	together with the counterpart obtained by exchanging $m\leftrightarrow n$.
	Hence
	\begin{equation}\label{eq:S6-7}
		\bra k\hat Q_{(m,n)}\ket l
		=\frac{\sqrt{k!\,l!}}{(l-n)!}\,\delta_{k,l-n+m}
		+\frac{\sqrt{k!\,l!}}{(l-m)!}\,\delta_{k,l-m+n},
	\end{equation}
	\begin{equation}
		\begin{split}
			\bra k\hat P_{(m,n)}\ket l
			=i\Bigl[&\frac{\sqrt{k!\,l!}}{(l-n)!}\,\delta_{k,l-n+m}\\
			&-\frac{\sqrt{k!\,l!}}{(l-m)!}\,\delta_{k,l-m+n}\Bigr],
		\end{split}
		\label{eq:S6-8}
	\end{equation}
	where $\hat Q_{(m,n)}={\ad}^{\,m}\hat a^{\,n}+{\ad}^{\,n}\hat a^{\,m}$ and
	$\hat P_{(m,n)}=i({\ad}^{\,m}\hat a^{\,n}-{\ad}^{\,n}\hat a^{\,m})$; in
	Eqs.~\eqref{eq:S6-6}--\eqref{eq:S6-8} each term is understood to vanish unless
	the argument of the corresponding factorial is nonnegative, i.e., $l\ge n$ and
	$l\ge m$, respectively. Equations~\eqref{eq:S6-7} and~\eqref{eq:S6-8} show that
	$|\Delta n|=|m-n|$: $\hat Q_{(2,1)}$, $\hat P_{(2,1)}$, $\hat Q_{(3,2)}$, and
	$\hat P_{(3,2)}$ connect only states with $|\Delta n|=1$; the same holds for
	$\hat q$ and $\hat p$ [Eqs.~\eqref{eq:S6-2} and~\eqref{eq:S6-3}]; and
	$\hat q^2,\hat p^2$ connect $|\Delta n|\in\{0,2\}$. Table~\ref{tab:S6-1}
	summarizes the band structure of the nine constraint operators.
	
	\begin{table}[h]
		\centering
		\small
		\caption{Connection range of the nine constraint operators in the Fock basis.
			Direct products $\hat O_i\otimes\hat O_j$ therefore cover all in-band elements
			with $|\Delta a|,|\Delta b|\le2$.}
		\label{tab:S6-1}
		\begin{tabular}{@{}lcc@{}}
			\toprule
			Operator & $|\Delta n|$ & Remark\\
			\midrule
			$\hat I$ & $0$ & Normalization\\
			$\hat q,\ \hat p$ & $1$ & First-order coherent terms\\
			$\hat Q_{(2,1)},\ \hat P_{(2,1)}$ & $1$ & Second-order coherent terms\\
			$\hat Q_{(3,2)},\ \hat P_{(3,2)}$ & $1$ & Third-order coherent terms\\
			$\hat q^2,\ \hat p^2$ & $0,2$ & Diagonal and squeezing terms\\
			\bottomrule
		\end{tabular}
	\end{table}
	
	All the matrix elements above are exact in the infinite-dimensional Fock basis
	and involve no truncation. Restricting them to $n\le \Nc$ is only a
	finite-dimensional numerical representation; the contribution of the discarded
	$n>\Nc$ part to expectation values is controlled by the tail weight $W$ and the
	per-operator block bounds $\epsilon_i$ derived in the dimension-reduction
	section of this Supplemental Material. For Gaussian states, the moments of
	$q,p,q^2,p^2$ and of $\hat Q_{(m,n)},\hat P_{(m,n)}$ can also be computed
	directly from the covariance matrix by Wick's theorem, with no truncation at
	all.
	
	\subsection{Beam splitter, loss channel, and Gaussian channel}\label{sec:S6-3}
	
	A beam splitter of transmittance $\tau$ is described by
	\begin{equation}\label{eq:S6-9}
		U_\tau=e^{\theta(\ad\hat b-\hat a\hat b^\dagger)},
		\qquad \cos^2\theta=\tau,
	\end{equation}
	and its action on the mode operators is
	\begin{equation}\label{eq:S6-10}
		U_\tau\hat aU_\tau^\dagger=\hat a\cos\theta+\hat b\sin\theta,\qquad
		U_\tau\hat bU_\tau^\dagger=\hat b\cos\theta-\hat a\sin\theta .
	\end{equation}
	For $\tau=1/2$ ($\theta=\pi/4$) the output modes satisfy
	$\hat c=(\hat a+\hat b)/\sqrt2$ and $\hat d=(\hat b-\hat a)/\sqrt2$, the mixing
	used at the interference stage of the main text. Expanding
	$({\ad})^m(\hat b^\dagger)^n/\sqrt{m!n!}$ with
	$\ad=(\hat c^\dagger-\hat d^\dagger)/\sqrt2$ and
	$\hat b^\dagger=(\hat c^\dagger+\hat d^\dagger)/\sqrt2$ gives the explicit
	$50{:}50$ matrix elements
	\begin{equation}
		\begin{split}
			\bra{m',n'}U_{1/2}\ket{m,n}
			={}&\delta_{m+n,m'+n'}\,2^{-\frac{m+n}{2}}
			\sqrt{\frac{m'!\,n'!}{m!\,n!}}\\
			&\times\sum_{k}(-1)^{n'-k}\binom{m}{n'-k}\binom{n}{k},
		\end{split}
		\label{eq:S6-11}
	\end{equation}
	where the sum runs over the range allowed by the nonvanishing binomial
	coefficients. For general $\tau$ it suffices to expand Eq.~\eqref{eq:S6-9}
	numerically in a truncated Fock space (numerical-details section of this
	Supplemental Material).
	
	Taking the other input of the beam splitter in the vacuum state and tracing it
	out yields the pure-loss channel
	\begin{equation}
		\begin{gathered}
			\Lambda_\tau(\rho)=\sum_{k=0}^{\infty}B_k\rho B_k^\dagger,\\[2pt]
			B_k=\sum_{n=0}^{\infty}\sqrt{\binom{n+k}{k}\tau^{n}(1-\tau)^{k}}
			\,\ket n\bra{n+k},
		\end{gathered}
		\label{eq:S6-12}
	\end{equation}
	which is the starting point of the effective-channel description of the main
	text.
	For $\tau=1$ one has $B_0=I$; for $\tau=0$ one has $B_k=\ket0\bra k$, i.e.,
	all states are mapped to the vacuum. Equation~\eqref{eq:S6-12} also shows that
	the loss channel is Gaussian, with action on the covariance matrix
	$V\mapsto\tau V+\tfrac{1-\tau}{2}I$.
	
	\paragraph{Gaussian channel: transmittance and excess noise.}
	Replacing the idle port by a thermal state with mean photon number
	$\nbar_{\mathrm{anc}}$,
	\begin{equation}\label{eq:S6-13}
		\rho_{\mathrm{th}}(\nbar)=\frac{1}{\nbar+1}\sum_{m=0}^{\infty}
		\Bigl(\frac{\nbar}{\nbar+1}\Bigr)^{m}\ket m\bra m,
	\end{equation}
	gives the Gaussian channel $\Lambda_{\tau,\xi}$ with excess noise, which
	transforms the covariance matrix as
	\begin{equation}
		\begin{gathered}
			V\ \longmapsto\ \tau V+(1-\tau)\Bigl(\frac12+\nbar_{\mathrm{anc}}\Bigr)I\\
			=\tau\Bigl(V+\frac{\xi}{2}I\Bigr)+\frac{1-\tau}{2}I,\\[2pt]
			\nbar_{\mathrm{anc}}=\frac{\tau\xi}{2(1-\tau)},
		\end{gathered}
		\label{eq:S6-14}
	\end{equation}
	i.e., the covariance map of the transmittance--excess-noise channel adopted in
	the main text. For $\nbar_{\mathrm{anc}}=0$, Eq.~\eqref{eq:S6-14} reduces to
	pure loss, so that Eq.~\eqref{eq:S6-12} is its $\xi=0$ special case. In Fock
	space this channel is realized by a beam splitter acting on a thermal state, and
	the thermal state is a classical mixture of Fock states $\ket m$; by linearity
	of the process, the numerical evaluation can therefore weight a few
	deterministic branches according to the thermal distribution (the six-mode
	construction of the numerical-details section).
	
	We emphasize the input-referenced meaning of Eq.~\eqref{eq:S6-14}: $\xi$
	describes the extra noise \emph{entering} the channel, so it is unaffected by
	subsequent pure loss (transmittance-composition rule of the main text). Moving
	the term $\tfrac{\tau\xi}{2}I$ to the receiver instead gives an
	output-referenced noise; the two differ by a factor $\tau$ and must not be
	mixed.
	
	\subsection{Detection and region operators}\label{sec:S6-4}
	
	With the detector model of the main text, the no-click operator is diagonal in
	the Fock basis ($p_{\mathrm{DC}}$ is the dark-count probability and
	$\eta_{\mathrm c}$ the detection efficiency),
	\begin{equation}
		\begin{gathered}
			\bra m\hat N\ket n=(1-p_{\mathrm{DC}})(1-\eta_{\mathrm c})^n\,\delta_{mn},
			\\[2pt]
			\bra m\hat C\ket n=\bigl[1-(1-p_{\mathrm{DC}})(1-\eta_{\mathrm c})^n\bigr]\delta_{mn}.
		\end{gathered}
		\label{eq:S6-15}
	\end{equation}
	
	The region operators $R_j$ are the azimuthal sectors of the heterodyne POVM.
	The heterodyne POVM elements are
	$\pi^{-1}\ket{\gamma e^{i\theta}}\bra{\gamma e^{i\theta}}\gamma\dd\gamma\dd\theta$,
	hence
	\begin{equation}\label{eq:S6-16}
		R_j=\frac1\pi\int_0^\infty\!\!\gamma\,\dd\gamma
		\int_{\theta_j}^{\theta_j+2\pi/m}\!\!\dd\theta\;
		\ket{\gamma e^{i\theta}}\bra{\gamma e^{i\theta}} .
	\end{equation}
	Substituting
	$\bra n{\gamma e^{i\theta}}\rangle
	=e^{-\gamma^2/2}\gamma^n e^{-in\theta}/\sqrt{n!}$ and using
	$\int_0^\infty\gamma^{k+l+1}e^{-\gamma^2}\dd\gamma
	=\tfrac12\Gamma\!\bigl(\tfrac{k+l+2}{2}\bigr)$, one obtains $\bra kR_j\ket k=1/m$ and, for $k\ne l$,
	\begin{equation}
		\begin{split}
			\bra kR_j\ket l
			&=\frac{i\,\Gamma\!\bigl(\frac{k+l+2}{2}\bigr)}
			{2\pi(k-l)\sqrt{k!\,l!}}\\
			&\quad\times\Bigl(e^{i(k-l)\frac{(2j-1)\pi}{m}}
			-e^{i(k-l)\frac{(2j+1)\pi}{m}}\Bigr),
		\end{split}
		\label{eq:S6-17}
	\end{equation}
	where $\theta_j=(2j-1)\pi/m$ and $\Gamma$ is the Gamma function.
	Equation~\eqref{eq:S6-17} satisfies $R_j=R_j^\dagger$, $R_j\succeq0$, and
	$\sum_{j=0}^{m-1}R_j=I$; the numerical verification of the latter gives
	$\|\sum_jR_j-I\|_{\mathrm F}=3.7\times10^{-16}$.
	
	\subsection{Coherent states, Q function, and vacuum projection}\label{sec:S6-5}
	
	In the Fock basis a coherent state reads
	\begin{equation}\label{eq:S6-18}
		\ket\alpha=e^{-|\alpha|^2/2}\sum_{n=0}^{\infty}\frac{\alpha^n}{\sqrt{n!}}\ket n,
		\qquad
		\bra n\alpha\rangle=e^{-|\alpha|^2/2}\frac{\alpha^n}{\sqrt{n!}},
	\end{equation}
	so that $\av{\hat q}=\sqrt2\,\mathrm{Re}\,\alpha$ and
	$\av{\hat p}=\sqrt2\,\mathrm{Im}\,\alpha$.
	
	For an $n$-mode Gaussian state, denote the covariance matrix by $V$ (the
	vacuum covariance is $\tfrac12I$ in the convention fixed above) and the mean by
	$\mu$, and define the Q covariance
	\begin{equation}\label{eq:S6-19}
		S=V+\tfrac12 I .
	\end{equation}
	The Husimi function is then
	\begin{equation}\label{eq:S6-20}
		Q(\alpha)=\frac{1}{\pi^n\sqrt{\det S}}
		\exp\!\left[-\frac12(x-\mu)^T S^{-1}(x-\mu)\right],
	\end{equation}
	with $x=(\sqrt2\,\mathrm{Re}\,\alpha_1,\sqrt2\,\mathrm{Im}\,\alpha_1,\dots)$.
	As a vacuum check, $V=\tfrac12I$, $S=I$, and $\mu=0$, for which
	Eq.~\eqref{eq:S6-20} gives $Q(\alpha)=e^{-|\alpha|^2}/\pi$, in agreement with
	$\bra\alpha0\rangle\langle0\ket\alpha/\pi$.
	
	From $Q(\alpha)=\bra\alpha\rho\ket\alpha/\pi$ one obtains the vacuum projection
	formula
	\begin{equation}\label{eq:S6-21}
		\bra{0\cdots0}\rho\ket{0\cdots0}=\pi^nQ(0)
		=\frac{1}{\sqrt{\det S}},
	\end{equation}
	which requires $\mu=0$; for $\mu\ne0$ it must be multiplied by
	$\exp(-\tfrac12\mu^TS^{-1}\mu)$. In this protocol the TMSV state, the loss
	channel, and the beam splitter all preserve zero mean, so
	Eq.~\eqref{eq:S6-21} applies directly; this is the origin of
	$w_d=1/\sqrt{\det S_{dd}}$ and $w_{cd}=1/\sqrt{\det S_{cd,cd}}$ in the
	conditional state of the main text.
	
	Finally, the conditional-Gaussian formula of the main text follows from a
	Gaussian integration of the Q function: fixing a value on one mode amounts to
	evaluating the joint Q Gaussian at that variable, and the remainder is still
	Gaussian, with covariance and mean transformed as given there. Converting the Q
	covariance back via $V_{K|C}=S_{K|C}-\tfrac12I$ yields the covariance of the
	conditional state.

	\section{Analytic evaluation of the honest state}\label{sec:S9}
	
	
	\subsection{Covariance of the state}
	\label{sec:S9-1}
	
	We give here every step of the analytic evaluation of the honest state: the joint
	covariance matrix is assembled from the two-mode squeezed vacuum (TMSV), the Gaussian
	channel, and the beam splitter; the closed forms for the success probability and for
	the conditional state are then read off; and finally the entropies and the classical
	quantities are evaluated. Under a symmetric Gaussian channel $(\tau,\xi)$ every
	quantity has a simple closed form that can be checked term by term---for instance
	$w_d=1/[1+\tau(\nbar+\xi/2)]$ and $\Psuc\simeq2\tau(\nbar+\xi/2)$---with $\xi=0$
	recovering the pure-loss special case.
	
	\paragraph{(1) Two-mode squeezed vacuum.}
	For each arm, the TMSV covariance matrix in the mode ordering $(A,A')$ and $(B,B')$ is
	\begin{equation}
		\begin{gathered}
			V_{\mathrm{TMSV}}=
			\begin{pmatrix}
				vI_2 & zD\\
				zD & vI_2
			\end{pmatrix},
			\\[2pt]
			v=\nbar+\tfrac12,\quad z=\sqrt{\nbar(\nbar+1)},\quad D=\mathrm{diag}(1,-1).
		\end{gathered}
		\label{eq:S9-1}
	\end{equation}
	
	\paragraph{(2) Gaussian channel: transmittance and excess noise.}
	The signal modes $A'$ and $B'$ each pass through a Gaussian channel of total
	transmittance $\tau=\sqrt{\eta}\,\eta_{\mathrm c}$ (the fiber transmittance
	$\sqrt\eta$ and the detection efficiency $\eta_{\mathrm c}$ have been combined
	according to the transmittance-composition rule of the main text, with $\xi$
	unchanged), with input excess noise $\xi$. With the Gaussian-channel action
	$V\mapsto\tau V+\tfrac{1-\tau}{2}I+\tfrac{\tau\xi}{2}I$ adopted in the main text,
	acting on $A'$ alone gives
	\begin{equation}
		\begin{split}
			V_{AA'}&=
			\begin{pmatrix}
				vI_2 & \sqrt\tau\,zD\\[2pt]
				\sqrt\tau\,zD & \bigl(\tau v+\tfrac{1-\tau}{2}+\tfrac{\tau\xi}{2}\bigr)I_2
			\end{pmatrix}\\
			&=
			\begin{pmatrix}
				\bigl(\nbar+\tfrac12\bigr)I_2 & \sqrt\tau\,zD\\[2pt]
				\sqrt\tau\,zD & \bigl(\tau\nbar+\tfrac12+\tfrac{\tau\xi}{2}\bigr)I_2
			\end{pmatrix},
		\end{split}
		\label{eq:S9-2}
	\end{equation}
	so the mode reaching Charlie is a thermal state with mean photon number
	$\tau(\nbar+\xi/2)$: compared with pure loss it carries $\tau\xi/2$ additional
	noise photons, while the cross term $\sqrt\tau\,zD$ is unchanged (the excess noise
	is uncorrelated with the retained modes). For $\xi=0$, Eq.~\eqref{eq:S9-2} reduces
	to pure loss; the $B$ side is analogous.
	
	\paragraph{(3) Beam splitter.}
	The $50{:}50$ beam splitter is an orthogonal transformation on the quadratures:
	$c=(A'+B')/\sqrt2$ and $d=(A'-B')/\sqrt2$. Substituting Eq.~\eqref{eq:S9-2} yields
	(all means vanish, so the covariance matrix fully specifies the state)
	\begin{equation}
		\av{\hat n_c}=\av{\hat n_d}=\tau\Bigl(\nbar+\frac{\xi}{2}\Bigr),
		\qquad
		\mathrm{Cov}(c,d)=0,
		\label{eq:S9-3}
	\end{equation}
	together with the cross terms between the retained and the output modes (with
	$g=\sqrt{\tau/2}\,z$)
	\begin{equation}
		\begin{gathered}
			\mathrm{Cov}(A,c)=\mathrm{Cov}(A,d)=gD,\\[2pt]
			\mathrm{Cov}(B,c)=gD,\\[2pt]
			\mathrm{Cov}(B,d)=-gD .
		\end{gathered}
		\label{eq:S9-4}
	\end{equation}
	Note that $g$ is independent of $\xi$: the noise term does not enter the
	correlations between the signal and the retained modes.
	
	\paragraph{(4) Joint $Q$ covariance.}
	Arranging the four modes as $(A,B,c,d)$ and setting $S=V+\tfrac12 I_8$, and writing
	$\mu\equiv\tau\nbar$ and $\nu\equiv\tau\xi/2$, we obtain
	\begin{equation}
		S=
		\begin{pmatrix}
			(\nbar+1)I_4 & G\\[2pt]
			G^{T} & (1+\mu+\nu)I_4
		\end{pmatrix},
		\qquad
		G=
		\begin{pmatrix}
			gD & gD\\
			gD & -gD
		\end{pmatrix},
		\label{eq:S9-5}
	\end{equation}
	where we used $v+\tfrac12=\nbar+1$ and
	$\tau v+\tfrac{1-\tau}{2}+\tfrac{\tau\xi}{2}+\tfrac12=1+\tau(\nbar+\xi/2)$. This is
	the covariance matrix $S$ used for the state $\rho_{AB}$ and for the conditional
	Gaussian state in the main text.
	
	\subsection{Closed form of the success probability}
	\label{sec:S9-2}
	
	From Eq.~\eqref{eq:S9-5}, the principal submatrix of the $d$ mode and the principal
	submatrix of the two modes $(c,d)$ are both proportional to the identity:
	\begin{equation}
		S_{dd}=(1+\mu+\nu)I_2,\qquad
		S_{cd,cd}=(1+\mu+\nu)I_4,
		\label{eq:S9-6}
	\end{equation}
	hence
	\begin{equation}
		\begin{gathered}
			w_d=\frac{1}{\sqrt{\det S_{dd}}}=\frac{1}{1+\mu+\nu}
			=\frac{1}{1+\tau(\nbar+\xi/2)},
			\\[2pt]
			w_{cd}=\frac{1}{\sqrt{\det S_{cd,cd}}}=\frac{1}{(1+\mu+\nu)^2}.
		\end{gathered}
		\label{eq:S9-7}
	\end{equation}
	Substituting into the expression for $P_{10}$ of the main text,
	\begin{equation}
		P_{10}=\frac{1-p_{\mathrm{DC}}}{1+\mu+\nu}
		-\frac{(1-p_{\mathrm{DC}})^2}{(1+\mu+\nu)^2},
		\qquad
		\Psuc=2P_{10}.
		\label{eq:S9-8}
	\end{equation}
	For $p_{\mathrm{DC}}\to0$ one has
	$P_{10}=(\mu+\nu)/(1+\mu+\nu)^2$, and in the weak-light limit
	$\mu,\nu\ll1$
	\begin{equation}
		\begin{gathered}
			P_{10}\simeq\mu+\nu=\tau\Bigl(\nbar+\frac{\xi}{2}\Bigr),
			\\[2pt]
			\Psuc\simeq2\tau\Bigl(\nbar+\frac{\xi}{2}\Bigr)=2\nbar\tau+\tau\xi,
		\end{gathered}
		\label{eq:S9-9}
	\end{equation}
	in agreement with the weak-light success probability of the main text. For
	$\xi>0$, $\Psuc$ increases because additional noise photons are registered by the
	on-off detectors; this does not indicate an improved signal-to-noise ratio.
	
	As an example, at $L=300$~km, $\tau=\sqrt\eta\,\eta_{\mathrm c}=10^{-3}\times0.7
	=7\times10^{-4}$ with $\nbar=0.012$ and $\xi=0$, hence
	$\mu=8.4\times10^{-6}$, $w_d=0.9999916$, $w_{cd}=0.9999832$,
	$P_{10}=8.4\times10^{-6}$, and $\Psuc=1.68\times10^{-5}$, consistent with the
	values quoted in the main text.
	
	\subsection{Conditional state}
	\label{sec:S9-3}
	
	Applying the Schur complement to Eq.~\eqref{eq:S9-5} with
	$\kappa=\tau\nbar(\nbar+1)/[2(1+\mu+\nu)]$ gives
	\begin{equation}
		\begin{gathered}
			S_{AB|d}=
			\begin{pmatrix}
				(\nbar+1-\kappa)I_2 & \kappa I_2\\[2pt]
				\kappa I_2 & (\nbar+1-\kappa)I_2
			\end{pmatrix},
			\\[2pt]
			S_{AB|cd}=\frac{(\nbar+1)(1+\nu)}{1+\mu+\nu}\,I_4 .
		\end{gathered}
		\label{eq:S9-10}
	\end{equation}
	Converting to the ordinary covariance matrix $V_{K|C}=S_{K|C}-\tfrac12 I$ yields
	$\sigma_d$ and $\sigma_{cd}$. For the parameters of this work,
	$\kappa\approx4.2\times10^{-6}$, so the two conditional states are nearly
	identical: their diagonal blocks give the effective photon number
	\begin{equation}
		\begin{gathered}
			\nu_{\mathrm{eff}}=\frac{(\nbar+1)(1+\nu)}{1+\mu+\nu}-\frac12
			\approx0.512
			\\[2pt](L=300\ \mathrm{km},\ \nbar=0.012,\ \xi=0),
		\end{gathered}
		\label{eq:S9-11}
	\end{equation}
	i.e., the mean photon number of the conditional state is far above $\nbar$
	(by a factor of $\approx43$), yet the state is not a coherent state---it is the
	difference of two Gaussian states (the two-Gaussian decomposition established in
	the main text).
	
	For $\xi>0$, the ratio $(1+\nu)/(1+\mu+\nu)\approx1-\mu$ appearing in
	Eq.~\eqref{eq:S9-10} is almost independent of $\xi$, so the diagonal blocks of the
	two conditional states remain essentially unchanged; the effect of $\xi$ is
	concentrated in the weights $w_d$ and $w_{cd}$. Each of them changes only by
	$\mathcal O(\nu)$, but in the expression for $\rho_{AB}$ these changes nearly
	cancel (the denominator $P_{10}$ is also $\mathcal O(\mu)$), so the relative change
	is amplified to $\mathcal O(\nu/\mu)=\mathcal O(\xi/2\nbar)$; combined with the
	cancellation in $f-\dEC$ itself ($f-\dEC\ll f$), this produces the multiplicative
	penalty observed in the main-text section on excess noise. This also explains why
	the protocol's sensitivity to $\xi$ is about $1/(2\nbar)\simeq42$ times its
	sensitivity to a change of $2\nbar$: the denominator is only $0.024$.
	
	\paragraph{Substitution rule.}
	Comparing Eqs.~\eqref{eq:S9-7}--\eqref{eq:S9-10} with the pure-loss results shows
	that all closed forms follow from replacing $\tau\nbar$ by $\tau(\nbar+\xi/2)$ in
	the \emph{noise factor}, i.e., $\mu\mapsto\mu+\nu$; the numerator
	$\tau\nbar(\nbar+1)\propto g^2$ in $\kappa$ stays unchanged, because it describes
	the correlation between the signal and the retained modes, and additive noise does
	not alter this correlation. This is the precise meaning of the statement that
	``$\xi$ appears only in $w_d$, $w_{cd}$, $\Psuc$, and the denominator of
	$\kappa$.''
	
	\subsection{From the covariance matrix to Fock matrix elements}
	\label{sec:S9-4}
	
	Equations~\eqref{eq:S9-5}--\eqref{eq:S9-10} fully specify $\rho_{AB}$, but
	computing $S(\boldsymbol Y|E)$ requires its \emph{matrix elements}. We proceed by
	the six-mode construction of the numerical-details section: the TMSV, the loss,
	and the beam splitter are realized as a tensor network in a truncated Fock space,
	and the resulting matrix elements of $\rho_{AB}$ agree with the second moments of
	Eq.~\eqref{eq:S9-5} (numerically verified to $10^{-9}$; see the numerical-details
	section). Hence ``analytic evaluation'' means that the parameters of the state
	($w_d$, $w_{cd}$, $S$) are given by the closed forms of this section
	\emph{without solving any optimization}, and the honest state is then inserted
	directly into the entropy formulas; the only difference from the numerical
	computation is that the latter minimizes over the feasible set.
	
	\subsection{Entropies and classical quantities}
	\label{sec:S9-5}
	
	With the matrix elements of $\rho_{AB}$ at hand, we compute, following the entropy
	functional of the main text,
	\begin{equation}
		f(\rho_{\mathrm{honest}})
		=H(\boldsymbol p)+\sum_{y=0}^{m-1}p_yS(\varrho_y)-S(\rho_{\mathrm{honest}}),
		\label{eq:S9-12}
	\end{equation}
	where $p_y=\Tr[(I_A\otimes R_y)\rho_{\mathrm{honest}}]$ and
	$\varrho_y=M_y\rho_{\mathrm{honest}}M_y^\dagger/p_y$. Every term requires the
	eigendecomposition of a $36\times36$ matrix: one for $\rho_{\mathrm{honest}}$ and
	one for each of the $m=16$ states $\varrho_y$, i.e., $17$ in total.
	
	\begin{figure*}[t]
		\centering
		{\small (a)}\\[1pt]
		\includegraphics[width=0.88\textwidth]{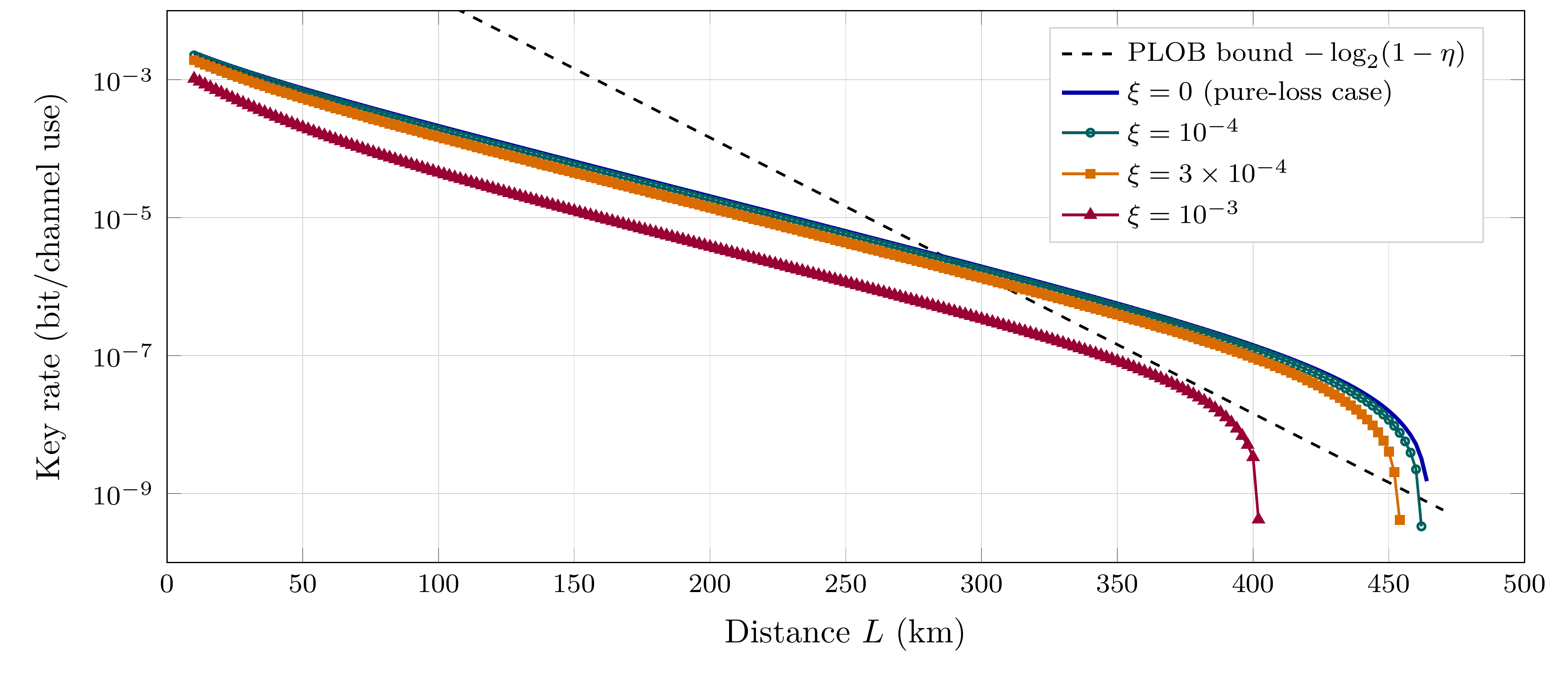}\\[5pt]
		{\small (b)}\\[1pt]
		\includegraphics[width=0.88\textwidth]{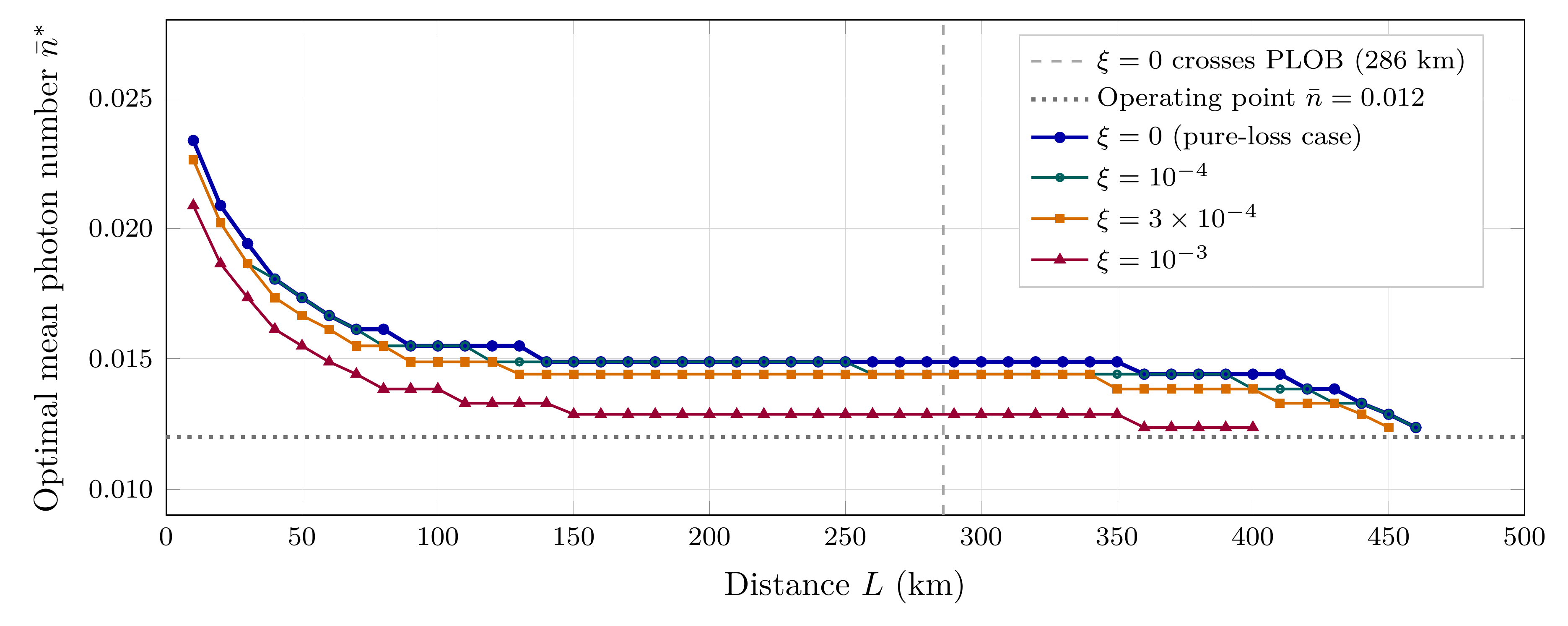}
		\caption{(a) Key rate versus distance for four values of the input-referred
			excess noise, with $\nbar$ optimized at each distance ($\eta_{\mathrm c}=0.7$,
			$p_{\mathrm{DC}}=10^{-8}$). Noise postpones the PLOB crossing from 286~km to
			292 and 303~km, and at $\xi=10^{-3}$ the curve stays below PLOB everywhere and
			vanishes at 403~km. (b) Optimal mean photon number versus distance; solid
			curves maximize the analytic rate. The dotted line marks $\nbar=0.012$; the
			gray dashed line marks the $\xi=0$ crossing at 286~km.}
		\label{fig:S-noise-nbar}
	\end{figure*}

	The classical quantities are obtained from the region operators:
	\begin{equation}
		\begin{aligned}
			p(x,y)&=\Tr\bigl[(R_x\otimes R_y)\rho_{\mathrm{honest}}\bigr],\\
			H(\boldsymbol Y)&=-\sum_yp_y\log_2p_y=\log_2m=\log_2 16=4~\mathrm{bit},
		\end{aligned}
		\label{eq:S9-13}
	\end{equation}
	\begin{equation}
		\begin{gathered}
			I(\boldsymbol X;\boldsymbol Y)=\sum_{x,y}p(x,y)\log_2\frac{p(x,y)}{p_xp_y},
			\\[2pt]
			\dEC=H(\boldsymbol Y)-\beta I(\boldsymbol X;\boldsymbol Y).
		\end{gathered}
		\label{eq:S9-14}
	\end{equation}
	Therefore
	\begin{equation}
		K_{\mathrm{ana}}=\Psuc\bigl[f(\rho_{\mathrm{honest}})-\dEC\bigr],
		\label{eq:S9-15}
	\end{equation}
	which is the analytic key rate of the main text. At the working point
	$L=300$~km, $\nbar=0.012$, $\xi=0$, one finds
	$I(\boldsymbol X;\boldsymbol Y)\approx0.237$ and hence
	$\dEC\approx3.7745$~bit for $\beta=0.95$.
	
	\subsection{Optimization of the modulation strength}
	\label{sec:S9-6}
	
	The mean photon number $\nbar$ enters $K_{\mathrm{ana}}$ through two competing
	effects: $\Psuc\propto\nbar$ (favorable), whereas $f-\dEC$ decreases as $\nbar$
	increases (unfavorable). Numerically we use a two-level search: first a logarithmic
	grid of $25$ points on $[0.004,0.06]$, then $9$ points within $\pm7\%$ of the
	optimum for refinement; each point is evaluated from
	Eqs.~\eqref{eq:S9-12}--\eqref{eq:S9-15}. The resulting optimum $\nbar^*$ forms a
	plateau ($\approx0.015$) from $70$ to $400$~km, rises to $0.023$ at short
	distances, and drops to $0.012$ near the cutoff---the result of the two competing
	effects balancing.

	\subsection{Noise and operating-point scans}\label{sec:S12-6}
	
	Figure~\ref{fig:S-noise-nbar}(a) shows the analytic rate versus distance for four
	values of the excess noise, and Fig.~\ref{fig:S-noise-nbar}(b) the corresponding
	optimal modulation strength. The optimum is a broad plateau
	($\nbar^*\approx0.015$) between $70$ and $400$~km, rises to $0.023$ at short
	distances, and falls to $0.012$ near the cutoff, where dark counts and
	reconciliation dominate; the dotted line marks the working point $\nbar=0.012$
	used throughout, and the gray vertical line the $\xi=0$ PLOB crossing at
	$286$~km.
	
	At the fixed working point $\nbar=0.012$ the relative discounts are
	$0.986$, $0.961$, $0.880$, $0.690$, and $0.177$ for $\xi=10^{-5}$,
	$3\times10^{-5}$, $10^{-4}$, $3\times10^{-4}$, and $10^{-3}$, so the
	often-quoted ``$12\%$ loss at $10^{-4}$ and $83\%$ loss at $10^{-3}$'' is
	recovered exactly.

	\section{Dimension reduction}\label{sec:S7}
	
	\subsection{The reduction theorem}\label{sec:S7-1}
	
	Let $\mathcal H_{\Nc}\subset\mathcal H_\infty$ be a finite subspace with projector
	$\proj$ and $\bar\proj=I-\proj$. Define the tail weight
	\begin{equation}
		W\ \ge\ \max_{\rho\in\Sset_\infty}\Tr[\rho\bar\proj],
		\label{eq:S7-1}
	\end{equation}
	and a finite-dimensional convex set $\Sset_{\Nc}\subseteq\mathcal D(\mathcal H_{\Nc})$
	that contains the projected feasible set,
	\begin{equation}
		\bigl\{\proj\rho\proj/\Tr(\proj\rho\proj):\ \rho\in\Sset_\infty\bigr\}
		\ \subseteq\ \Sset_{\Nc} .
		\label{eq:S7-2}
	\end{equation}
	Intuitively, $\Sset_{\Nc}$ is the projected feasible set: it must contain the
	projection of every admissible state, so its constraints can only be
	\emph{looser} than the original ones, never tighter.
	
	\begin{theorem}[Dimension reduction]\label{thm:dimred}
		Assume Eqs.~\eqref{eq:S7-1} and~\eqref{eq:S7-2}, and that for all
		$\rho\in\Sset_\infty$
		\begin{equation}
			f(\proj\rho\proj)-f(\rho)\ \le\ \Delta(W),
			\qquad f(\rho)\equiv S(\bm Y|E)_\rho .
			\label{eq:S7-3}
		\end{equation}
		Let $\rho_{\Nc}=\arg\min_{\rho\in\Sset_{\Nc}}f(\rho)$. Then
		\begin{equation}
			f(\rho_{\Nc})-\Delta(W)\ \le\ \min_{\rho\in\Sset_\infty}f(\rho).
			\label{eq:S7-4}
		\end{equation}
	\end{theorem}
	
	\begin{proof}
		Write $f^*=\min_{\Sset_\infty}f$, let $\rho_\infty$ be an optimal state,
		$w=\Tr[\rho_\infty\bar\proj]\le W$, and
		$\tilde\rho=\proj\rho_\infty\proj/(1-w)$. By Eq.~\eqref{eq:S7-2},
		$\tilde\rho\in\Sset_{\Nc}$, hence
		$f(\rho_{\Nc})=\min_{\Sset_{\Nc}}f\le f(\tilde\rho)$. By Eq.~\eqref{eq:S7-3} and
		Lemma~\ref{lem:cont} below, $f(\tilde\rho)\le f(\rho_\infty)+\Delta(W)$.
		Combining the two inequalities gives Eq.~\eqref{eq:S7-4}.
	\end{proof}
	
	The proof uses only two ingredients: the containment \eqref{eq:S7-2}, which
	requires that $\Sset_{\Nc}$ not be tighter than $\Sset_\infty$, and the continuity of
	$f$ in trace distance, which depends on $W$ and on the size of the key alphabet
	but not on the channel. The dimension $\Nc$ is therefore a convergence parameter,
	not a physical assumption: increasing $\Nc$ lowers $W$, hence $\Delta(W)$, and
	tightens the bound. Applied to the rate, the theorem gives
	\begin{equation}
		\Kcorr=\Psuc\bigl[f(\rho_{\Nc})-\Delta(W)-\dEC\bigr]\le K,
		\label{eq:S7-16}
	\end{equation}
	which differs from the hard-cutoff rate in three essential ways: the constraints
	are relaxed, so $\Sset_{\Nc}$ contains the projected feasible set and the direction
	of the bound is correct; the analytic correction $\Delta(W)$ is subtracted
	explicitly; and $\Nc$ is a convergence parameter, so that $\Kcorr$ approaches the
	uncorrected value $K_{\mathrm{uncorr}}=\Psuc[f(\rho_{\Nc})-\dEC]$ from below as $\Nc$
	grows. Only the corrected quantity is a security bound.
	
	\subsection{Continuity of the conditional entropy}\label{sec:S7-2}
	
	\begin{lemma}[Continuity]\label{lem:cont}
		Let $\rho,\sigma$ be states on $AB$ with $\tfrac12\|\rho-\sigma\|_1\le s$, and let
		$\{R_y\}_{y=0}^{m-1}$ be a POVM on $B$. Then
		\begin{equation}
			\bigl|f(\rho)-f(\sigma)\bigr|
			\le s\log_2m+(1+s)\,h\!\left(\frac{s}{1+s}\right),
			\label{eq:S7-5}
		\end{equation}
		with $f$ as in Eq.~\eqref{eq:S5-4} and $h$ the binary entropy.
	\end{lemma}
	
	\begin{proof}[Proof sketch]
		The Alicki--Fannes inequality controls the difference of $S(\rho)$ and of
		$S(\Zmap\Gmap\rho)$, and the conditional states $\varrho_y$ are controlled by
		their weighted continuity. The key point is that $\Zmap\Gmap$ is trace
		preserving, completely positive, and entropy non-increasing, so the trace
		distance between $\Zmap\Gmap\rho$ and $\Zmap\Gmap\sigma$ does not exceed
		$\tfrac12\|\rho-\sigma\|_1$. The difference of $H(\bm p)$ is controlled by
		$|p_y-p_y'|\le s$; summing over $m$ outcomes gives $s\log_2m$, while the
		conditional part gives $h[s/(1+s)]$. The complete proof is Theorem~2 of
		Upadhyaya \textit{et al.}
	\end{proof}
	
	The right-hand side of Eq.~\eqref{eq:S7-5} contains no detail of the state, the
	channel, or the detectors: it depends only on $s$ and $m$. This is why the
	cutoff-free statement can be separated numerically from everything else:
	changing $\Nc$ changes $W$, hence $s$, but not the inequality itself. With
	$s=\sqrt{2W-W^2}$ one obtains
	\begin{equation}
		\Delta(W)=s\log_2 m+(1+s)\,h\!\left(\frac{s}{1+s}\right),
		\label{eq:S7-6}
	\end{equation}
	which for $W\ll1$ behaves as $\Delta\simeq s\log_2m+h(s)$, the first term coming
	from the size of the key alphabet and the second from Eve's uncertainty. For
	$m=16$ and $W=6.07\times10^{-7}$ this gives $\Delta=0.0168$; for
	$W_{\mathrm{cal}}=10^{-10}$ it gives $\Delta=3.05\times10^{-4}$.
	
	\subsection{Computable upper bound on the tail weight}\label{sec:S7-3}
	
	Equation~\eqref{eq:S7-1} defines an SDP,
	\begin{equation}
		\begin{split}
			W_{\mathrm{SDP}}&=\max_{\rho\succeq0}\ \Tr[\rho\bar\proj_{\Nc}]\\
			&\quad\text{s.t.}\quad
			\Tr\rho=1,\ \ \Tr[\rho\Gamma_i]=\gamma_i,
		\end{split}
		\label{eq:S7-7}
	\end{equation}
	where $\{\Gamma_i\}$ contains the $81$ joint moments and the $12$ local
	photon-number moments. The constraints are affine and the objective linear, so
	this is a standard SDP; but its variable is still infinite dimensional, and it is
	solved numerically in an auxiliary space $N_{\max}$. The residual weight beyond
	$N_{\max}$ is bounded with the sixth-order Markov inequality: on the tail event
	$\{n\ge N_{\max}+1\}$ one has $\hat n^6\ge(N_{\max}+1)^6$, so
	\begin{equation}
		\Tr[\rho\,\bar\proj_{N_{\max}}]
		\le\frac{\av{\hat n_A^6}+\av{\hat n_B^6}}{(N_{\max}+1)^6},
		\label{eq:S7-8}
	\end{equation}
	where the last step uses the union bound over the two modes. Adding the two
	contributions,
	\begin{equation}
		W=W_{\mathrm{SDP}}(N_{\max})+
		\frac{\av{\hat n_A^6}+\av{\hat n_B^6}}{(N_{\max}+1)^6}.
		\label{eq:S7-9}
	\end{equation}
	Strictly, the derivation also requires the moment constraints of the tail SDP to
	be relaxed by the amount by which the moments of the truncated part can shift,
	which is $\mathcal{O}(W)$; the implementation fixes them at $\gamma_i$ with a
	numerical tolerance of $10^{-8}$. The resulting $W$ is therefore an upper bound
	\emph{to the accuracy of the moment tolerance} rather than a literal one. The
	effect of this approximation is quantified by the sensitivity
	\begin{equation}
		\frac{\dd\Delta}{\dd W}\simeq\frac{\log_2m+\log_2(1/s)}{s}
		\approx1.3\times10^{4}\quad(W=6\times10^{-7}),
		\label{eq:S7-10}
	\end{equation}
	so a $10\%$ change of $W$ changes $\Delta$ by about $7\times10^{-4}$ and
	$\Kcorr$ by about $1\%$; even a factor of two in $W$ only lowers $\Kcorr$ from
	$1.603\times10^{-6}$ to about $1.50\times10^{-6}$, still $1.04$ times PLOB. The
	conclusions are thus robust against the uncertainty in $W$, and making the bound
	literally strict requires only relaxing the moment tolerance of the tail SDP to
	$\mathcal{O}(W)$, at the price of a slightly larger $W_{\mathrm{SDP}}$.
	
	\emph{Why the local moments are necessary.} With only the $81$ low-order
	quadrature moments the tail weight cannot be pushed down. A numerical scan at
	$N_{\max}=10$ gives $W\approx5.3\times10^{-3}$ for the $81$ moments alone,
	corresponding to $\Delta\approx0.8$ and to a negative key rate; adding the
	second-order local moment $\hat n^2$ lowers it to $W\approx1.7\times10^{-4}$, and
	adding moments up to sixth order brings it to the $10^{-6}$ level. The reason is
	that quadrature moments constrain high photon numbers only through polynomially
	growing expectations, whereas $\hat n^6$ grows fastest in the tail and is
	therefore the most efficient suppressor of the tail weight. This is also why the
	Markov bound uses sixth order: higher orders give tighter bounds but demand
	better calibration.
	
	\subsection{Per-operator block bound for noncommuting moments}\label{sec:S7-4}
	
	The quadrature moments do not commute with $\proj$, so their constraints cannot
	simply be relaxed by $W$ as the local moments can. The following lemma supplies
	the per-operator relaxation.
	
	\begin{lemma}[Block bound]\label{lem:block}
		Let $\Gamma$ be Hermitian, $\proj$ a projector, and $\rho$ a state with
		$\Tr[\rho\bar\proj]\le W$ and $\Tr\rho=1$. Then
		\begin{equation}
			\bigl|\Tr[\rho\Gamma]-\Tr[\rho\proj\Gamma\proj]\bigr|
			\le2\|\proj\Gamma\bar\proj\|_\infty\sqrt W
			+\|\bar\proj\Gamma\bar\proj\|_\infty W .
			\label{eq:S7-11}
		\end{equation}
	\end{lemma}
	
	\begin{proof}
		Since $\proj\bar\proj=0$,
		$\Gamma=\proj\Gamma\proj+\proj\Gamma\bar\proj+\bar\proj\Gamma\proj
		+\bar\proj\Gamma\bar\proj$. For the cross terms the Cauchy--Schwarz inequality
		gives
		\begin{equation}
			\begin{split}
				\bigl|\Tr[\rho\proj\Gamma\bar\proj]\bigr|
				&\le\|\proj\Gamma\bar\proj\|_\infty
				\sqrt{\Tr[\rho\proj]\,\Tr[\rho\bar\proj]}\\
				&\le\|\proj\Gamma\bar\proj\|_\infty\sqrt W,
			\end{split}
		\end{equation}
		and the same bound holds for the other cross term, while
		$|\Tr[\rho\bar\proj\Gamma\bar\proj]|\le\|\bar\proj\Gamma\bar\proj\|_\infty W$.
		Adding the three inequalities proves Eq.~\eqref{eq:S7-11}.
	\end{proof}
	
	Normalizing $\Gamma_i=\hat O_i\otimes\hat O_j$ by its spectral norm and adding a
	numerical floor of $10^{-10}$ turns Eq.~\eqref{eq:S7-11} into
	\begin{equation}
		\epsilon_i=
		\frac{2\|\proj\Gamma_i\bar\proj\|_\infty\sqrt W
			+\|\bar\proj\Gamma_i\bar\proj\|_\infty W}{\|\Gamma_i\|_\infty}+10^{-10},
		\label{eq:S7-12}
	\end{equation}
	which is the relaxation used for the strict variant. Since $\sqrt W\gg W$ for
	$W\ll1$, the first term dominates,
	$\epsilon_i\simeq2\|\proj\Gamma_i\bar\proj\|_\infty\sqrt W/\|\Gamma_i\|_\infty$.
	This is the origin of the $\sqrt W$ scaling of the block bound, and of the fact
	that at $W=6\times10^{-7}$ the bounds are still of order $10^{-4}$.
	
	For $\hat q$ and $\hat q^2$ the block norms can be written explicitly. For a
	single mode truncated at $n\le \Nc$,
	\begin{equation}
		\begin{gathered}
			\|\proj\hat q\bar\proj\|_\infty=\sqrt{\frac{\Nc+1}{2}},\\[2pt]
			\|\proj\hat q^2\bar\proj\|_\infty=\frac12\sqrt{(\Nc+1)(\Nc+2)},
		\end{gathered}
		\label{eq:S7-13}
	\end{equation}
	because $\hat q$ connects only $\Nc\leftrightarrow\Nc+1$ and $\hat q^2$ connects
	$\Nc\leftrightarrow\Nc+2$ and $\Nc-1\leftrightarrow\Nc+1$; the block norms of
	$\hat p$ and $\hat p^2$ are the same. Higher-order operators thus lose a factor
	$\mathcal{O}(\sqrt{\Nc})$ more under truncation, which is why higher moments are
	more sensitive to the cutoff and why the local moments are needed to suppress
	$W$. Inserting Eq.~\eqref{eq:S7-13} into Eq.~\eqref{eq:S7-12} at $\Nc=8$ and
	$W=6.07\times10^{-7}$ gives a median of $2.65\times10^{-4}$ and a maximum of
	$7.06\times10^{-4}$ for the $81$ values of $\epsilon_i$; these are the
	quantitative estimates of the moment loss caused by truncating the operators to
	$d$ dimensions, and they enter $\Sset_{\Nc}$ as
	$|\Tr(\rho\Gamma_i)-\gamma_i|\le\epsilon_i$.
	
	\subsection{Normalization and trace relaxation}\label{sec:S7-5}
	
	The feasible set of Theorem~\ref{thm:dimred} allows
	$\Tr\tilde\rho\in[1-W,1]$, because the projected state has trace $1-w$. The
	numerical implementation fixes $\Tr\tilde\rho=1$ and optimizes the normalized
	state directly. The effect on the moments is bounded by
	\begin{equation}
		\bigl|\Tr[\tilde\rho\Gamma_i]-\Tr[\rho\Gamma_i]\bigr|\lesssim W\|\Gamma_i\|_\infty,
		\label{eq:S7-14}
	\end{equation}
	which at $W=6.07\times10^{-7}$ is $\mathcal{O}(W)$, far below the block bound
	$\epsilon_i\sim2.65\times10^{-4}$ at the same point, and even smaller at
	$W_{\mathrm{cal}}=10^{-10}$. Fixing the normalization therefore does not change
	the order of magnitude of any conclusion, but it is an implementation-level
	approximation that a literally strict treatment would replace by the interval
	form of $\Sset_{\Nc}$.
	
	\subsection{Strict relaxation: implementation and negative result}\label{sec:S7-6}
	
	Applying Lemma~\ref{lem:block} to all $81$ moments gives the fully strict
	relaxation. At $300$~km, $\Nc=8$, and $W=6.07\times10^{-7}$ the bounds have median
	$2.65\times10^{-4}$ and maximum $7.06\times10^{-4}$. Relaxing the constraints by
	these amounts lowers the SDP optimum from $f=3.887$ to $3.747$ and makes the key
	rate negative, $K_{\mathrm{uncorr}}=-4.72\times10^{-7}$ and
	$\Kcorr=-7.55\times10^{-7}$. Tightening the block bound artificially by a factor
	$100$ restores $\Kcorr=1.508\times10^{-6}$ ($1.045$ PLOB).
	
	This is not an implementation error but an informative negative result: for the
	honest state the true projection error is of order $10^{-14}$, so the block bound
	is about $10^{10}$ times too loose, and the optimizer exploits that freedom to
	lower $f$. With only the $81$ moments, a worst-case tail combined with the block
	bound therefore cannot certify a positive rate; making it work requires either a
	block bound tighter by two orders of magnitude or additional operators that
	directly constrain the low/high-photon coherence blocks.
	
	The alternative is to certify the tail independently. Suppose the source and
	channel model, or a photon-number-resolving monitor, certifies
	\begin{equation}
		\Tr[\rho\bar\proj_8]\ \le\ W_{\mathrm{cal}}=10^{-10}.
		\label{eq:S7-15}
	\end{equation}
	The state may still have infinite support; only its total tail probability is
	bounded. Then the median and maximum of $\epsilon_i$ drop to
	$3.40\times10^{-6}$ and $9.05\times10^{-6}$, the correction becomes
	$\Delta(W_{\mathrm{cal}})=3.05\times10^{-4}$, and the strict relaxation gives a
	positive rate at every distance considered, as reported in
	Table~\ref{tab:S7-1}.
	
	\begin{table}[h]
		\centering
		\caption{Strict relaxation with the calibrated tail $W_{\mathrm{cal}}=10^{-10}$
			at $\Nc=8$, $\nbar=0.012$, and $N_{\max}=15$. $K_{\mathrm{uncorr}}$ omits
			$\Delta$, $\Kcorr$ is Eq.~\eqref{eq:S7-6} combined with Eq.~\eqref{eq:S7-16}, and
			$\PLOB=-\log_2(1-\eta)$. All rates in bit per channel use.}
		\label{tab:S7-1}
		\footnotesize
		\begin{tabular}{@{}ccccc@{}}
			\toprule
			$L$ [km] & $K_{\mathrm{uncorr}}$ & $\Kcorr$ & $\PLOB$ & $\Kcorr/\PLOB$\\
			\midrule
			250 & $5.811\times10^{-6}$ & $5.794\times10^{-6}$ & $1.443\times10^{-5}$ & 0.402\\
			300 & $1.782\times10^{-6}$ & $1.777\times10^{-6}$ & $1.443\times10^{-6}$ & 1.232\\
			350 & $5.183\times10^{-7}$ & $5.167\times10^{-7}$ & $1.443\times10^{-7}$ & 3.581\\
			400 & $1.267\times10^{-7}$ & $1.262\times10^{-7}$ & $1.443\times10^{-8}$ & 8.747\\
			450 & $1.199\times10^{-8}$ & $1.182\times10^{-8}$ & $1.443\times10^{-9}$ & 8.192\\
			\bottomrule
		\end{tabular}
	\end{table}
	
	\subsection{Why the 81 moments are not enough}\label{sec:S7-7}
	
	The $81$ moments provide $81$ real numbers, whereas a $36\times36$ density matrix
	has $1296$ real degrees of freedom; even with the $12$ local moments the
	constraints are far fewer than the degrees of freedom. In the unconstrained
	directions Eve can move the state away from the honest one and increase her
	information. In the default path this freedom is confined to the submanifold on
	which the $81$ moments remain exact, so $f$ moves only from $3.8870$ to about
	$3.8868$ (a change of $K$ from $1.889\times10^{-6}$ to $1.886\times10^{-6}$);
	once the moments are allowed to float within $10^{-4}$, the room for deviation is
	far larger.
	
	Removing this relaxation requires one of two improvements: operators that
	directly constrain the low/high-photon coherence blocks, where the non-Gaussianity
	of the conditional state resides and which the $81$ moments only reach
	indirectly through traces; or higher-order local moments combined with tighter
	tail inequalities, for instance a combination of the Markov and Chebyshev bounds
	for $\hat n^k$. Neither changes the present framework; both only tighten
	$\Sset_{\Nc}$, and can therefore be composed directly with
	Theorem~\ref{thm:dimred}.

	\section{Numerical implementation and results}\label{sec:S8}
	
	\subsection{Parameters}\label{sec:S12-1}
	
	Unless stated otherwise the numerical examples use the parameters of
	Table~\ref{tab:S12-par}. The modulation strength $\nbar$ is optimized at every
	distance by a two-level search: a coarse logarithmic grid of $25$ points on
	$[0.004,0.06]$, followed by $9$ points within $\pm7\%$ of the coarse optimum.
	
	\begin{table}[t]
		\centering
		\small
		\small
		\caption{Default parameters of the numerical evaluation.}
		\label{tab:S12-par}
		\footnotesize
		\begin{tabular}{@{}ll@{}}
			\toprule
			Parameter & Value\\
			\midrule
			fibre loss & $0.2$~dB/km, $\eta=10^{-0.02L}$\\
			transmittance per arm & $\eta_A=\eta_B=\sqrt{\eta}$\\
			mean photon number & optimized ($0.012$ at the working point)\\
			detector efficiency & $\eta_{\mathrm c}=0.70$; scanned $0.3$--$0.9$\\
			dark counts & $p_{\mathrm{DC}}=10^{-8}$; scanned $10^{-8}$--$10^{-5}$\\
			sectors & $m=16$\\
			excess noise & $0$; scanned $10^{-5}$--$3\times10^{-3}$\\
			reconciliation efficiency & $\beta=0.95$\\
			hard cutoff & $\Nh=5$\\
			subspace dimension & $\Nc=5$--$8$\\
			tail SDP space & $\Nmax=15$\\
			local moments & $k\le6$\\
			certified scans & $W=10^{-6}$\\
			\bottomrule
		\end{tabular}
	\end{table}
	
	\subsection{Six-mode Fock-space construction of the conditional state}\label{sec:S8-1}
	
	Theorem~\ref{thm:twogauss} gives $\rho_{AB}$ analytically, but computing
	$S(\bm Y|E)$ requires its \emph{matrix elements}, and the Gaussian formalism
	provides only moments. The numerical implementation therefore represents the
	entire prepare-and-detect pipeline as a six-mode tensor network. The modes are
	\begin{equation}
		(A,\ A',\ E_A,\ B,\ B',\ E_B),
	\end{equation}
	where $A,B$ are the retained modes, $A',B'$ the sent modes, and $E_A,E_B$ the
	environment modes of the Gaussian channels (vacuum in the loss-only case).
	
	\emph{(1) Two-mode squeezed vacuum.} With
	$\ket{\mathrm{TMSV}}=\sum_n\sqrt{p_n}\ket n\ket n$, the state is diagonal in the
	Fock basis of $(A,A')$, with $\psi_{nn}=\sqrt{p_n}$ and $n\le \Nc$.
	
	\emph{(2) Gaussian channel.} For each index $a$ of the retained mode, the sent
	mode $A'$ is mixed with the environment $E_A$ on a beam splitter of transmittance
	$\tau=\sqrt{\eta}\,\eta_{\mathrm c}$ (the fibre transmittance and the detection
	efficiency are already merged according to Lemma~\ref{lem:gcomp}, so $\xi$ is
	unchanged). The initial environment state $\ket{n_{\mathrm e}}$ and the unitary
	$U_\tau=\exp[\theta(\ad\hat b-\hat a\hat b^\dagger)]$ with $\cos^2\theta=\tau$
	produce a three-index tensor $T^{(A)}_{a,a',e}$. A vacuum environment gives pure
	loss; a thermal mixture of $\ket{n_{\mathrm e}}$ with mean
	$\bar n_{\mathrm{anc}}=\tau\xi/[2(1-\tau)]$ realizes the input-referred excess
	noise of Eq.~\eqref{eq:S3-2}. Because the whole pipeline is linear in the state,
	the branches are simply summed with the thermal weights.
	
	\emph{(3) Interference.} The two three-index tensors are combined into a six-mode
	tensor, and the $50{:}50$ unitary $U_{1/2}$, a $D^2\times D^2$ matrix with
	$D=\Nc+1$, is applied to $(A',B')$; the outputs are denoted $(c,d)$.
	
	\emph{(4) Projection and subtraction.} The event $\hat N_d$ amounts to
	projecting $d$ onto vacuum: the index of $d$ is fixed at zero and a partial
	trace is taken over the remaining modes, giving an operator $\varrho_d$ on
	$(A,B)$. The event $\hat N_c\hat N_d$ projects both $c$ and $d$ onto vacuum and
	gives $\varrho_{cd}$. Hence
	\begin{equation}
		\begin{gathered}
			P_{10}=(1-p_{\mathrm{DC}})\Tr\varrho_d-(1-p_{\mathrm{DC}})^2\Tr\varrho_{cd},
			\\[2pt]
			\rho_{AB}=\frac{(1-p_{\mathrm{DC}})\varrho_d-(1-p_{\mathrm{DC}})^2\varrho_{cd}}{P_{10}},
		\end{gathered}
		\label{eq:S8-1}
	\end{equation}
	which is the operator version of Eq.~\eqref{eq:S7-16} and of
	Eq.~\eqref{eq:S4-8}.
	
	\emph{Size.} The total dimension is $(\Nc+1)^6$: $6^6=46656$ for $\Nc=5$, taking
	about $10$~ms per point, and $9^6\approx5.3\times10^5$ for $\Nc=8$, still within
	memory. Because the pipeline is linear, excess noise and phase noise only require
	computing several deterministic branches and summing them with weights; the
	tensor network does not have to be enlarged.
	
	\subsection{Objective and gradient}\label{sec:S8-2}
	
	Given $\rho$ ($36\times36$), first compute
	\begin{equation}
		\begin{gathered}
			p_y=\Tr\bigl[(I_A\otimes R_y)\rho\bigr],\\[2pt]
			D_{yy}=(I_A\otimes\sqrt{R_y})\rho(I_A\otimes\sqrt{R_y}),
		\end{gathered}
		\label{eq:S8-2}
	\end{equation}
	then the entropies of $\varrho_y=D_{yy}/p_y$ and
	\begin{equation}
		f(\rho)=H(\bm p)+\sum_{y=0}^{m-1}p_yS(\varrho_y)-S(\rho).
		\label{eq:S8-3}
	\end{equation}
	Every step is an eigendecomposition of a $36\times36$ Hermitian matrix, of which
	there are $1+m=17$ per evaluation. The gradient is
	Eq.~\eqref{eq:S5-8}, evaluated with the following safeguards: (i) every matrix
	is symmetrized as $(X+X^\dagger)/2$; (ii) eigenvalues are floored at $10^{-300}$
	to avoid $\log0$; (iii) after each iteration the state is mixed with $I/d$ as
	$\rho\leftarrow(1-10^{-12})\rho+10^{-12}I/d$, which keeps it strictly positive.
	Directly taking the logarithm of $\Gmap\rho$ ($576\times576$) would require
	handling $540$ zero eigenvalues and is two orders of magnitude slower.
	
	\subsection{Frank--Wolfe iteration and certificate}\label{sec:S8-3}
	
	\emph{Strictly feasible starting point.} Points on the boundary of the feasible
	set often have zero eigenvalues. The first step solves
	\begin{equation}
		\max_{\rho,t}\ t\quad\text{s.t.}\quad \rho\succeq tI,\ \rho\in\Sset,
		\label{eq:S8-4}
	\end{equation}
	which yields a point as positive definite as possible; alternatively one starts
	from the honest state, which is itself feasible, and mixes it with $I/d$ at the
	$10^{-10}$ level.
	
	\emph{Iteration.} At step $k$ the linearized SDP~\eqref{eq:S5-9} is solved with
	the gradient of Eq.~\eqref{eq:S5-8}, and a one-dimensional search is performed
	along $X_k-\rho_k$,
	\begin{equation}
		\begin{gathered}
			t_k=\arg\min_{t\in[0,1]}f\bigl((1-t)\rho_k+tX_k\bigr),
			\\[2pt]
			\rho_{k+1}=(1-t_k)\rho_k+t_kX_k .
		\end{gathered}
		\label{eq:S8-5}
	\end{equation}
	The line search uses the golden-section routine \texttt{fminbnd} of MATLAB with a
	tolerance of $10^{-6}$, and each subproblem is handed to Mosek. The
	standard Frank--Wolfe rate is $\mathcal{O}(1/k)$; $60$ iterations are used
	throughout, at which point the gap is $3$--$6\times10^{-4}$.
	
	\emph{Certificate.} By convexity the gap of Eq.~\eqref{eq:S5-11} bounds the
	distance to the optimum, so the pair of Eq.~\eqref{eq:S5-12} brackets the true
	value. The gap affects the rate more strongly at long distance: about $0.4\%$ of
	$K$ at 300~km and about $3\%$ at 450~km.
	
	\subsection{Tail SDP and the correction}\label{sec:S8-5}
	
	The tail SDP of Eq.~\eqref{eq:S7-7} is solved in the auxiliary space
	$N_{\max}=15$, with a $256\times256$ Hermitian variable and $81+12=93$
	constraints imposed with a tolerance of $10^{-8}$. Adding the Markov residual of
	Eq.~\eqref{eq:S7-8} gives $W$, and
	\begin{equation}
		\begin{gathered}
			\Delta(W)=s\log_2m+(1+s)\,h\!\left(\frac{s}{1+s}\right),
			\\[2pt] s=\sqrt{2W-W^2}.
		\end{gathered}
		\label{eq:S8-6}
	\end{equation}
	The fully strict path additionally requires the $81$ values of
	Eq.~\eqref{eq:S7-12}: for each $\Gamma_i$ three spectral norms
	($\proj\Gamma_i\bar\proj$, $\bar\proj\Gamma_i\bar\proj$, and $\Gamma_i$) are
	computed, i.e.\ $243$ singular value decompositions of $36\times36$ matrices,
	which takes less than one second.
	
	\subsection{Validation and error sources}\label{sec:S8-6}
	
	Table~\ref{tab:S8-1} collects the checks of the implementation. The region
	operators form a POVM to machine precision; the decomposition
	Eq.~\eqref{eq:S5-4} agrees with a direct $576\times576$ relative-entropy
	calculation to $1.8\times10^{-10}$; the gradient agrees with a finite-difference
	derivative to a relative error of $10^{-5}$; the moment violation of the SDP
	solution is below $10^{-7}$; and the numerical points never exceed the analytic
	value, consistent with the hierarchy $K\le K_{\mathrm{ana}}$.
	
	\begin{table}[h]
		\centering
		\caption{Validation of the numerical implementation at $300$~km and
			$\nbar=0.012$.}
		\label{tab:S8-1}
		\begin{tabular}{@{}p{4.9cm}c@{}}
			\toprule
			Check & Result\\
			\midrule
			$\bigl\|\sum_yR_y-I\bigr\|_{\mathrm F}$ & $3.7\times10^{-16}$\\
			$f$ from Eq.~\eqref{eq:S5-4} vs $576\times576$ direct evaluation & $1.8\times10^{-10}$\\
			gradient vs finite differences (relative error) & $\sim10^{-5}$\\
			maximum moment violation of the SDP solution & $<10^{-7}$\\
			smallest eigenvalue of the strictly feasible point & $2.8\times10^{-12}$\\
			$K$ for $\Nh=4,5,6$ ($10^{-6}$) & $1.597,\ 1.553,\ 1.513$\\
			\bottomrule
		\end{tabular}
	\end{table}
	
	Three implementation-level remarks are in order.
	
	\emph{Subtraction of large numbers.} $P_{10}$ is the difference of two
	$\mathcal{O}(1)$ quantities whose difference is about $10^{-5}$, so about five
	decimal digits are lost in double precision; in the region $K<10^{-8}$ the
	quantity $f-\dEC$ is also a difference of large numbers, and its relative error
	is amplified. Points beyond 450~km should therefore be read as order-of-magnitude
	estimates rather than as three-digit predictions.
	
	\emph{Convergence in the truncation parameters.} Both $\Nc$ and $N_{\max}$ are
	parameters. Increasing $\Nc$ from $5$ to $8$ gives the convergence reported in the
	main text; changing $N_{\max}$ from $12$ to $15$ changes $W$ by less than $10\%$;
	and the hard-cutoff dimension $\Nh=4,5,6$ changes $K$ by less than $3\%$.
	
	\emph{Solver tolerances.} The CVX-Mosek interface enforces the equality
	constraints to about $10^{-8}$, far below the $10^{-4}$ scale that matters here.
	The Frank--Wolfe gap is a more realistic error indicator than the solver
	tolerance, which is why every point reports the interval of
	Eq.~\eqref{eq:S5-12}.
	
	\subsection{Complexity and run time}\label{sec:S8-7}
	
	Table~\ref{tab:S8-2} lists the size and duration of the numerical tasks with CVX 2.2 and Mosek 9.1.9.
	
	\begin{table}[h]
		\centering
		\caption{Size and run time of the numerical tasks.}
		\label{tab:S8-2}
		\footnotesize
		\begin{tabular}{@{}p{3.7cm}cc@{}}
			\toprule
			Task & Size & Time\\
			\midrule
			analytic curve ($23$ distances, $\nbar$ optimized) & $34$ states per distance & $\sim10$~s\\
			single hard-cutoff SDP ($60$ FW steps) & $36\times36$, $81$ constraints & $\sim20$~s\\
			single dimension-reduced SDP ($30$ FW steps) & as above $+$ tail SDP & $60$--$100$~s\\
			scan $\Nc=5$--$8$ & $4$ points & $5$--$7$~min\\
			distance curve ($5$--$10$ points) & $20$ FW steps per point & $6$--$13$~min\\
			\bottomrule
		\end{tabular}
	\end{table}
	
	\begin{figure*}[t]
		\centering
		{\small (a)}\\[1pt]
		\includegraphics[width=0.8\textwidth]{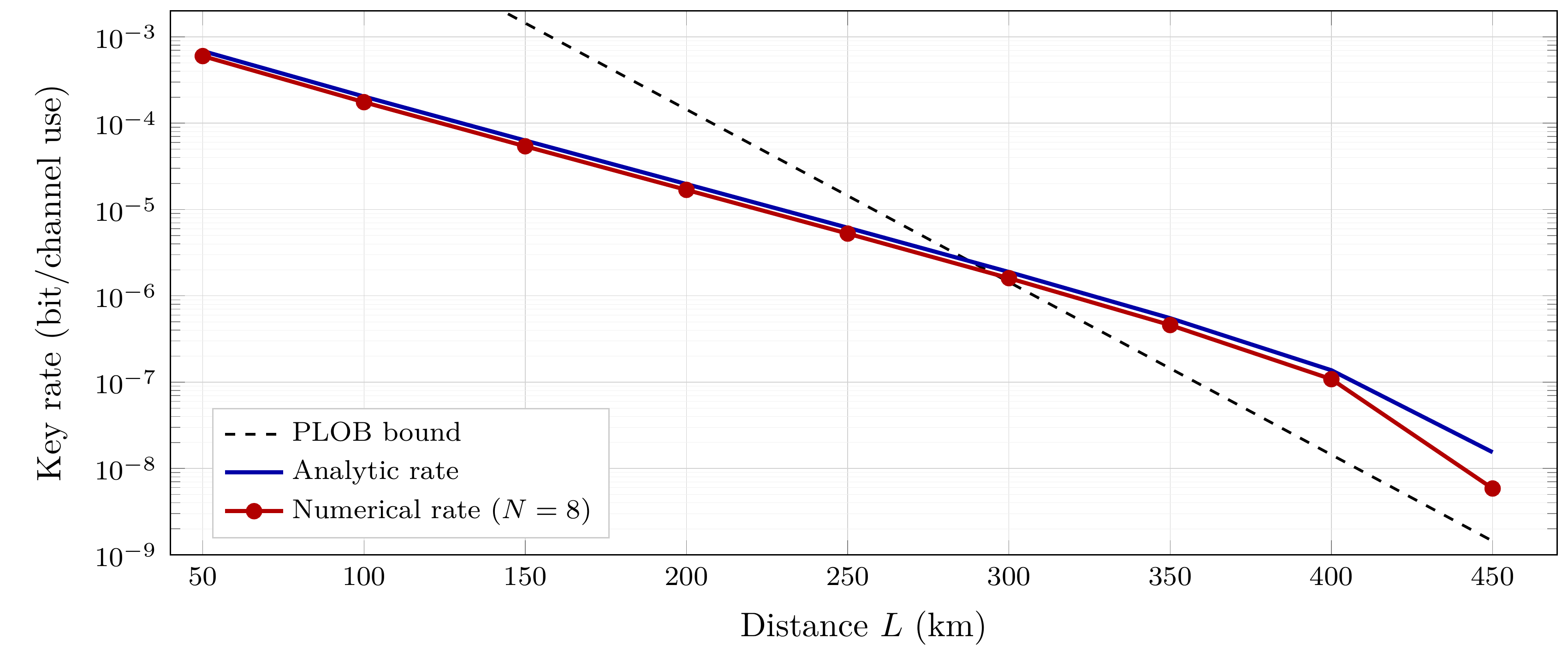}\\[5pt]
		{\small (b)}\\[1pt]
		\includegraphics[width=0.8\textwidth]{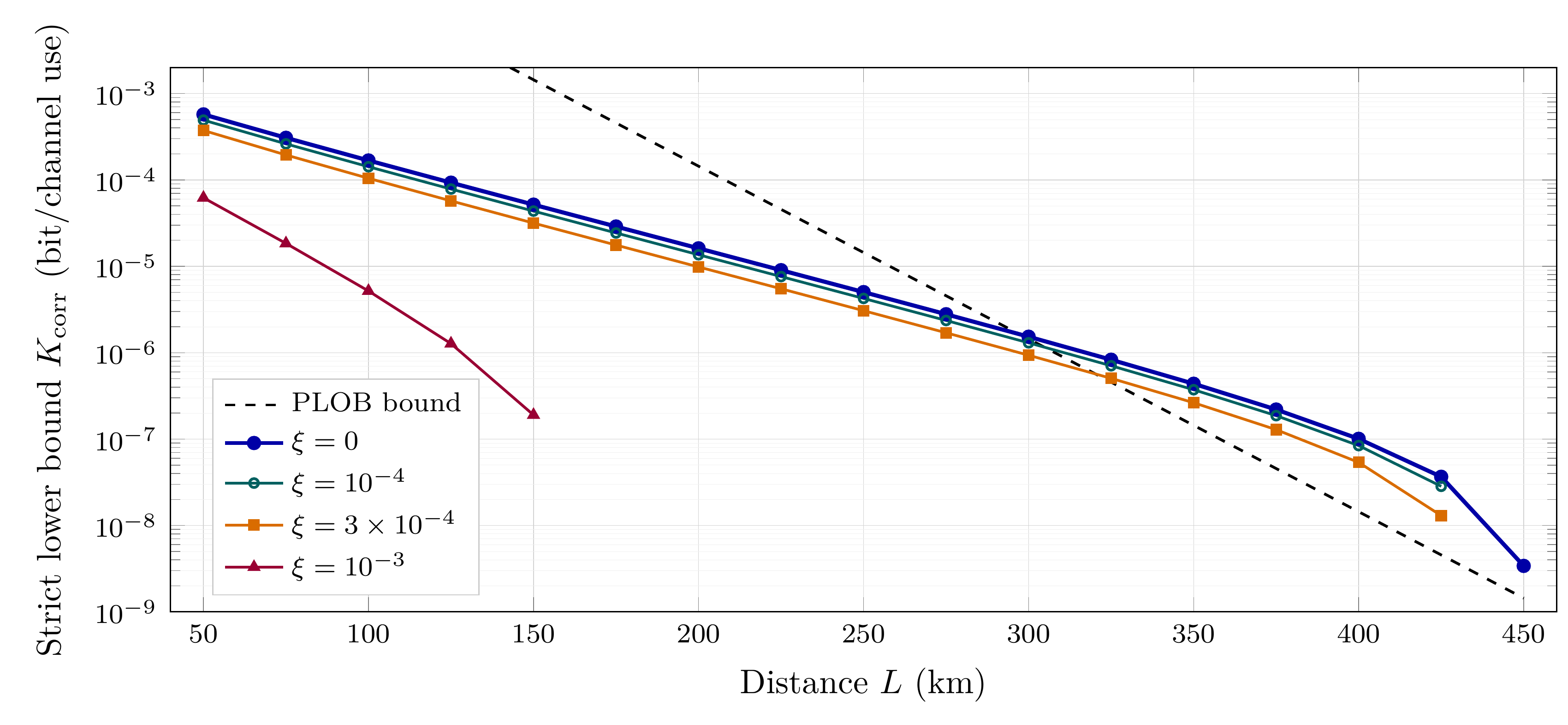}
		\caption{(a) Analytic rate (blue) versus the dimension-reduced lower bound
			$\Kcorr$ (red, $\Nc=8$, $\nbar=0.012$, $N_{\max}=15$); the certified curve is
			$13$--$15\%$ below the analytic one between 50 and 300~km and crosses PLOB at
			295~km instead of 288~km. (b) Certified rate versus distance for four
			excess-noise values ($W=10^{-6}$). The crossings move
			$297\to305\to320$~km; for $\xi=10^{-3}$ the rate is positive only below
			150~km.}
		\label{fig:S12-ana-strict}
	\end{figure*}
	
	\begin{figure*}[t]
		\centering
		{\small (a)}\\[1pt]
		\includegraphics[width=0.8\textwidth]{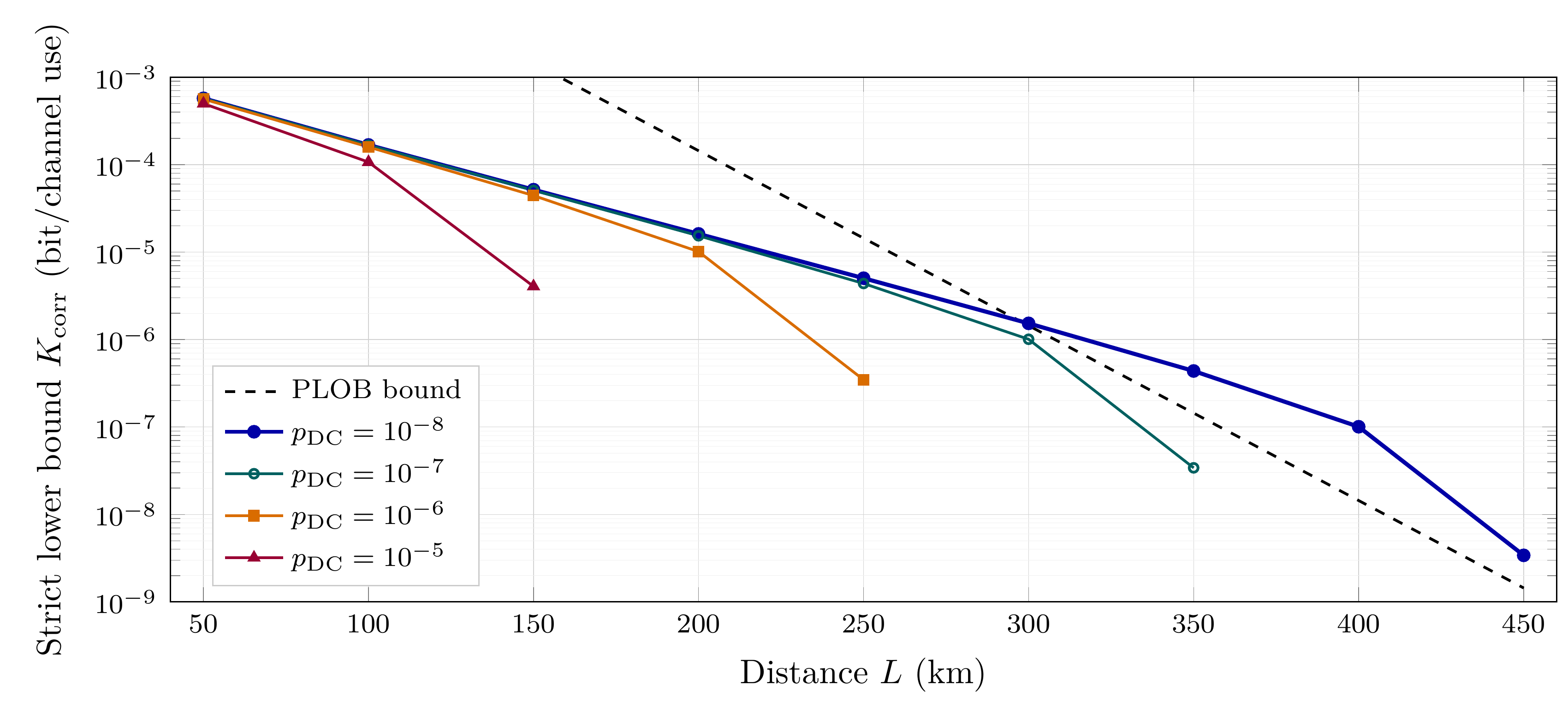}\\[5pt]
		{\small (b)}\\[1pt]
		\includegraphics[width=0.8\textwidth]{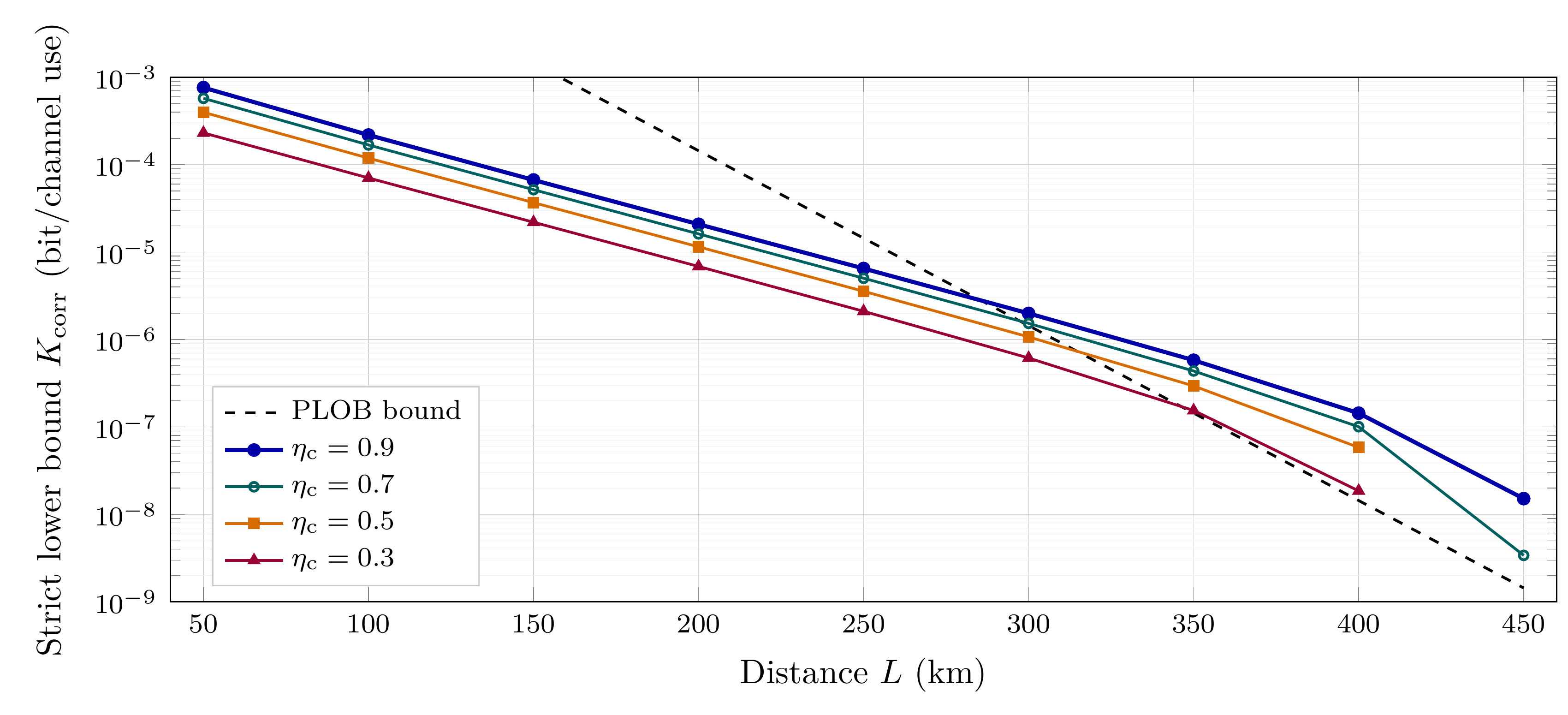}
		\caption{(a) Certified rate versus distance for four dark-count probabilities
			($\eta_{\mathrm c}=0.7$, $W=10^{-6}$); only $p_{\mathrm{DC}}=10^{-8}$ crosses
			PLOB, at 297~km. (b) Certified rate for four detector efficiencies
			($p_{\mathrm{DC}}=10^{-8}$, $W=10^{-6}$); lower $\eta_{\mathrm c}$ moves the
			PLOB crossing from 286 to 346~km but lowers the absolute rate by a factor
			$3.2$ at 300~km.}
		\label{fig:S12-dark-eff}
	\end{figure*}
	
	\subsection{Numerical versus analytic rates from dimension reduction}\label{sec:S12-7}
	
	The photon number cutoff calculation relies on the unphysical
	assumption. The dimension-reduction curve of Sec.~\ref{sec:S7} replaces that assumption by the certified tail $W=6.07\times10^{-7}$ and the correction $\Delta=0.0168$ at $\Nc=8$, and therefore gives a genuine lower bound. Figure~\ref{fig:S12-ana-strict}(a) compares it
	with the analytic curve at the fixed working point $\nbar=0.012$.
	
	The certified curve lies $13$--$15\%$ below the analytic one between $50$ and
	$300$~km and crosses PLOB at $295$~km instead of $288$~km; the gap deepens at
	long distance because both $f-\dEC$ and $\Kcorr$ become small, so a fixed error
	in $f$ is amplified. The Frank--Wolfe dual bound lies within $0.2\%$ of the
	feasible-point value, so the plotted curve is a verifiable lower bound rather
	than a fit.

	Increasing $\Nc$ from $5$ to $8$ reduces $W$ from
	$4.95\times10^{-6}$ to $6.07\times10^{-7}$, reduces $\Delta$ from
	$0.0433$ to $0.0168$, and raises $\Kcorr$ from $1.158\times10^{-6}$ to
	$1.603\times10^{-6}$, while $K_{\mathrm{uncorr}}$ stays at
	$1.886\times10^{-6}$; the entire $\Nc$ dependence therefore resides in the
	correction.
	
	\subsection{Certified performance versus excess noise}\label{sec:S12-8}
	
	The analytic sensitivity of Sec.~\ref{sec:S12-6} is an upper-bound statement:
	it inserts the honest state directly. To obtain a certified statement we repeat
	the dimension-reduction calculation at $\Nc=8$ for four values of $\xi$, fixing
	$\nbar=0.012$ and using $W=10^{-6}$, slightly above the data-driven
	$6.07\times10^{-7}$. This choice makes all curves here deliberately
	conservative.

	Already at $\xi=10^{-4}$ the certified $300$~km rate is below the repeaterless
	bound, whereas the analytic curve is still $1.19$ times PLOB: the worst-case
	optimization amplifies the cost of noise. The crossing distance increases with
	$\xi$ while the absolute rate decreases, so ``crossing PLOB later'' is not an
	improvement, and at $\xi=10^{-3}$ the certified advantage disappears entirely.
	The engineering requirement is therefore $\xi\lesssim10^{-4}$ for the analytic
	accounting and $\xi\lesssim10^{-5}$ for the certified one.
	
	\subsection{Dark counts and detector efficiency}\label{sec:S12-9}
	
	The same certified calculation can be used to quantify the two detector
	parameters. Figure~\ref{fig:S12-dark-eff}(a) scans the dark-count probability at
	$\eta_{\mathrm c}=0.7$, and Fig.~\ref{fig:S12-dark-eff}(b) scans the detector efficiency
	at $p_{\mathrm{DC}}=10^{-8}$; both use $\Nc=8$, $\nbar=0.012$, $\xi=0$, and
	$W=10^{-6}$.
	
	Dark counts enter twice. They increase $\Psuc$ (at $300$~km from
	$1.68\times10^{-5}$ to $3.68\times10^{-5}$ for $p_{\mathrm{DC}}=10^{-5}$) but
	carry no phase information, so the conditional entropy is diluted and $\dEC$
	becomes relatively heavier. The net effect is a lower rate and a shorter
	reach: only $p_{\mathrm{DC}}=10^{-8}$ crosses PLOB ($297$~km);
	$p_{\mathrm{DC}}=10^{-7}$ reaches $0.70$ PLOB at $300$~km and is positive up to
	$350$~km; $10^{-6}$ is already negative at $300$~km (its $250$~km value is
	$0.024$ PLOB); and $10^{-5}$ is positive only up to $150$~km.
	
	Detector efficiency acts through $\tau=\sqrt\eta\,\eta_{\mathrm c}$, i.e.\ it
	scales $\Psuc$ and the effective noise. Lower $\eta_{\mathrm c}$ shifts the
	crossing \emph{later} ($286\to297\to315\to346$~km for
	$\eta_{\mathrm c}=0.9,0.7,0.5,0.3$), because the protocol scales as
	$\sqrt{\eta\eta_{\mathrm c}}$ while PLOB scales as $\eta$; but the absolute
	rate drops much faster: at $300$~km the certified value falls from $1.38$ to
	$0.43$ times PLOB, and at $50$~km the four curves differ by a factor $3.3$.
	This is why the distance at which PLOB is crossed cannot be used alone as a
	performance figure, and why detector efficiency is one of the few parameters
	that improves both the rate and the reach.
	
	\subsection{Optimization of the certified modulation strength}\label{sec:S12-10}
	
	\begin{figure*}[t]
		\centering
		\includegraphics[width=0.8\textwidth]{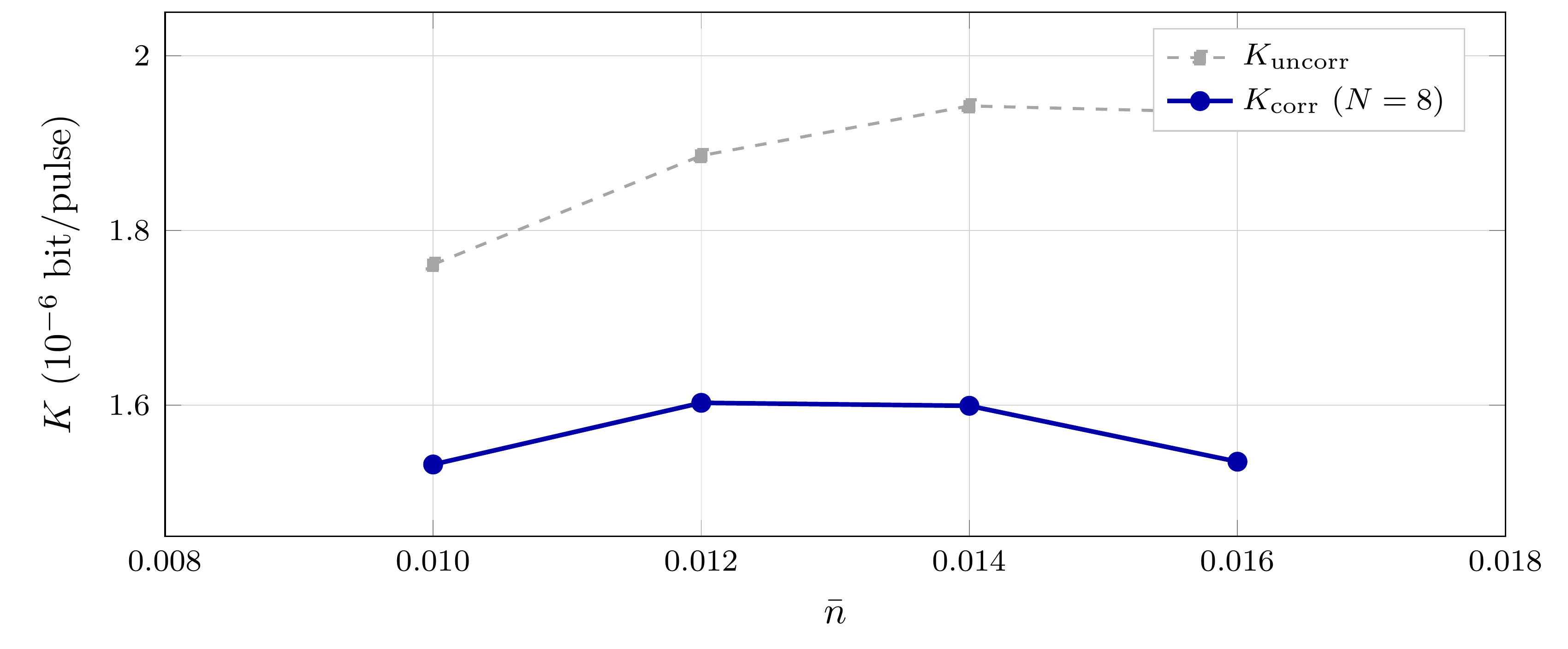}
		\caption{Certified rate $\Kcorr$ and uncorrected rate versus modulation strength
			$\nbar$ at $300$~km ($\Nc=8$, $N_{\max}=15$), in units of $10^{-6}$ bit/pulse.
			The uncorrected curve peaks near $\nbar\approx0.014$, while $\Kcorr$ peaks at
			$\nbar\approx0.012$: the tail weight grows with $\nbar$, so the correction
			$\Delta(W)$ pushes the certified optimum to the lower edge.}
		\label{fig:S12-nbar}
	\end{figure*}

	Figure~\ref{fig:S-noise-nbar}(b) shows the analytic optimum; the certified optimum is
	different. Figure~\ref{fig:S12-nbar} shows $\Kcorr$ and the uncorrected value
	versus $\nbar$ at $300$~km and $\Nc=8$. The uncorrected curve peaks near
	$\nbar=0.014$ ($1.94\times10^{-6}$), while $\Kcorr$ peaks at
	$\nbar\approx0.012$ ($1.60\times10^{-6}$): the tail weight grows from
	$5.7\times10^{-7}$ to $6.9\times10^{-7}$ over this range, so $\Delta(W)$ grows
	and pushes the optimum to the lower edge. This is why all dimension-reduction
	tables use the fixed working point $\nbar=0.012$: it is the certified optimum,
	not merely a convenient round number.

	\section{Finite-size and composable security}\label{sec:S11}

	This section extends the asymptotic results of the main text to the finite-size
	regime. The framework follows the composable finite-size proof of
	Kanitschar \textit{et al.} for discrete-modulated
	CV-QKD---Renner's $\varepsilon$-security combined with the ``acceptance set,
	energy test, numerical SDP'' structure---and maps it term by term onto the
	present protocol. The extension is purely \emph{additive}: the asymptotic
	results of the main text remain unchanged, and the formulas below reduce to
	the asymptotic rate formula of the main text in the limits
	$N\to\infty$, $\varepsilon\to0$. Consistent with assumption (A5) of the main
	text, the statements here concern i.i.d.\ collective attacks.
	
	\subsection{Composable security and the $\varepsilon$ budget}\label{sec:S11-1}
	
	We use the standard trace-distance definition of $\varepsilon$-security.
	
	\begin{definition}[$\varepsilon$-security]\label{def:S11-sec}
		Let $\rho_{KE}$ be the joint state of the protocol output $K$ and Eve's quantum
		system, and let $\tau_K\otimes\rho_E$ be the ideal state with $\tau_K$ completely
		mixed. The protocol is $\varepsilon$-secret if for every attack
		\begin{equation}
			\tfrac12\bigl\|\rho_{KE}-\tau_K\otimes\rho_E\bigr\|_1\le\varepsilon ,
		\end{equation}
		and $(\varepsilon+\varepsilon_{\mathrm{cor}})$-secure if, in addition, it is
		correct with probability at least $1-\varepsilon_{\mathrm{cor}}$.
	\end{definition}
	
	Composability follows from the triangle inequality for this norm by splitting
	$\varepsilon$ into a correctness and a secrecy part,
	\begin{equation}\label{eq:S11-1}
		\varepsilon=\varepsilon_{\mathrm{cor}}+\varepsilon_{\mathrm{sec}},
		\qquad
		\varepsilon_{\mathrm{cor}}=\varepsilon_{\mathrm{EC}},
	\end{equation}
	where $\varepsilon_{\mathrm{EC}}$ is the probability of a reconciliation
	failure (the two keys disagree). The secrecy part is split further according
	to which step may fail with small probability,
	\begin{equation}\label{eq:S11-2}
		\varepsilon_{\mathrm{sec}}
		=\max\Bigl\{\tfrac12\varepsilon_{\mathrm{PA}}+\bar\varepsilon,\ \
		\varepsilon_{\mathrm{PE}}+\varepsilon_{\mathrm{AT}}+\varepsilon_W\Bigr\},
	\end{equation}
	which is isomorphic to Theorem~4 of Kanitschar \textit{et al.} The
	individual terms are as follows.
	\begin{itemize}
		\item[(i)] $\varepsilon_{\mathrm{PA}}$: privacy amplification is implemented
		with a two-universal hash; by the leftover hash lemma the cost is
		$2\log_2(1/\varepsilon_{\mathrm{PA}})$ key bits, so a smaller
		$\varepsilon_{\mathrm{PA}}$ costs more bits.
		\item[(ii)] $\bar\varepsilon$: the smoothing parameter. The AEP converts the
		smooth min-entropy into a first-order (von Neumann) entropy at a cost of
		$\delta_{\mathrm{AEP}}$ bits per event [Eq.~\eqref{eq:S11-5}].
		\item[(iii)] $\varepsilon_{\mathrm{PE}}$: the failure probability of parameter
		estimation. The $81+12$ moments can only be estimated from
		$n_{\mathrm{pe}}$ successful events; with probability
		$1-\varepsilon_{\mathrm{PE}}$ the true moments lie inside the confidence box.
		\item[(iv)] $\varepsilon_{\mathrm{AT}}$: the failure probability of the
		acceptance test, i.e., an upper bound on the probability that an honest
		implementation is nevertheless rejected (aborted), which is the completeness
		$\nu_{\mathrm{QKD}}^{\mathrm{c}}$.
		\item[(v)] $\varepsilon_W$: the probability that the upper bound on the tail
		weight $W$ fails. Kanitschar \textit{et al.} use an energy test to
		confine the effective dimension to a finite value; our protocol requires no
		additional hardware and instead derives a confidence upper bound on $W$ from
		the local photon-number moments combined with the tail SDP (the
		dimension-reduction analysis of the main text and the tail-weight analysis of
		the SM), which plays the same role in the $\varepsilon$ accounting.
	\end{itemize}
	For the typical values $\varepsilon_{\mathrm{EC}}=10^{-15}$,
	$\varepsilon_{\mathrm{PA}}=10^{-12}$, $\bar\varepsilon=10^{-10}$, and
	$\varepsilon_{\mathrm{PE}}=\varepsilon_{\mathrm{AT}}=\varepsilon_W=10^{-11}$,
	one obtains $\varepsilon_{\mathrm{sec}}\approx1.0\times10^{-10}$ and
	$\varepsilon$ of order $10^{-10}$, consistent with common practice in
	practical QKD.
	
	\subsection{Finite-size key length}\label{sec:S11-2}
	
	Suppose $N$ pulses are sent, of which $n_{\mathrm{succ}}$ are successful
	events, $n_{\mathrm{succ}}\sim\mathrm{Bin}(N,\Psuc)$. A fraction
	$n_{\mathrm{pe}}=r_{\mathrm{pe}}n_{\mathrm{succ}}$ is used for parameter
	estimation and the remaining $n_{\mathrm{key}}=(1-r_{\mathrm{pe}})
	n_{\mathrm{succ}}$ for key extraction. With the notation of the asymptotic
	rate, the key length extractable at finite block length satisfies
	\begin{equation}
		\begin{split}
			\ell \le{}& n_{\mathrm{key}}\Bigl[S_{\min}(\varepsilon_{\mathrm{PE}})
			-\Delta(W_\varepsilon)-\delta_{\mathrm{AEP}}(\bar\varepsilon)\Bigr]\\
			&-\mathrm{leak}_{\mathrm{EC}}-2\log_2\frac{1}{\varepsilon_{\mathrm{PA}}},
		\end{split}
		\label{eq:S11-3}
	\end{equation}
	where
	\begin{equation}\label{eq:S11-4}
		S_{\min}(\varepsilon_{\mathrm{PE}})
		=\min_{\rho\in\Sset_\varepsilon}S(\boldsymbol{Y}|E)_\rho\ \le\
		\min_{\rho\in\Sset_\infty}S(\boldsymbol{Y}|E)_\rho ,
	\end{equation}
	and $\Sset_\varepsilon$ is the feasible set obtained by relaxing the moment
	constraints of the main-text SDP to their confidence intervals,
	$|\Tr(\rho\Gamma_i)-\hat\gamma_i|\le t_i$, and adding $W\le W_\varepsilon$.
	It is the same SDP as in the main text, supplemented only by the statistical
	widths $t_i$. Relaxing constraints can only lower the minimum, so
	Eq.~\eqref{eq:S11-4} is a bound in the safe direction. Here
	$\Delta(W_\varepsilon)$ is the dimension-reduction correction,
	$\mathrm{leak}_{\mathrm{EC}}=n_{\mathrm{key}}\dEC$ is the reconciliation
	leakage ($\dEC$ already contains the reconciliation efficiency $\beta$), and
	\begin{equation}\label{eq:S11-5}
		\delta_{\mathrm{AEP}}(\bar\varepsilon)
		=2\log_2(m+3)\sqrt{\frac{\log_2(2/\bar\varepsilon)}{n_{\mathrm{key}}}}
	\end{equation}
	is the AEP smoothing correction, with $m=16$ the size of the key alphabet.
	The key rate per pulse is
	\begin{equation}
		\begin{split}
			K_{\mathrm{fs}}=\frac{\ell}{N}
			&=\frac{n_{\mathrm{key}}}{N}\Bigl[S_{\min}-\Delta(W_\varepsilon)
			-\delta_{\mathrm{AEP}}-\dEC\Bigr]\\
			&\quad-\frac{2}{N}\log_2\frac{1}{\varepsilon_{\mathrm{PA}}}.
		\end{split}
		\label{eq:S11-6}
	\end{equation}
	For $N\to\infty$ one has $n_{\mathrm{key}}/N\to\Psuc(1-r_{\mathrm{pe}})$ and
	$\delta_{\mathrm{AEP}}\to0$; taking in addition $W\to0$ (hence
	$\Delta\to0$), Eq.~\eqref{eq:S11-6} reduces to
	$K_{\mathrm{fs}}\to(1-r_{\mathrm{pe}})\Psuc[S_{\min}-\dEC]$, i.e., the
	asymptotic expression of the main text (with $r_{\mathrm{pe}}\to0$).
	
	Two differences from standard CV-QKD stand out. (i) The key rate per pulse is
	suppressed by $\Psuc(1-r_{\mathrm{pe}})$: \emph{post-selection} reduces the
	effective block length from $N$ to $n_{\mathrm{key}}$. (ii) Both finite-size
	corrections, $\delta_{\mathrm{AEP}}$ and $t_i$, scale with
	$n_{\mathrm{key}}$ rather than with $N$, so the finite-size penalty of this
	protocol is far more severe than that of protocols without post-selection.
	
	\subsection{Explicit bounds on the individual terms}\label{sec:S11-3}
	
	\paragraph{Confidence width of the moments.}
	The antinormal-ordered symbol of each constraint operator is bounded over the
	physical parameter range (with a ``soft-detector cutoff'' applied first where
	necessary, as in Kanitschar \textit{et al.}); let $B_i$ denote this bound.
	A Hoeffding test on the $n_{\mathrm{pe}}$ successful events then gives
	\begin{equation}\label{eq:S11-7}
		t_i=B_i\sqrt{\frac{\ln(2M/\varepsilon_{\mathrm{PE}})}{2n_{\mathrm{pe}}}},
		\qquad M=81+12=93 .
	\end{equation}
	
	\paragraph{Success probability.}
	Since $n_{\mathrm{succ}}\sim\mathrm{Bin}(N,\Psuc)$, Hoeffding's inequality
	bounds the deviation by
	$|\hat\Psuc-\Psuc|\le\sqrt{\ln(2/\varepsilon_{\mathrm{AT}})/(2N)}$. This
	affects only the factor $n_{\mathrm{key}}/N$, is of order $10^{-5}$, and is
	much smaller than the statistical error of the matrix elements themselves; it
	is therefore not the bottleneck.
	
	\paragraph{Tail weight.}
	Inserting the upper confidence moments of Eq.~\eqref{eq:S11-7} into the tail
	SDP and adding the sixth-order Markov term yields $W_\varepsilon$; if
	$W_\varepsilon$ exceeds $10^{-4}$, then $\Delta$ consumes the whole key. It
	should be emphasized that at finite block length $W_\varepsilon>W$, so
	$\Delta$ is necessarily larger than the value $0.0168$ quoted in the main
	text; this term can only be pushed down by a larger $n_{\mathrm{pe}}$ or by
	an independent calibration of the tail.
	
	\subsection{Numerical example and the real bottleneck}\label{sec:S11-4}
	
	We take the $300$~km, $\xi=0$ operating point ($\nbar^*=0.0149$,
	$\Psuc=2.085\times10^{-5}$, $S-\dEC=0.0936$, from the analytic-optimum table
	of the main text), $r_{\mathrm{pe}}=0.1$, $\Delta=0.0168$ (the $\Nc=8$ value of
	the main-text $\Nc$ scan), $\bar\varepsilon=10^{-10}$, and
	$\varepsilon_{\mathrm{PA}}=10^{-12}$. Table~\ref{tab:S11-fs} lists the
	numerical values of Eq.~\eqref{eq:S11-6}.
	
	\begin{table}[tbp]
		\centering
		\small
		\caption{Finite-size key rate at $300$~km and $\xi=0$ ($r_{\mathrm{pe}}=0.1$,
			$\Delta=0.0168$, $\bar\varepsilon=10^{-10}$,
			$\varepsilon_{\mathrm{PA}}=10^{-12}$). $K_{\mathrm{fs}}$ is in bit/pulse;
			``negative'' denotes a negative key rate.}
		\label{tab:S11-fs}
		\begin{tabular}{@{}cccc@{}}
			\toprule
			$N$ & $n_{\mathrm{succ}}$ & $\delta_{\mathrm{AEP}}$ [bit/event] & $K_{\mathrm{fs}}$ [bit/pulse]\\
			\midrule
			$10^{9}$  & $2.1\times10^{4}$ & $0.363$  & negative\\
			$10^{10}$ & $2.1\times10^{5}$ & $0.115$  & negative\\
			$10^{11}$ & $2.1\times10^{6}$ & $0.0363$ & $7.6\times10^{-7}$\\
			$10^{12}$ & $2.1\times10^{7}$ & $0.0115$ & $1.23\times10^{-6}$\\
			$10^{13}$ & $2.1\times10^{8}$ & $0.0036$ & $1.37\times10^{-6}$\\
			$\infty$  & ---               & $0$      & $1.44\times10^{-6}$\\
			\bottomrule
		\end{tabular}
	\end{table}
	
	Two points emerge from Table~\ref{tab:S11-fs}. First, the finite-size penalty
	comes almost entirely from $\delta_{\mathrm{AEP}}$: it decays as
	$1/\sqrt{n_{\mathrm{key}}}$, and post-selection makes
	$n_{\mathrm{key}}=\Psuc N\sim2\times10^{-5}N$, so that
	$N\gtrsim2\times10^{10}$ pulses are required for a positive key rate (solving
	$\delta_{\mathrm{AEP}}=S-\dEC-\Delta$ gives
	$N_{\min}\approx2.2\times10^{10}$). Second, as $N$ increases further the curve
	converges to $\Psuc(1-r_{\mathrm{pe}})(S-\dEC-\Delta)$, which is about $26\%$
	below the asymptotic value $1.95\times10^{-6}$ of the main text: $10\%$ is
	lost to parameter-estimation sampling ($r_{\mathrm{pe}}=0.1$) and $18\%$ to
	$\Delta$.
	
	\paragraph{The real bottleneck: precision of the moments.}
	In Eq.~\eqref{eq:S11-6} we have so far treated $S_{\min}$ as equal to its
	asymptotic value, which amounts to assuming that the $81+12$ moments are known
	to infinite precision. This is not the case: for $n_{\mathrm{pe}}=10^{6}$,
	$\varepsilon_{\mathrm{PE}}=10^{-11}$, and $B_i=\mathcal{O}(1)$,
	Eq.~\eqref{eq:S11-7} gives $t_i\sim4\times10^{-3}$; even for
	$n_{\mathrm{pe}}=10^{9}$ one still has $t_i\sim1.2\times10^{-4}$. The negative
	result of the strict-bound section of the main text shows that relaxing the
	$81$ moments by $\epsilon_i\sim2.7\times10^{-4}$ already lowers $f$ from
	$3.887$ to $3.747$ ($0.14$ bits), which is enough to consume the entire margin
	of $0.094$ bits. Therefore, for Eq.~\eqref{eq:S11-6} to be positive, the
	statistical width of the moments must be pushed below $10^{-4}$, i.e.,
	$n_{\mathrm{pe}}\gtrsim10^{9}$ and hence $N\gtrsim5\times10^{14}$ pulses;
	this is four orders of magnitude above the pure-AEP requirement
	($2\times10^{10}$). In other words, the finite-size bottleneck of this protocol
	is the same as in the asymptotic regime: \emph{it is neither the dimension nor
		the smoothing term, but the precision of the measurable description of the
		state (moments and tail)}. Excess noise aggravates this requirement further:
	for $\xi>0$, $S-\dEC$ decreases ($0.0848$ at $300$~km for $\xi=10^{-4}$) and
	$N_{\min}$ grows accordingly to about $3\times10^{10}$, while the
	moment-precision requirement is unchanged.
	
	\subsection{Numerical simulation: joint effect of moment width and block length}\label{sec:S11-5}
	
\begin{figure*}[t]
		\centering
		\includegraphics[width=0.8\textwidth]{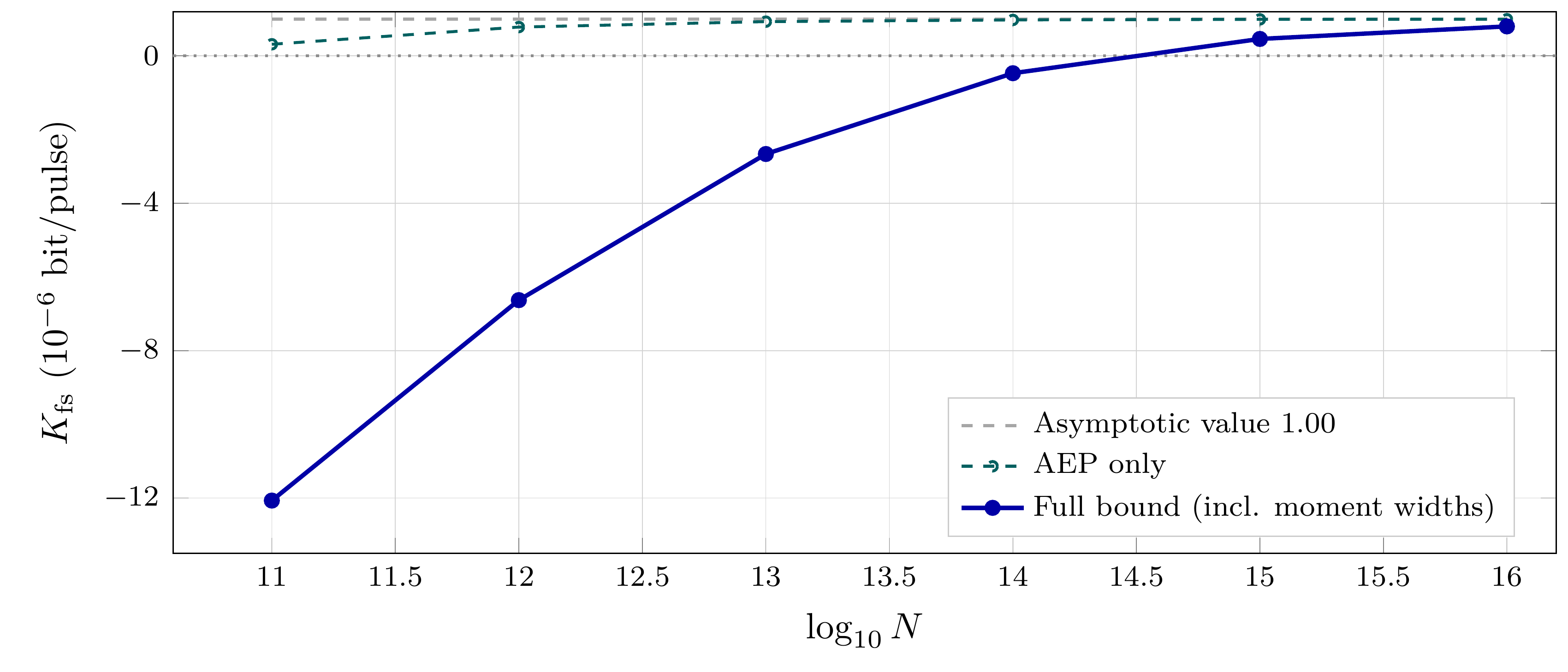}
		\caption{Finite-size key rate versus block length at $300$~km, $\xi=0$,
			$\nbar=0.0149$, and $r_{\mathrm{pe}}=0.1$. The blue curve is the full result of
			Eq.~\eqref{eq:S11-6}, including the Hoeffding width of the moments; the teal
			dashed curve keeps the AEP term only, treating the moments as exact; the gray
			dashed line is the asymptotic SDP value $1.00$ (in $10^{-6}$ bit/pulse). The
			full curve turns positive at $N\approx3\times10^{14}$, the AEP-only curve at
			$N\approx4.7\times10^{10}$.}
		\label{fig:S11-1}
	\end{figure*}

	Table~\ref{tab:S11-fs-sim} and Fig.~\ref{fig:S11-1} show the
	results for $300$~km, $\xi=0$, $\nbar=0.0149$ ($r_{\mathrm{pe}}=0.1$; the
	remaining parameters are those of Table~\ref{tab:S11-fs}).
	\begin{table*}[tbp]
		\centering
		\small
		\caption{Term-by-term values of Eq.~\eqref{eq:S11-6} at $300$~km and $\xi=0$.
			$f_0=3.8445$ is the SDP value with exact constraints and $f_{\min}$ the SDP
			value after relaxation by $t_i$; $\dEC=3.7746$ and $\Delta=0.0168$. The last
			column is the Frank--Wolfe duality gap. $K_{\mathrm{fs}}$ is in bit/pulse.}
		\label{tab:S11-fs-sim}
		\begin{tabular}{@{}ccccccc@{}}
			\toprule
			$N$ & $t_i$ & $f_{\min}$ & $\delta_{\mathrm{AEP}}$ & $K_{\mathrm{fs}}$ & $K_{\mathrm{fs}}$ (AEP only) & gap\\
			\midrule
			$10^{11}$ & $8.55\times10^{-3}$ & 3.186 & 0.0363 & $-1.21\times10^{-5}$ & $3.15\times10^{-7}$ & 0.11\\
			$10^{12}$ & $2.70\times10^{-3}$ & 3.450 & 0.0115 & $-6.63\times10^{-6}$ & $7.82\times10^{-7}$ & 0.035\\
			$10^{13}$ & $8.55\times10^{-4}$ & 3.653 & 0.0036 & $-2.66\times10^{-6}$ & $9.29\times10^{-7}$ & 0.011\\
			$10^{14}$ & $2.70\times10^{-4}$ & 3.768 & 0.0011 & $-4.70\times10^{-7}$ & $9.76\times10^{-7}$ & 0.0039\\
			$10^{15}$ & $8.55\times10^{-5}$ & 3.816 & 0.0004 & $4.60\times10^{-7}$ & $9.91\times10^{-7}$ & 0.0027\\
			$10^{16}$ & $2.70\times10^{-5}$ & 3.834 & 0.0001 & $8.00\times10^{-7}$ & $9.95\times10^{-7}$ & 0.0020\\
			\bottomrule
			\multicolumn{7}{@{}l@{}}{\footnotesize For $N\le10^{10}$, $t_i\gtrsim10^{-2}$ and Frank--Wolfe did not converge within $30$ iterations, so these rows are omitted.}
		\end{tabular}
	\end{table*}
	Fig.~\ref{fig:S11-1} displays $K_{\mathrm{fs}}$ as a function of the block length
	($300$~km, $\xi=0$, $\nbar=0.0149$, $r_{\mathrm{pe}}=0.1$). The solid blue
	curve is the full result of Eq.~\eqref{eq:S11-6}, including the Hoeffding
	width of the moments; the teal dashed curve retains the AEP term only, i.e.,
	treats the moments as exactly known; the gray dashed line marks the asymptotic
	SDP value $1.00\times10^{-6}$. The full curve crosses zero at
	$N\approx3\times10^{14}$, roughly four orders of magnitude later than the
	AEP-only case ($N\approx4.7\times10^{10}$)---this is the price paid for the
	finite precision of parameter estimation.
	
	Three conclusions follow.
	\begin{enumerate}
		\item \emph{The moment width dominates $f_{\min}$:} at $N=10^{11}$,
		$t_i=8.6\times10^{-3}$ and $f_{\min}$ drops from the exact-constraint value
		$3.844$ to $3.186$ ($-0.66$ bits), far exceeding the entire margin
		$S-\dEC=0.070$; even at $N=10^{13}$, $t_i=8.6\times10^{-4}$ and
		$f_{\min}=3.653$, which is still below threshold. Note that $f_{\min}$ falls
		much faster than linearly with $t_i$, because the optimizer can push the state
		to the boundary of the confidence box so as to reduce Eve's uncertainty.
		\item \emph{Block-length threshold:} with all terms included, $K_{\mathrm{fs}}$
		turns positive only at $N\approx3\times10^{14}$, whereas with the AEP term
		alone it turns positive already at $N\approx4.7\times10^{10}$. The two differ
		by about four orders of magnitude, exactly the sample count needed to reduce
		$t_i$ from the $10^{-2}$--$10^{-3}$ level to the $10^{-5}$ level. This is
		consistent with the estimate $t_i\lesssim10^{-4}$ (hence
		$N\gtrsim5\times10^{14}$) made in the preceding subsection.
		\item \emph{Saturation value:} at $N=10^{16}$, $K_{\mathrm{fs}}=8.0\times10^{-7}$,
		still below the asymptotic SDP value $1.0\times10^{-6}$. At this point
		$\delta_{\mathrm{AEP}}$ is already negligible, and the gap stems from the
		residual moment width ($t_i=2.7\times10^{-5}$ still makes $f_{\min}$ lower than
		$f_0$ by $0.010$ bits).
	\end{enumerate}
	For comparison, Table~\ref{tab:S11-fs} with the analytic $S-\dEC=0.0936$ gives
	$N_{\min}\approx2.2\times10^{10}$ (AEP only); with the SDP $S_{\min}$ the same
	criterion gives $4.7\times10^{10}$, the difference arising because the SDP
	value lies $0.024$ bits below the honest-state value.
	
	\subsection{Dependence on excess noise and on the amount of data}\label{sec:S11-6}
	
\begin{figure*}[t]
		\centering
		\includegraphics[width=0.75\textwidth]{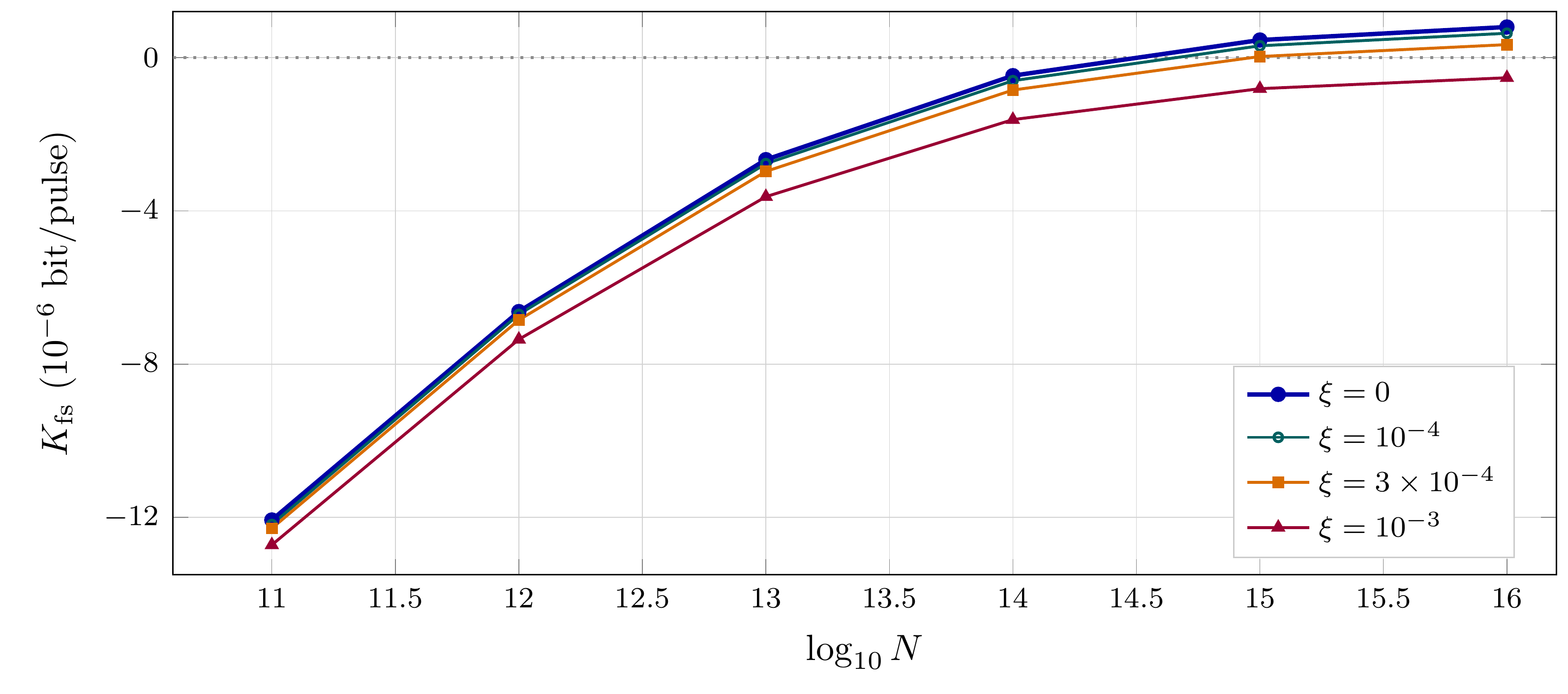}
		\caption{Finite-size key rate versus block length for four excess-noise values
			($300$~km, $\nbar=0.0149$, $r_{\mathrm{pe}}=0.1$, $\Delta=0.0168$). The dotted
			line is $K_{\mathrm{fs}}=0$. Increasing noise lowers the saturation value and
			pushes the zero crossing to larger $N$.}
		\label{fig:S11-2}
	\end{figure*}

	Repeating the calculation of the preceding subsection for four values of $\xi$
	(same operating point, $\nbar=0.0149$, $300$~km), Fig.~\ref{fig:S11-2} shows
	$K_{\mathrm{fs}}$ versus $\log_{10}N$ for $\xi=0$, $10^{-4}$,
	$3\times10^{-4}$, and $10^{-3}$ with $r_{\mathrm{pe}}=0.1$ and
	$\Delta=0.0168$. As $\xi$ grows the
	curves shift downward and to the right: the zero crossing moves from
	$3.2\times10^{14}$ to $9.2\times10^{14}$, while for $\xi=10^{-3}$ the rate is
	negative at every block length.
	
	\begin{figure*}[t]
		\centering
		\includegraphics[width=0.75\textwidth]{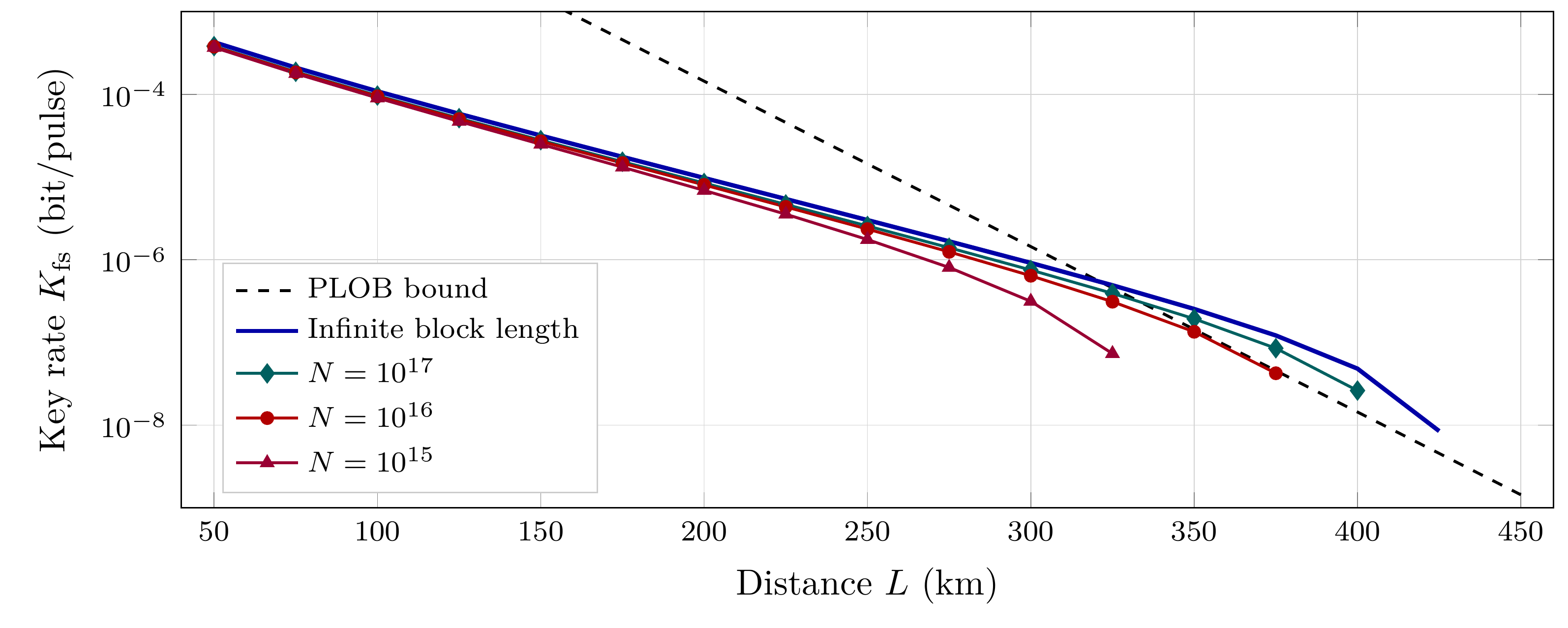}
		\caption{Finite-size key rate versus distance at $\xi=10^{-4}$, $\nbar=0.0149$,
			$r_{\mathrm{pe}}=0.1$, $\Delta=0.0168$, and $\Nh=5$. The infinite-key curve
			crosses PLOB at $322$~km; $N=10^{17}$ crosses at $334$~km and reaches $1.87$
			times PLOB at $375$~km, while $N=10^{16}$ stays below PLOB and $N=10^{15}$ is
			positive only up to $325$~km. Negative intervals are not drawn.}
		\label{fig:S11-3}
	\end{figure*}
	
	Two qualitative features complement this picture. Increasing $\xi$ also lowers
	the saturation value, because it suppresses $f_0-\dEC$ while $\Delta$ and
	$\delta_{\mathrm{AEP}}$ are unchanged; and at small block length the noise
	differences are masked---the four curves nearly coincide for
	$N\lesssim10^{13}$---because the Hoeffding width of the moments dominates. At
	$\xi=10^{-3}$ the exact-constraint value itself is already negative, so no
	block length gives a positive rate.
	
	\subsection{Distance dependence at finite key}\label{sec:S11-7}
	
	Fixing the block length and scanning the distance yields the curve of ``how far
	a given amount of data can reach''. Figure~\ref{fig:S11-3} shows
	$K_{\mathrm{fs}}(L)$ at $\xi=10^{-4}$, $\nbar=0.0149$, $r_{\mathrm{pe}}=0.1$,
	$\Delta=0.0168$, and $\Nh=5$ for $N=10^{15}$, $10^{16}$, and $10^{17}$,
	together with the infinite-key curve and PLOB.
	
	Three observations follow. (i) \emph{The finite-size cost deepens rapidly with
		distance.} Relative to the infinite-key curve, $N=10^{15}$ keeps $86\%$ at
	$50$~km but only $34\%$ at $300$~km, and is negative beyond $325$~km;
	$N=10^{16}$ keeps $88\%$ and $70\%$ and is negative beyond $375$~km;
	$N=10^{17}$ keeps $89\%$ and $82\%$ and reaches zero near $410$~km. The reason
	is that both $t_i$ and $\delta_{\mathrm{AEP}}$ are set by
	$n_{\mathrm{key}}=\Psuc N$, and $\Psuc$ decays as $\sqrt\eta$: at $300$~km
	$\Psuc$ is only of order $1.7\times10^{-5}$, so $N=10^{15}$ leaves about
	$10^{10}$ effective events, while $N=10^{17}$ leaves about $10^{12}$.
	(ii) \emph{Crossing PLOB requires the largest block length.} The infinite-key
	curve crosses at $322$~km; $N=10^{17}$ crosses at $334$~km and reaches $1.87$
	times PLOB at $375$~km, whereas $N=10^{16}$ reaches at most $0.93$ times PLOB
	near $350$--$375$~km and never crosses, and $N=10^{15}$ is below PLOB at every
	distance. (iii) \emph{The integration time is the practical cost.} At $1$~GHz,
	$10^{15}$ pulses take about two weeks, $10^{16}$ about four months, and
	$10^{17}$ about three years; therefore a provable $\sqrt\eta$ advantage in the
	finite-size regime requires year-scale integration, three orders of magnitude
	more data than the $N\approx3\times10^{14}$ needed merely for a positive rate
	(Sec.~\ref{sec:S11-5}). Table~\ref{tab:S11-dist} collects the key numbers.

	\begin{table}[tbp]
		\centering
		\small
		\caption{Finite-size distance scan of Fig.~\ref{fig:S11-3}
			($\xi=10^{-4}$, $\nbar=0.0149$). $K_{\mathrm{fs}}(300)$ and PLOB are in
			bit/pulse; $L_\times$ is the PLOB crossing and $L_{\max}$ the last distance with
			a positive rate; ``---'' means no such distance exists.}
		\label{tab:S11-dist}
		\begin{tabular}{@{}ccccc@{}}
			\toprule
			$N$ & $K_{\mathrm{fs}}(300)$ & $K_{\mathrm{fs}}/\PLOB$ & $L_\times$ [km] & $L_{\max}$ [km]\\
			\midrule
			$\infty$ & $9.16\times10^{-7}$ & 0.635 & 322 & 425\\
			$10^{15}$ & $3.14\times10^{-7}$ & 0.218 & --- & 325\\
			$10^{16}$ & $6.41\times10^{-7}$ & 0.444 & --- & 375\\
			$10^{17}$ & $7.52\times10^{-7}$ & 0.521 & 334 & 400\\
			\bottomrule
		\end{tabular}
	\end{table}
	
	\paragraph{Routes to a smaller penalty.}
	Equation~\eqref{eq:S11-6} indicates three of them. (i) Increasing $\Psuc$
	(shorter link, larger $\nbar$) directly enlarges $n_{\mathrm{key}}$, which is
	the most effective route. (ii) Reducing the number of constraint operators $M$
	or choosing estimators of lower variance reduces
	$\ln(2M/\varepsilon_{\mathrm{PE}})$ in Eq.~\eqref{eq:S11-7}. (iii) Replacing
	the statistical tail-weight problem by a device characterization through
	independent calibration (the strict-bound section of the main text) relaxes
	both $\Delta$ and the confidence box of the moments simultaneously. Routes
	(i) and (iii) agree with the conclusions of the main text: the real resource is
	how much measurable information each successful event carries, not the
	subspace dimension.

	\section{Estimating the SDP inputs from experimental data}\label{sec:S10}
	
	\subsection{Scope and data}\label{sec:S10-1}
	
	This section specifies how the statistics required by the SDP underlying the rate formula are estimated from experimental data: the $81$ moment constraints $\gamma_i$, the $12$ local photon-number moments, the tail weight $W$, and the classical quantities $p(x,y)$ and $\dEC$. Only estimators in the asymptotic framework are discussed here; finite-key confidence intervals and the smooth-min-entropy corrections are treated in Sec.~\ref{sec:S11}.
	
	A successful event yields the complex modulation values of Alice and Bob---in the entanglement-based picture, the heterodyne outcomes of the retained modes---
	\begin{equation}\label{eq:S10-1}
		z_k=\sqrt{\eta_A}\,\alpha_k,\qquad w_k=\sqrt{\eta_B}\,\beta_k,
		\qquad k=1,\dots,N_{\mathrm{pe}},
	\end{equation}
	where $N_{\mathrm{pe}}$ is the number of successful events used for parameter estimation. Here $z_k$ is provided by Alice's modulation record (or by her heterodyne reception) and $w_k$ by Bob's receiver; the phase reference of the two data sets has already been aligned with the pilots (drift-compensation section), so $z_k$ and $w_k$ may be treated directly as samples of the joint $Q$ function of one and the same two-mode state $\rho_{AB}$.
	
	\subsection{The 81 moments}\label{sec:S10-2}
	
	Using the relation between the $Q$ function and antinormal ordering (Sec.~\ref{sec:S6-5}),
	\begin{equation}\label{eq:S10-2}
		\gamma_i=\Tr(\rho\Gamma_i)
		=\Eset_{Q}\bigl[f_i(z,\bar z)\,g_i(w,\bar w)\bigr],
	\end{equation}
	where $f_i$ and $g_i$ are the antinormal symbols of the two factors of
	$\Gamma_i=\hat O_j\otimes\hat O_k$, with $f_i$ acting on Alice's mode and $g_i$ on Bob's, and $\Eset_{Q}$ denotes the expectation over the joint $Q$ function. The sample estimator is
	\begin{equation}\label{eq:S10-3}
		\hat\gamma_i=\frac{1}{N_{\mathrm{pe}}}\sum_{k=1}^{N_{\mathrm{pe}}}
		f_i(z_k,\bar z_k)\,g_i(w_k,\bar w_k).
	\end{equation}
	Since the antinormal symbol of a Hermitian operator is a real function, every term is real and the sample mean is automatically real; if a complex intermediate representation of the symbols is used numerically, the mean of its imaginary part should tend to zero and thus serves as a consistency check. The standard error of $\hat\gamma_i$ follows from the sample variance of the same data set and scales as $1/\sqrt{N_{\mathrm{pe}}}$.
	
	\subsection{Local photon-number moments}\label{sec:S10-3}
	
	The local moments $\av{\hat n_A^k}$ cannot be ``read off'' from a single heterodyne shot, but they can be estimated from moments of the same $z_k$. For a single mode, the $2j$-th moment of the $Q$ function equals a rising-factorial moment,
	\begin{equation}\label{eq:S10-4}
		\int\dd^2\alpha\,|\alpha|^{2j}Q(\alpha)
		=\av{\hat a^j(\ad)^j}
		=\av{(\hat n+1)(\hat n+2)\cdots(\hat n+j)} .
	\end{equation}
	One therefore first estimates $m_j$ from the data,
	\begin{equation}\label{eq:S10-5}
		m_j=\frac{1}{N_{\mathrm{pe}}}\sum_{k=1}^{N_{\mathrm{pe}}}|z_k|^{2j},
	\end{equation}
	and then inverts for the ordinary moments,
	\begin{equation}\label{eq:S10-6}
		\begin{aligned}
			\av{\hat n}&=m_1-1,\qquad
			\av{\hat n^2}=m_2-3m_1+1,\\
			\av{\hat n^3}&=m_3-6m_2+7m_1-1,
		\end{aligned}
	\end{equation}
	with higher orders obtained recursively from the expansion coefficients of the rising factorial, i.e., the Stirling numbers of the first kind. For $k\le6$ only the sample moments of $|z_k|^2$ of orders $1$--$6$ are needed; Bob's side is treated identically with $w_k$.
	
	\subsection{Tail weight}\label{sec:S10-4}
	
	$W$ is given by the tail SDP plus a sixth-order Markov term (tail-weight section), and its inputs are precisely the $\hat\gamma_i$ and the local moments above. Because the estimates carry statistical error, $W$ is guaranteed to be an upper bound only if the moment constraints are relaxed according to their confidence intervals and the weight $\Tr[\rho\bar\proj_{\Nc}]$ outside the retained subspace ($\bar\proj_{\Nc}=I-\proj_{\Nc}$) is maximized over the relaxed set:
	\begin{equation}\label{eq:S10-7}
		\begin{aligned}
			W_{\mathrm{SDP}}=\max_{\rho\succeq0,\ \Tr\rho=1}\ &\Tr[\rho\bar\proj_{\Nc}]\\
			\text{s.t.}\quad &\hat\gamma_i-\delta\gamma_i\le\Tr(\rho\Gamma_i)\le\hat\gamma_i+\delta\gamma_i,
		\end{aligned}
	\end{equation}
	The Markov term is evaluated at the confidence upper bound of the $k=6$ local moments. If the tail can be calibrated independently (for example, by photon-number-resolving monitoring or by a source model), $W_{\mathrm{cal}}$ can be specified directly and this step is skipped (strict-bound section).
	
	\subsection{Classical statistics and reconciliation cost}\label{sec:S10-5}
	
	The sector index $(x_k,y_k)$ of every successful event is determined by the phases of $z_k$ and $w_k$; the empirical distribution $\hat p(x,y)$ is the estimate of $p(x,y)$ and yields $H(\boldsymbol{Y})$, $\hat I(\boldsymbol{X};\boldsymbol{Y})$, and
	$\hat\dEC=H(\boldsymbol{Y})-\beta\hat I(\boldsymbol{X};\boldsymbol{Y})$.
	Alternatively, $\beta I(\boldsymbol{X};\boldsymbol{Y})$ may be replaced by the leakage measured in the actual reconciliation run. The success probability $\Psuc$ is estimated as the ratio of the number of successful events to the total number of pulses.
	
	\subsection{Errors and self-checks}\label{sec:S10-6}
	
	The standard errors of all estimators scale as $1/\sqrt{N_{\mathrm{pe}}}$; for event numbers of order $10^{8}$ the relative error of $\hat\gamma_i$ is typically below $10^{-4}$. Three practical self-checks are: (i) if a complex intermediate representation of the symbols is used, the mean imaginary part of Eq.~\eqref{eq:S10-3} should be close to zero; (ii) the mutual information computed from $\hat p(x,y)$ should agree with the mutual information measured in the reconciliation process; (iii) the $\gamma_i$ predicted by the honest-state model should fall inside the confidence interval of the estimates---a clear deviation indicates that the excess-noise or phase-noise model needs to be recalibrated.
	

\begin{thebibliography}{44}%
		\makeatletter
		\providecommand \@ifxundefined [1]{%
			\@ifx{#1\undefined}
		}%
		\providecommand \@ifnum [1]{%
			\ifnum #1\expandafter \@firstoftwo
			\else \expandafter \@secondoftwo
			\fi
		}%
		\providecommand \@ifx [1]{%
			\ifx #1\expandafter \@firstoftwo
			\else \expandafter \@secondoftwo
			\fi
		}%
		\providecommand \natexlab [1]{#1}%
		\providecommand \enquote  [1]{``#1''}%
		\providecommand \bibnamefont  [1]{#1}%
		\providecommand \bibfnamefont [1]{#1}%
		\providecommand \citenamefont [1]{#1}%
		\providecommand \href@noop [0]{\@secondoftwo}%
		\providecommand \href [0]{\begingroup \@sanitize@url \@href}%
		\providecommand \@href[1]{\@@startlink{#1}\@@href}%
		\providecommand \@@href[1]{\endgroup#1\@@endlink}%
		\providecommand \@sanitize@url [0]{\catcode `\\12\catcode `\$12\catcode
			`\&12\catcode `\#12\catcode `\^12\catcode `\_12\catcode `\%12\relax}%
		\providecommand \@@startlink[1]{}%
		\providecommand \@@endlink[0]{}%
		\providecommand \url  [0]{\begingroup\@sanitize@url \@url }%
		\providecommand \@url [1]{\endgroup\@href {#1}{\urlprefix }}%
		\providecommand \urlprefix  [0]{URL }%
		\providecommand \Eprint [0]{\href }%
		\providecommand \doibase [0]{https://doi.org/}%
		\providecommand \selectlanguage [0]{\@gobble}%
		\providecommand \bibinfo  [0]{\@secondoftwo}%
		\providecommand \bibfield  [0]{\@secondoftwo}%
		\providecommand \translation [1]{[#1]}%
		\providecommand \BibitemOpen [0]{}%
		\providecommand \bibitemStop [0]{}%
		\providecommand \bibitemNoStop [0]{.\EOS\space}%
		\providecommand \EOS [0]{\spacefactor3000\relax}%
		\providecommand \BibitemShut  [1]{\csname bibitem#1\endcsname}%
		\let\auto@bib@innerbib\@empty
		\bibitem [{\citenamefont {Bennett}\ and\ \citenamefont
			{Brassard}(1984)}]{1984Quantum}%
		\BibitemOpen
		\bibfield  {author} {\bibinfo {author} {\bibfnamefont {C.~H.}\ \bibnamefont
				{Bennett}}\ and\ \bibinfo {author} {\bibfnamefont {G.}~\bibnamefont
				{Brassard}},\ }\bibfield  {title} {\bibinfo {title} {Quantum cryptography:
				Public key distribution and coin tossing},\ }in\ \href@noop {} {\emph
			{\bibinfo {booktitle} {Proc of IEEE International Conference on Computers}}}\
		(\bibinfo {year} {1984})\BibitemShut {NoStop}%
		\bibitem [{\citenamefont {Pirandola}\ \emph {et~al.}(2020)\citenamefont
			{Pirandola}, \citenamefont {Andersen}, \citenamefont {Banchi}, \citenamefont
			{Berta}, \citenamefont {Bunandar}, \citenamefont {Colbeck}, \citenamefont
			{Englund}, \citenamefont {Gehring}, \citenamefont {Lupo}, \citenamefont
			{Ottaviani} \emph {et~al.}}]{pirandola2020advances}%
		\BibitemOpen
		\bibfield  {author} {\bibinfo {author} {\bibfnamefont {S.}~\bibnamefont
				{Pirandola}}, \bibinfo {author} {\bibfnamefont {U.~L.}\ \bibnamefont
				{Andersen}}, \bibinfo {author} {\bibfnamefont {L.}~\bibnamefont {Banchi}},
			\bibinfo {author} {\bibfnamefont {M.}~\bibnamefont {Berta}}, \bibinfo
			{author} {\bibfnamefont {D.}~\bibnamefont {Bunandar}}, \bibinfo {author}
			{\bibfnamefont {R.}~\bibnamefont {Colbeck}}, \bibinfo {author} {\bibfnamefont
				{D.}~\bibnamefont {Englund}}, \bibinfo {author} {\bibfnamefont
				{T.}~\bibnamefont {Gehring}}, \bibinfo {author} {\bibfnamefont
				{C.}~\bibnamefont {Lupo}}, \bibinfo {author} {\bibfnamefont {C.}~\bibnamefont
				{Ottaviani}}, \emph {et~al.},\ }\bibfield  {title} {\bibinfo {title}
			{Advances in quantum cryptography},\ }\href@noop {} {\bibfield  {journal}
			{\bibinfo  {journal} {Adv. Opt. Photonics}\ }\textbf {\bibinfo {volume}
				{12}},\ \bibinfo {pages} {1012} (\bibinfo {year} {2020})}\BibitemShut
		{NoStop}%
		\bibitem [{\citenamefont {Xu}\ \emph {et~al.}(2020{\natexlab{a}})\citenamefont
			{Xu}, \citenamefont {Ma}, \citenamefont {Zhang}, \citenamefont {Lo},\ and\
			\citenamefont {Pan}}]{xu2020secure}%
		\BibitemOpen
		\bibfield  {author} {\bibinfo {author} {\bibfnamefont {F.}~\bibnamefont
				{Xu}}, \bibinfo {author} {\bibfnamefont {X.}~\bibnamefont {Ma}}, \bibinfo
			{author} {\bibfnamefont {Q.}~\bibnamefont {Zhang}}, \bibinfo {author}
			{\bibfnamefont {H.-K.}\ \bibnamefont {Lo}},\ and\ \bibinfo {author}
			{\bibfnamefont {J.-W.}\ \bibnamefont {Pan}},\ }\bibfield  {title} {\bibinfo
			{title} {Secure quantum key distribution with realistic devices},\
		}\href@noop {} {\bibfield  {journal} {\bibinfo  {journal} {Rev. Mod. Phys.}\
			}\textbf {\bibinfo {volume} {92}},\ \bibinfo {pages} {025002} (\bibinfo
			{year} {2020}{\natexlab{a}})}\BibitemShut {NoStop}%
		\bibitem [{\citenamefont {Portmann}\ and\ \citenamefont
			{Renner}(2022)}]{portmann2022security}%
		\BibitemOpen
		\bibfield  {author} {\bibinfo {author} {\bibfnamefont {C.}~\bibnamefont
				{Portmann}}\ and\ \bibinfo {author} {\bibfnamefont {R.}~\bibnamefont
				{Renner}},\ }\bibfield  {title} {\bibinfo {title} {Security in quantum
				cryptography},\ }\href@noop {} {\bibfield  {journal} {\bibinfo  {journal}
				{Rev. Mod. Phys.}\ }\textbf {\bibinfo {volume} {94}},\ \bibinfo {pages}
			{025008} (\bibinfo {year} {2022})}\BibitemShut {NoStop}%
		\bibitem [{\citenamefont {Grosshans}\ and\ \citenamefont
			{Grangier}(2002)}]{grosshans2002continuous}%
		\BibitemOpen
		\bibfield  {author} {\bibinfo {author} {\bibfnamefont {F.}~\bibnamefont
				{Grosshans}}\ and\ \bibinfo {author} {\bibfnamefont {P.}~\bibnamefont
				{Grangier}},\ }\bibfield  {title} {\bibinfo {title} {Continuous variable
				quantum cryptography using coherent states},\ }\href@noop {} {\bibfield
			{journal} {\bibinfo  {journal} {Phys. Rev. Lett.}\ }\textbf {\bibinfo
				{volume} {88}},\ \bibinfo {pages} {057902} (\bibinfo {year}
			{2002})}\BibitemShut {NoStop}%
		\bibitem [{\citenamefont {Zhang}\ \emph {et~al.}(2024)\citenamefont {Zhang},
			\citenamefont {Bian}, \citenamefont {Li}, \citenamefont {Yu},\ and\
			\citenamefont {Guo}}]{zhang2024continuous}%
		\BibitemOpen
		\bibfield  {author} {\bibinfo {author} {\bibfnamefont {Y.}~\bibnamefont
				{Zhang}}, \bibinfo {author} {\bibfnamefont {Y.}~\bibnamefont {Bian}},
			\bibinfo {author} {\bibfnamefont {Z.}~\bibnamefont {Li}}, \bibinfo {author}
			{\bibfnamefont {S.}~\bibnamefont {Yu}},\ and\ \bibinfo {author}
			{\bibfnamefont {H.}~\bibnamefont {Guo}},\ }\bibfield  {title} {\bibinfo
			{title} {Continuous-variable quantum key distribution system: Past, present,
				and future},\ }\href@noop {} {\bibfield  {journal} {\bibinfo  {journal}
				{Appl. Phys. Rev.}\ }\textbf {\bibinfo {volume} {11}},\ \bibinfo {pages}
			{011318} (\bibinfo {year} {2024})}\BibitemShut {NoStop}%
		\bibitem [{\citenamefont {Usenko}\ \emph {et~al.}(2025)\citenamefont {Usenko},
			\citenamefont {Ac{\'\i}n}, \citenamefont {All{\'e}aume}, \citenamefont
			{Andersen}, \citenamefont {Diamanti}, \citenamefont {Gehring}, \citenamefont
			{Hajomer}, \citenamefont {Kanitschar}, \citenamefont {Pacher}, \citenamefont
			{Pirandola} \emph {et~al.}}]{usenko2025continuous}%
		\BibitemOpen
		\bibfield  {author} {\bibinfo {author} {\bibfnamefont {V.~C.}\ \bibnamefont
				{Usenko}}, \bibinfo {author} {\bibfnamefont {A.}~\bibnamefont {Ac{\'\i}n}},
			\bibinfo {author} {\bibfnamefont {R.}~\bibnamefont {All{\'e}aume}}, \bibinfo
			{author} {\bibfnamefont {U.~L.}\ \bibnamefont {Andersen}}, \bibinfo {author}
			{\bibfnamefont {E.}~\bibnamefont {Diamanti}}, \bibinfo {author}
			{\bibfnamefont {T.}~\bibnamefont {Gehring}}, \bibinfo {author} {\bibfnamefont
				{A.~A.}\ \bibnamefont {Hajomer}}, \bibinfo {author} {\bibfnamefont
				{F.}~\bibnamefont {Kanitschar}}, \bibinfo {author} {\bibfnamefont
				{C.}~\bibnamefont {Pacher}}, \bibinfo {author} {\bibfnamefont
				{S.}~\bibnamefont {Pirandola}}, \emph {et~al.},\ }\bibfield  {title}
		{\bibinfo {title} {Continuous-variable quantum communication},\ }\href@noop
		{} {\bibfield  {journal} {\bibinfo  {journal} {arXiv:2501.12801}\ } (\bibinfo
			{year} {2025})}\BibitemShut {NoStop}%
		\bibitem [{\citenamefont {Pirandola}\ \emph {et~al.}(2017)\citenamefont
			{Pirandola}, \citenamefont {Laurenza}, \citenamefont {Ottaviani},\ and\
			\citenamefont {Banchi}}]{pirandola2017fundamental}%
		\BibitemOpen
		\bibfield  {author} {\bibinfo {author} {\bibfnamefont {S.}~\bibnamefont
				{Pirandola}}, \bibinfo {author} {\bibfnamefont {R.}~\bibnamefont {Laurenza}},
			\bibinfo {author} {\bibfnamefont {C.}~\bibnamefont {Ottaviani}},\ and\
			\bibinfo {author} {\bibfnamefont {L.}~\bibnamefont {Banchi}},\ }\bibfield
		{title} {\bibinfo {title} {Fundamental limits of repeaterless quantum
				communications},\ }\href@noop {} {\bibfield  {journal} {\bibinfo  {journal}
				{Nat. Commun.}\ }\textbf {\bibinfo {volume} {8}},\ \bibinfo {pages} {15043}
			(\bibinfo {year} {2017})}\BibitemShut {NoStop}%
		\bibitem [{\citenamefont {Lucamarini}\ \emph {et~al.}(2018)\citenamefont
			{Lucamarini}, \citenamefont {Yuan}, \citenamefont {Dynes},\ and\
			\citenamefont {Shields}}]{lucamarini2018overcoming}%
		\BibitemOpen
		\bibfield  {author} {\bibinfo {author} {\bibfnamefont {M.}~\bibnamefont
				{Lucamarini}}, \bibinfo {author} {\bibfnamefont {Z.~L.}\ \bibnamefont
				{Yuan}}, \bibinfo {author} {\bibfnamefont {J.~F.}\ \bibnamefont {Dynes}},\
			and\ \bibinfo {author} {\bibfnamefont {A.~J.}\ \bibnamefont {Shields}},\
		}\bibfield  {title} {\bibinfo {title} {Overcoming the rate--distance limit of
				quantum key distribution without quantum repeaters},\ }\href@noop {}
		{\bibfield  {journal} {\bibinfo  {journal} {Nature}\ }\textbf {\bibinfo
				{volume} {557}},\ \bibinfo {pages} {400} (\bibinfo {year}
			{2018})}\BibitemShut {NoStop}%
		\bibitem [{\citenamefont {Ma}\ \emph {et~al.}(2018)\citenamefont {Ma},
			\citenamefont {Zeng},\ and\ \citenamefont {Zhou}}]{ma2018phase}%
		\BibitemOpen
		\bibfield  {author} {\bibinfo {author} {\bibfnamefont {X.}~\bibnamefont
				{Ma}}, \bibinfo {author} {\bibfnamefont {P.}~\bibnamefont {Zeng}},\ and\
			\bibinfo {author} {\bibfnamefont {H.}~\bibnamefont {Zhou}},\ }\bibfield
		{title} {\bibinfo {title} {Phase-matching quantum key distribution},\
		}\href@noop {} {\bibfield  {journal} {\bibinfo  {journal} {Phys. Rev. X}\
			}\textbf {\bibinfo {volume} {8}},\ \bibinfo {pages} {031043} (\bibinfo {year}
			{2018})}\BibitemShut {NoStop}%
		\bibitem [{\citenamefont {Wang}\ \emph {et~al.}(2018)\citenamefont {Wang},
			\citenamefont {Yu},\ and\ \citenamefont {Hu}}]{wang2018twin}%
		\BibitemOpen
		\bibfield  {author} {\bibinfo {author} {\bibfnamefont {X.-B.}\ \bibnamefont
				{Wang}}, \bibinfo {author} {\bibfnamefont {Z.-W.}\ \bibnamefont {Yu}},\ and\
			\bibinfo {author} {\bibfnamefont {X.-L.}\ \bibnamefont {Hu}},\ }\bibfield
		{title} {\bibinfo {title} {Twin-field quantum key distribution with large
				misalignment error},\ }\href@noop {} {\bibfield  {journal} {\bibinfo
				{journal} {Phys. Rev. A}\ }\textbf {\bibinfo {volume} {98}},\ \bibinfo
			{pages} {062323} (\bibinfo {year} {2018})}\BibitemShut {NoStop}%
		\bibitem [{\citenamefont {Cui}\ \emph {et~al.}(2019)\citenamefont {Cui},
			\citenamefont {Yin}, \citenamefont {Wang}, \citenamefont {Chen},
			\citenamefont {Wang}, \citenamefont {Guo},\ and\ \citenamefont
			{Han}}]{cui2019twin}%
		\BibitemOpen
		\bibfield  {author} {\bibinfo {author} {\bibfnamefont {C.}~\bibnamefont
				{Cui}}, \bibinfo {author} {\bibfnamefont {Z.-Q.}\ \bibnamefont {Yin}},
			\bibinfo {author} {\bibfnamefont {R.}~\bibnamefont {Wang}}, \bibinfo {author}
			{\bibfnamefont {W.}~\bibnamefont {Chen}}, \bibinfo {author} {\bibfnamefont
				{S.}~\bibnamefont {Wang}}, \bibinfo {author} {\bibfnamefont {G.-C.}\
				\bibnamefont {Guo}},\ and\ \bibinfo {author} {\bibfnamefont {Z.-F.}\
				\bibnamefont {Han}},\ }\bibfield  {title} {\bibinfo {title} {Twin-field
				quantum key distribution without phase postselection},\ }\href@noop {}
		{\bibfield  {journal} {\bibinfo  {journal} {Phys. Rev. Appl.}\ }\textbf
			{\bibinfo {volume} {11}},\ \bibinfo {pages} {034053} (\bibinfo {year}
			{2019})}\BibitemShut {NoStop}%
		\bibitem [{\citenamefont {Curty}\ \emph {et~al.}(2019)\citenamefont {Curty},
			\citenamefont {Azuma},\ and\ \citenamefont {Lo}}]{curty2019simple}%
		\BibitemOpen
		\bibfield  {author} {\bibinfo {author} {\bibfnamefont {M.}~\bibnamefont
				{Curty}}, \bibinfo {author} {\bibfnamefont {K.}~\bibnamefont {Azuma}},\ and\
			\bibinfo {author} {\bibfnamefont {H.-K.}\ \bibnamefont {Lo}},\ }\bibfield
		{title} {\bibinfo {title} {Simple security proof of twin-field type quantum
				key distribution protocol},\ }\href@noop {} {\bibfield  {journal} {\bibinfo
				{journal} {npj Quantum Inf.}\ }\textbf {\bibinfo {volume} {5}},\ \bibinfo
			{pages} {64} (\bibinfo {year} {2019})}\BibitemShut {NoStop}%
		\bibitem [{\citenamefont {Yu}\ \emph {et~al.}(2019)\citenamefont {Yu},
			\citenamefont {Hu}, \citenamefont {Jiang}, \citenamefont {Xu},\ and\
			\citenamefont {Wang}}]{yu2019sending}%
		\BibitemOpen
		\bibfield  {author} {\bibinfo {author} {\bibfnamefont {Z.-W.}\ \bibnamefont
				{Yu}}, \bibinfo {author} {\bibfnamefont {X.-L.}\ \bibnamefont {Hu}}, \bibinfo
			{author} {\bibfnamefont {C.}~\bibnamefont {Jiang}}, \bibinfo {author}
			{\bibfnamefont {H.}~\bibnamefont {Xu}},\ and\ \bibinfo {author}
			{\bibfnamefont {X.-B.}\ \bibnamefont {Wang}},\ }\bibfield  {title} {\bibinfo
			{title} {Sending-or-not-sending twin-field quantum key distribution in
				practice},\ }\href@noop {} {\bibfield  {journal} {\bibinfo  {journal} {Sci.
					Rep.}\ }\textbf {\bibinfo {volume} {9}},\ \bibinfo {pages} {3080} (\bibinfo
			{year} {2019})}\BibitemShut {NoStop}%
		\bibitem [{\citenamefont {Hu}\ \emph {et~al.}(2019)\citenamefont {Hu},
			\citenamefont {Jiang}, \citenamefont {Yu},\ and\ \citenamefont
			{Wang}}]{hu2019sending}%
		\BibitemOpen
		\bibfield  {author} {\bibinfo {author} {\bibfnamefont {X.-L.}\ \bibnamefont
				{Hu}}, \bibinfo {author} {\bibfnamefont {C.}~\bibnamefont {Jiang}}, \bibinfo
			{author} {\bibfnamefont {Z.-W.}\ \bibnamefont {Yu}},\ and\ \bibinfo {author}
			{\bibfnamefont {X.-B.}\ \bibnamefont {Wang}},\ }\bibfield  {title} {\bibinfo
			{title} {Sending-or-not-sending twin-field protocol for quantum key
				distribution with asymmetric source parameters},\ }\href@noop {} {\bibfield
			{journal} {\bibinfo  {journal} {Phys. Rev. A}\ }\textbf {\bibinfo {volume}
				{100}},\ \bibinfo {pages} {062337} (\bibinfo {year} {2019})}\BibitemShut
		{NoStop}%
		\bibitem [{\citenamefont {Xu}\ \emph {et~al.}(2020{\natexlab{b}})\citenamefont
			{Xu}, \citenamefont {Yu}, \citenamefont {Jiang}, \citenamefont {Hu},\ and\
			\citenamefont {Wang}}]{xu2020sending}%
		\BibitemOpen
		\bibfield  {author} {\bibinfo {author} {\bibfnamefont {H.}~\bibnamefont
				{Xu}}, \bibinfo {author} {\bibfnamefont {Z.-W.}\ \bibnamefont {Yu}}, \bibinfo
			{author} {\bibfnamefont {C.}~\bibnamefont {Jiang}}, \bibinfo {author}
			{\bibfnamefont {X.-L.}\ \bibnamefont {Hu}},\ and\ \bibinfo {author}
			{\bibfnamefont {X.-B.}\ \bibnamefont {Wang}},\ }\bibfield  {title} {\bibinfo
			{title} {Sending-or-not-sending twin-field quantum key distribution: Breaking
				the direct transmission key rate},\ }\href@noop {} {\bibfield  {journal}
			{\bibinfo  {journal} {Phys. Rev. A}\ }\textbf {\bibinfo {volume} {101}},\
			\bibinfo {pages} {042330} (\bibinfo {year} {2020}{\natexlab{b}})}\BibitemShut
		{NoStop}%
		\bibitem [{\citenamefont {Curr{\'a}s-Lorenzo}\ \emph
			{et~al.}(2021)\citenamefont {Curr{\'a}s-Lorenzo}, \citenamefont {Navarrete},
			\citenamefont {Azuma}, \citenamefont {Kato}, \citenamefont {Curty},\ and\
			\citenamefont {Razavi}}]{curras2021tight}%
		\BibitemOpen
		\bibfield  {author} {\bibinfo {author} {\bibfnamefont {G.}~\bibnamefont
				{Curr{\'a}s-Lorenzo}}, \bibinfo {author} {\bibfnamefont {{\'A}.}~\bibnamefont
				{Navarrete}}, \bibinfo {author} {\bibfnamefont {K.}~\bibnamefont {Azuma}},
			\bibinfo {author} {\bibfnamefont {G.}~\bibnamefont {Kato}}, \bibinfo {author}
			{\bibfnamefont {M.}~\bibnamefont {Curty}},\ and\ \bibinfo {author}
			{\bibfnamefont {M.}~\bibnamefont {Razavi}},\ }\bibfield  {title} {\bibinfo
			{title} {Tight finite-key security for twin-field quantum key distribution},\
		}\href@noop {} {\bibfield  {journal} {\bibinfo  {journal} {npj Quantum Inf.}\
			}\textbf {\bibinfo {volume} {7}},\ \bibinfo {pages} {22} (\bibinfo {year}
			{2021})}\BibitemShut {NoStop}%
		\bibitem [{\citenamefont {Liu}\ \emph {et~al.}(2019)\citenamefont {Liu},
			\citenamefont {Yu}, \citenamefont {Zhang}, \citenamefont {Guan},
			\citenamefont {Chen}, \citenamefont {Zhang}, \citenamefont {Hu},
			\citenamefont {Li}, \citenamefont {Jiang}, \citenamefont {Lin} \emph
			{et~al.}}]{liu2019experimental}%
		\BibitemOpen
		\bibfield  {author} {\bibinfo {author} {\bibfnamefont {Y.}~\bibnamefont
				{Liu}}, \bibinfo {author} {\bibfnamefont {Z.-W.}\ \bibnamefont {Yu}},
			\bibinfo {author} {\bibfnamefont {W.}~\bibnamefont {Zhang}}, \bibinfo
			{author} {\bibfnamefont {J.-Y.}\ \bibnamefont {Guan}}, \bibinfo {author}
			{\bibfnamefont {J.-P.}\ \bibnamefont {Chen}}, \bibinfo {author}
			{\bibfnamefont {C.}~\bibnamefont {Zhang}}, \bibinfo {author} {\bibfnamefont
				{X.-L.}\ \bibnamefont {Hu}}, \bibinfo {author} {\bibfnamefont
				{H.}~\bibnamefont {Li}}, \bibinfo {author} {\bibfnamefont {C.}~\bibnamefont
				{Jiang}}, \bibinfo {author} {\bibfnamefont {J.}~\bibnamefont {Lin}}, \emph
			{et~al.},\ }\bibfield  {title} {\bibinfo {title} {Experimental twin-field
				quantum key distribution through sending or not sending},\ }\href@noop {}
		{\bibfield  {journal} {\bibinfo  {journal} {Phys. Rev. Lett.}\ }\textbf
			{\bibinfo {volume} {123}},\ \bibinfo {pages} {100505} (\bibinfo {year}
			{2019})}\BibitemShut {NoStop}%
		\bibitem [{\citenamefont {Chen}\ \emph {et~al.}(2020)\citenamefont {Chen},
			\citenamefont {Zhang}, \citenamefont {Liu}, \citenamefont {Jiang},
			\citenamefont {Zhang}, \citenamefont {Hu}, \citenamefont {Guan},
			\citenamefont {Yu}, \citenamefont {Xu}, \citenamefont {Lin} \emph
			{et~al.}}]{chen2020sending}%
		\BibitemOpen
		\bibfield  {author} {\bibinfo {author} {\bibfnamefont {J.-P.}\ \bibnamefont
				{Chen}}, \bibinfo {author} {\bibfnamefont {C.}~\bibnamefont {Zhang}},
			\bibinfo {author} {\bibfnamefont {Y.}~\bibnamefont {Liu}}, \bibinfo {author}
			{\bibfnamefont {C.}~\bibnamefont {Jiang}}, \bibinfo {author} {\bibfnamefont
				{W.}~\bibnamefont {Zhang}}, \bibinfo {author} {\bibfnamefont {X.-L.}\
				\bibnamefont {Hu}}, \bibinfo {author} {\bibfnamefont {J.-Y.}\ \bibnamefont
				{Guan}}, \bibinfo {author} {\bibfnamefont {Z.-W.}\ \bibnamefont {Yu}},
			\bibinfo {author} {\bibfnamefont {H.}~\bibnamefont {Xu}}, \bibinfo {author}
			{\bibfnamefont {J.}~\bibnamefont {Lin}}, \emph {et~al.},\ }\bibfield  {title}
		{\bibinfo {title} {Sending-or-not-sending with independent lasers: Secure
				twin-field quantum key distribution over 509 km},\ }\href@noop {} {\bibfield
			{journal} {\bibinfo  {journal} {Phys. Rev. Lett.}\ }\textbf {\bibinfo
				{volume} {124}},\ \bibinfo {pages} {070501} (\bibinfo {year}
			{2020})}\BibitemShut {NoStop}%
		\bibitem [{\citenamefont {Zhong}\ \emph {et~al.}(2021)\citenamefont {Zhong},
			\citenamefont {Wang}, \citenamefont {Qian},\ and\ \citenamefont
			{Lo}}]{zhong2021proof}%
		\BibitemOpen
		\bibfield  {author} {\bibinfo {author} {\bibfnamefont {X.}~\bibnamefont
				{Zhong}}, \bibinfo {author} {\bibfnamefont {W.}~\bibnamefont {Wang}},
			\bibinfo {author} {\bibfnamefont {L.}~\bibnamefont {Qian}},\ and\ \bibinfo
			{author} {\bibfnamefont {H.-K.}\ \bibnamefont {Lo}},\ }\bibfield  {title}
		{\bibinfo {title} {Proof-of-principle experimental demonstration of
				twin-field quantum key distribution over optical channels with asymmetric
				losses},\ }\href@noop {} {\bibfield  {journal} {\bibinfo  {journal} {npj
					Quantum Inf.}\ }\textbf {\bibinfo {volume} {7}},\ \bibinfo {pages} {8}
			(\bibinfo {year} {2021})}\BibitemShut {NoStop}%
		\bibitem [{\citenamefont {Chen}\ \emph {et~al.}(2021)\citenamefont {Chen},
			\citenamefont {Zhang}, \citenamefont {Liu}, \citenamefont {Jiang},
			\citenamefont {Zhang}, \citenamefont {Han}, \citenamefont {Ma}, \citenamefont
			{Hu}, \citenamefont {Li}, \citenamefont {Liu} \emph {et~al.}}]{chen2021twin}%
		\BibitemOpen
		\bibfield  {author} {\bibinfo {author} {\bibfnamefont {J.-P.}\ \bibnamefont
				{Chen}}, \bibinfo {author} {\bibfnamefont {C.}~\bibnamefont {Zhang}},
			\bibinfo {author} {\bibfnamefont {Y.}~\bibnamefont {Liu}}, \bibinfo {author}
			{\bibfnamefont {C.}~\bibnamefont {Jiang}}, \bibinfo {author} {\bibfnamefont
				{W.-J.}\ \bibnamefont {Zhang}}, \bibinfo {author} {\bibfnamefont {Z.-Y.}\
				\bibnamefont {Han}}, \bibinfo {author} {\bibfnamefont {S.-Z.}\ \bibnamefont
				{Ma}}, \bibinfo {author} {\bibfnamefont {X.-L.}\ \bibnamefont {Hu}}, \bibinfo
			{author} {\bibfnamefont {Y.-H.}\ \bibnamefont {Li}}, \bibinfo {author}
			{\bibfnamefont {H.}~\bibnamefont {Liu}}, \emph {et~al.},\ }\bibfield  {title}
		{\bibinfo {title} {Twin-field quantum key distribution over a 511 km optical
				fibre linking two distant metropolitan areas},\ }\href@noop {} {\bibfield
			{journal} {\bibinfo  {journal} {Nat. Photonics}\ }\textbf {\bibinfo {volume}
				{15}},\ \bibinfo {pages} {570} (\bibinfo {year} {2021})}\BibitemShut
		{NoStop}%
		\bibitem [{\citenamefont {Liu}\ \emph {et~al.}(2021)\citenamefont {Liu},
			\citenamefont {Jiang}, \citenamefont {Zhu}, \citenamefont {Zou},
			\citenamefont {Yu}, \citenamefont {Hu}, \citenamefont {Xu}, \citenamefont
			{Ma}, \citenamefont {Han}, \citenamefont {Chen} \emph
			{et~al.}}]{liu2021field}%
		\BibitemOpen
		\bibfield  {author} {\bibinfo {author} {\bibfnamefont {H.}~\bibnamefont
				{Liu}}, \bibinfo {author} {\bibfnamefont {C.}~\bibnamefont {Jiang}}, \bibinfo
			{author} {\bibfnamefont {H.-T.}\ \bibnamefont {Zhu}}, \bibinfo {author}
			{\bibfnamefont {M.}~\bibnamefont {Zou}}, \bibinfo {author} {\bibfnamefont
				{Z.-W.}\ \bibnamefont {Yu}}, \bibinfo {author} {\bibfnamefont {X.-L.}\
				\bibnamefont {Hu}}, \bibinfo {author} {\bibfnamefont {H.}~\bibnamefont {Xu}},
			\bibinfo {author} {\bibfnamefont {S.}~\bibnamefont {Ma}}, \bibinfo {author}
			{\bibfnamefont {Z.}~\bibnamefont {Han}}, \bibinfo {author} {\bibfnamefont
				{J.-P.}\ \bibnamefont {Chen}}, \emph {et~al.},\ }\bibfield  {title} {\bibinfo
			{title} {Field test of twin-field quantum key distribution through
				sending-or-not-sending over 428 km},\ }\href@noop {} {\bibfield  {journal}
			{\bibinfo  {journal} {Phys. Rev. Lett.}\ }\textbf {\bibinfo {volume} {126}},\
			\bibinfo {pages} {250502} (\bibinfo {year} {2021})}\BibitemShut {NoStop}%
		\bibitem [{\citenamefont {Clivati}\ \emph {et~al.}(2022)\citenamefont
			{Clivati}, \citenamefont {Meda}, \citenamefont {Donadello}, \citenamefont
			{Virz{\`\i}}, \citenamefont {Genovese}, \citenamefont {Levi}, \citenamefont
			{Mura}, \citenamefont {Pittaluga}, \citenamefont {Yuan}, \citenamefont
			{Shields} \emph {et~al.}}]{clivati2022coherent}%
		\BibitemOpen
		\bibfield  {author} {\bibinfo {author} {\bibfnamefont {C.}~\bibnamefont
				{Clivati}}, \bibinfo {author} {\bibfnamefont {A.}~\bibnamefont {Meda}},
			\bibinfo {author} {\bibfnamefont {S.}~\bibnamefont {Donadello}}, \bibinfo
			{author} {\bibfnamefont {S.}~\bibnamefont {Virz{\`\i}}}, \bibinfo {author}
			{\bibfnamefont {M.}~\bibnamefont {Genovese}}, \bibinfo {author}
			{\bibfnamefont {F.}~\bibnamefont {Levi}}, \bibinfo {author} {\bibfnamefont
				{A.}~\bibnamefont {Mura}}, \bibinfo {author} {\bibfnamefont {M.}~\bibnamefont
				{Pittaluga}}, \bibinfo {author} {\bibfnamefont {Z.}~\bibnamefont {Yuan}},
			\bibinfo {author} {\bibfnamefont {A.~J.}\ \bibnamefont {Shields}}, \emph
			{et~al.},\ }\bibfield  {title} {\bibinfo {title} {Coherent phase transfer for
				real-world twin-field quantum key distribution},\ }\href@noop {} {\bibfield
			{journal} {\bibinfo  {journal} {Nat. Commun.}\ }\textbf {\bibinfo {volume}
				{13}},\ \bibinfo {pages} {157} (\bibinfo {year} {2022})}\BibitemShut
		{NoStop}%
		\bibitem [{\citenamefont {Wang}\ \emph {et~al.}(2022)\citenamefont {Wang},
			\citenamefont {Yin}, \citenamefont {He}, \citenamefont {Chen}, \citenamefont
			{Wang}, \citenamefont {Ye}, \citenamefont {Zhou}, \citenamefont {Fan-Yuan},
			\citenamefont {Wang}, \citenamefont {Chen} \emph {et~al.}}]{wang2022twin}%
		\BibitemOpen
		\bibfield  {author} {\bibinfo {author} {\bibfnamefont {S.}~\bibnamefont
				{Wang}}, \bibinfo {author} {\bibfnamefont {Z.-Q.}\ \bibnamefont {Yin}},
			\bibinfo {author} {\bibfnamefont {D.-Y.}\ \bibnamefont {He}}, \bibinfo
			{author} {\bibfnamefont {W.}~\bibnamefont {Chen}}, \bibinfo {author}
			{\bibfnamefont {R.-Q.}\ \bibnamefont {Wang}}, \bibinfo {author}
			{\bibfnamefont {P.}~\bibnamefont {Ye}}, \bibinfo {author} {\bibfnamefont
				{Y.}~\bibnamefont {Zhou}}, \bibinfo {author} {\bibfnamefont {G.-J.}\
				\bibnamefont {Fan-Yuan}}, \bibinfo {author} {\bibfnamefont {F.-X.}\
				\bibnamefont {Wang}}, \bibinfo {author} {\bibfnamefont {W.}~\bibnamefont
				{Chen}}, \emph {et~al.},\ }\bibfield  {title} {\bibinfo {title} {Twin-field
				quantum key distribution over 830-km fibre},\ }\href@noop {} {\bibfield
			{journal} {\bibinfo  {journal} {Nat. Photonics}\ }\textbf {\bibinfo {volume}
				{16}},\ \bibinfo {pages} {154} (\bibinfo {year} {2022})}\BibitemShut
		{NoStop}%
		\bibitem [{\citenamefont {Li}\ \emph {et~al.}(2023)\citenamefont {Li},
			\citenamefont {Zhang}, \citenamefont {Lu}, \citenamefont {Li}, \citenamefont
			{Jiang}, \citenamefont {Liu}, \citenamefont {Huang}, \citenamefont {Li},
			\citenamefont {Wang}, \citenamefont {Wang} \emph {et~al.}}]{li2023twin}%
		\BibitemOpen
		\bibfield  {author} {\bibinfo {author} {\bibfnamefont {W.}~\bibnamefont
				{Li}}, \bibinfo {author} {\bibfnamefont {L.}~\bibnamefont {Zhang}}, \bibinfo
			{author} {\bibfnamefont {Y.}~\bibnamefont {Lu}}, \bibinfo {author}
			{\bibfnamefont {Z.-P.}\ \bibnamefont {Li}}, \bibinfo {author} {\bibfnamefont
				{C.}~\bibnamefont {Jiang}}, \bibinfo {author} {\bibfnamefont
				{Y.}~\bibnamefont {Liu}}, \bibinfo {author} {\bibfnamefont {J.}~\bibnamefont
				{Huang}}, \bibinfo {author} {\bibfnamefont {H.}~\bibnamefont {Li}}, \bibinfo
			{author} {\bibfnamefont {Z.}~\bibnamefont {Wang}}, \bibinfo {author}
			{\bibfnamefont {X.-B.}\ \bibnamefont {Wang}}, \emph {et~al.},\ }\bibfield
		{title} {\bibinfo {title} {Twin-field quantum key distribution without phase
				locking},\ }\href@noop {} {\bibfield  {journal} {\bibinfo  {journal} {Phys.
					Rev. Lett.}\ }\textbf {\bibinfo {volume} {130}},\ \bibinfo {pages} {250802}
			(\bibinfo {year} {2023})}\BibitemShut {NoStop}%
		\bibitem [{\citenamefont {Zhou}\ \emph {et~al.}(2023)\citenamefont {Zhou},
			\citenamefont {Lin}, \citenamefont {Jing},\ and\ \citenamefont
			{Yuan}}]{zhou2023twin}%
		\BibitemOpen
		\bibfield  {author} {\bibinfo {author} {\bibfnamefont {L.}~\bibnamefont
				{Zhou}}, \bibinfo {author} {\bibfnamefont {J.}~\bibnamefont {Lin}}, \bibinfo
			{author} {\bibfnamefont {Y.}~\bibnamefont {Jing}},\ and\ \bibinfo {author}
			{\bibfnamefont {Z.}~\bibnamefont {Yuan}},\ }\bibfield  {title} {\bibinfo
			{title} {Twin-field quantum key distribution without optical frequency
				dissemination},\ }\href@noop {} {\bibfield  {journal} {\bibinfo  {journal}
				{Nat. Commun.}\ }\textbf {\bibinfo {volume} {14}},\ \bibinfo {pages} {928}
			(\bibinfo {year} {2023})}\BibitemShut {NoStop}%
		\bibitem [{\citenamefont {Liu}\ \emph {et~al.}(2023)\citenamefont {Liu},
			\citenamefont {Zhang}, \citenamefont {Jiang}, \citenamefont {Chen},
			\citenamefont {Zhang}, \citenamefont {Pan}, \citenamefont {Ma}, \citenamefont
			{Dong}, \citenamefont {Xiong}, \citenamefont {Zhang} \emph
			{et~al.}}]{liu2023experimental}%
		\BibitemOpen
		\bibfield  {author} {\bibinfo {author} {\bibfnamefont {Y.}~\bibnamefont
				{Liu}}, \bibinfo {author} {\bibfnamefont {W.-J.}\ \bibnamefont {Zhang}},
			\bibinfo {author} {\bibfnamefont {C.}~\bibnamefont {Jiang}}, \bibinfo
			{author} {\bibfnamefont {J.-P.}\ \bibnamefont {Chen}}, \bibinfo {author}
			{\bibfnamefont {C.}~\bibnamefont {Zhang}}, \bibinfo {author} {\bibfnamefont
				{W.-X.}\ \bibnamefont {Pan}}, \bibinfo {author} {\bibfnamefont
				{D.}~\bibnamefont {Ma}}, \bibinfo {author} {\bibfnamefont {H.}~\bibnamefont
				{Dong}}, \bibinfo {author} {\bibfnamefont {J.-M.}\ \bibnamefont {Xiong}},
			\bibinfo {author} {\bibfnamefont {C.-J.}\ \bibnamefont {Zhang}}, \emph
			{et~al.},\ }\bibfield  {title} {\bibinfo {title} {Experimental twin-field
				quantum key distribution over 1000 km fiber distance},\ }\href@noop {}
		{\bibfield  {journal} {\bibinfo  {journal} {Phys. Rev. Lett.}\ }\textbf
			{\bibinfo {volume} {130}},\ \bibinfo {pages} {210801} (\bibinfo {year}
			{2023})}\BibitemShut {NoStop}%
		\bibitem [{\citenamefont {Du}\ \emph {et~al.}(2024)\citenamefont {Du},
			\citenamefont {Paraiso}, \citenamefont {Pittaluga}, \citenamefont {Lo},
			\citenamefont {Dolphin},\ and\ \citenamefont {Shields}}]{du2024twin}%
		\BibitemOpen
		\bibfield  {author} {\bibinfo {author} {\bibfnamefont {H.}~\bibnamefont
				{Du}}, \bibinfo {author} {\bibfnamefont {T.~K.}\ \bibnamefont {Paraiso}},
			\bibinfo {author} {\bibfnamefont {M.}~\bibnamefont {Pittaluga}}, \bibinfo
			{author} {\bibfnamefont {Y.~S.}\ \bibnamefont {Lo}}, \bibinfo {author}
			{\bibfnamefont {J.~A.}\ \bibnamefont {Dolphin}},\ and\ \bibinfo {author}
			{\bibfnamefont {A.~J.}\ \bibnamefont {Shields}},\ }\bibfield  {title}
		{\bibinfo {title} {Twin-field quantum key distribution with optical injection
				locking and phase encoding on-chip},\ }\href@noop {} {\bibfield  {journal}
			{\bibinfo  {journal} {Optica}\ }\textbf {\bibinfo {volume} {11}},\ \bibinfo
			{pages} {1385} (\bibinfo {year} {2024})}\BibitemShut {NoStop}%
		\bibitem [{\citenamefont {Zheng}\ \emph {et~al.}(2026)\citenamefont {Zheng},
			\citenamefont {Wang}, \citenamefont {Jia}, \citenamefont {Huang},
			\citenamefont {Yuan}, \citenamefont {Zhai}, \citenamefont {Dai},
			\citenamefont {Shi}, \citenamefont {Zhang}, \citenamefont {Zhang} \emph
			{et~al.}}]{zheng2026large}%
		\BibitemOpen
		\bibfield  {author} {\bibinfo {author} {\bibfnamefont {Y.}~\bibnamefont
				{Zheng}}, \bibinfo {author} {\bibfnamefont {H.}~\bibnamefont {Wang}},
			\bibinfo {author} {\bibfnamefont {X.}~\bibnamefont {Jia}}, \bibinfo {author}
			{\bibfnamefont {J.}~\bibnamefont {Huang}}, \bibinfo {author} {\bibfnamefont
				{H.}~\bibnamefont {Yuan}}, \bibinfo {author} {\bibfnamefont {C.}~\bibnamefont
				{Zhai}}, \bibinfo {author} {\bibfnamefont {J.}~\bibnamefont {Dai}}, \bibinfo
			{author} {\bibfnamefont {J.}~\bibnamefont {Shi}}, \bibinfo {author}
			{\bibfnamefont {L.}~\bibnamefont {Zhang}}, \bibinfo {author} {\bibfnamefont
				{X.}~\bibnamefont {Zhang}}, \emph {et~al.},\ }\bibfield  {title} {\bibinfo
			{title} {Large-scale quantum communication networks with integrated
				photonics},\ }\href@noop {} {\bibfield  {journal} {\bibinfo  {journal}
				{Nature}\ }\textbf {\bibinfo {volume} {651}},\ \bibinfo {pages} {68}
			(\bibinfo {year} {2026})}\BibitemShut {NoStop}%
		\bibitem [{\citenamefont {Li}\ \emph {et~al.}(2026)\citenamefont {Li},
			\citenamefont {Zeng}, \citenamefont {Wang}, \citenamefont {Jiang},
			\citenamefont {Lin}, \citenamefont {Fu}, \citenamefont {Zheng}, \citenamefont
			{Chen}, \citenamefont {Lin}, \citenamefont {Li} \emph {et~al.}}]{li2026free}%
		\BibitemOpen
		\bibfield  {author} {\bibinfo {author} {\bibfnamefont {Y.-H.}\ \bibnamefont
				{Li}}, \bibinfo {author} {\bibfnamefont {T.}~\bibnamefont {Zeng}}, \bibinfo
			{author} {\bibfnamefont {M.-Y.}\ \bibnamefont {Wang}}, \bibinfo {author}
			{\bibfnamefont {C.}~\bibnamefont {Jiang}}, \bibinfo {author} {\bibfnamefont
				{J.}~\bibnamefont {Lin}}, \bibinfo {author} {\bibfnamefont {H.-B.}\
				\bibnamefont {Fu}}, \bibinfo {author} {\bibfnamefont {X.-Y.}\ \bibnamefont
				{Zheng}}, \bibinfo {author} {\bibfnamefont {J.-P.}\ \bibnamefont {Chen}},
			\bibinfo {author} {\bibfnamefont {Z.-S.}\ \bibnamefont {Lin}}, \bibinfo
			{author} {\bibfnamefont {C.-L.}\ \bibnamefont {Li}}, \emph {et~al.},\
		}\bibfield  {title} {\bibinfo {title} {Free-space twin-field quantum key
				distribution},\ }\href@noop {} {\bibfield  {journal} {\bibinfo  {journal}
				{Nat. Photonics}\ ,\ \bibinfo {pages} {1}} (\bibinfo {year}
			{2026})}\BibitemShut {NoStop}%
		\bibitem [{\citenamefont {Yuan}\ \emph {et~al.}(2026)\citenamefont {Yuan},
			\citenamefont {Lin}, \citenamefont {Shi}, \citenamefont {Zhou}, \citenamefont
			{Liao}, \citenamefont {Yan}, \citenamefont {Shi}, \citenamefont {Fan},
			\citenamefont {Xu},\ and\ \citenamefont {Yuan}}]{yuan2026twin}%
		\BibitemOpen
		\bibfield  {author} {\bibinfo {author} {\bibfnamefont {H.}~\bibnamefont
				{Yuan}}, \bibinfo {author} {\bibfnamefont {J.}~\bibnamefont {Lin}}, \bibinfo
			{author} {\bibfnamefont {W.}~\bibnamefont {Shi}}, \bibinfo {author}
			{\bibfnamefont {L.}~\bibnamefont {Zhou}}, \bibinfo {author} {\bibfnamefont
				{Z.}~\bibnamefont {Liao}}, \bibinfo {author} {\bibfnamefont {Z.}~\bibnamefont
				{Yan}}, \bibinfo {author} {\bibfnamefont {T.}~\bibnamefont {Shi}}, \bibinfo
			{author} {\bibfnamefont {Y.}~\bibnamefont {Fan}}, \bibinfo {author}
			{\bibfnamefont {H.}~\bibnamefont {Xu}},\ and\ \bibinfo {author}
			{\bibfnamefont {Z.}~\bibnamefont {Yuan}},\ }\bibfield  {title} {\bibinfo
			{title} {Twin-field quantum key distribution with dual-band integrated
				photonic chips},\ }\href@noop {} {\bibfield  {journal} {\bibinfo  {journal}
				{Optica}\ }\textbf {\bibinfo {volume} {13}},\ \bibinfo {pages} {2430}
			(\bibinfo {year} {2026})}\BibitemShut {NoStop}%
		\bibitem [{\citenamefont {Ishihara}\ \emph {et~al.}(2026)\citenamefont
			{Ishihara}, \citenamefont {Tanji}, \citenamefont {Roga}, \citenamefont
			{Neergaard-Nielsen}, \citenamefont {Andersen},\ and\ \citenamefont
			{Takeoka}}]{ishihara2026digital}%
		\BibitemOpen
		\bibfield  {author} {\bibinfo {author} {\bibfnamefont {M.}~\bibnamefont
				{Ishihara}}, \bibinfo {author} {\bibfnamefont {K.}~\bibnamefont {Tanji}},
			\bibinfo {author} {\bibfnamefont {W.}~\bibnamefont {Roga}}, \bibinfo {author}
			{\bibfnamefont {J.~S.}\ \bibnamefont {Neergaard-Nielsen}}, \bibinfo {author}
			{\bibfnamefont {U.~L.}\ \bibnamefont {Andersen}},\ and\ \bibinfo {author}
			{\bibfnamefont {M.}~\bibnamefont {Takeoka}},\ }\bibfield  {title} {\bibinfo
			{title} {Digital coherent twin-field quantum key distribution with
				gaussian-modulated coherent states},\ }\href@noop {} {\bibfield  {journal}
			{\bibinfo  {journal} {arXiv:2611.17970}\ } (\bibinfo {year}
			{2026})}\BibitemShut {NoStop}%
		
		\bibitem [{\citenamefont {Coles}\ \emph {et~al.}(2016)\citenamefont {Coles},
			\citenamefont {Metodiev},\ and\ \citenamefont
			{L{\"u}tkenhaus}}]{coles2016numerical}%
		\BibitemOpen
		\bibfield  {author} {\bibinfo {author} {\bibfnamefont {P.~J.}\ \bibnamefont
				{Coles}}, \bibinfo {author} {\bibfnamefont {E.~M.}\ \bibnamefont
				{Metodiev}},\ and\ \bibinfo {author} {\bibfnamefont {N.}~\bibnamefont
				{L{\"u}tkenhaus}},\ }\bibfield  {title} {\bibinfo {title} {Numerical approach
				for unstructured quantum key distribution},\ }\href@noop {} {\bibfield
			{journal} {\bibinfo  {journal} {Nat. Commun.}\ }\textbf {\bibinfo {volume}
				{7}},\ \bibinfo {pages} {11712} (\bibinfo {year} {2016})}\BibitemShut
		{NoStop}%
		\bibitem [{\citenamefont {Lin}\ \emph {et~al.}(2019)\citenamefont {Lin},
			\citenamefont {Upadhyaya},\ and\ \citenamefont {L{\"u}tkenhaus}}]{lin2019}%
		\BibitemOpen
		\bibfield  {author} {\bibinfo {author} {\bibfnamefont {J.}~\bibnamefont
				{Lin}}, \bibinfo {author} {\bibfnamefont {T.}~\bibnamefont {Upadhyaya}},\
			and\ \bibinfo {author} {\bibfnamefont {N.}~\bibnamefont {L{\"u}tkenhaus}},\
		}\bibfield  {title} {\bibinfo {title} {Asymptotic security analysis of
				discrete-modulated continuous-variable quantum key distribution},\
		}\href@noop {} {\bibfield  {journal} {\bibinfo  {journal} {Phys. Rev. X}\
			}\textbf {\bibinfo {volume} {9}},\ \bibinfo {pages} {041064} (\bibinfo {year}
			{2019})}\BibitemShut {NoStop}%
		\bibitem [{\citenamefont {Upadhyaya}\ \emph {et~al.}(2021)\citenamefont
			{Upadhyaya}, \citenamefont {van Himbeeck}, \citenamefont {Lin},\ and\
			\citenamefont {L{\"u}tkenhaus}}]{upadhyaya2021dimension}%
		\BibitemOpen
		\bibfield  {author} {\bibinfo {author} {\bibfnamefont {T.}~\bibnamefont
				{Upadhyaya}}, \bibinfo {author} {\bibfnamefont {T.}~\bibnamefont {van
					Himbeeck}}, \bibinfo {author} {\bibfnamefont {J.}~\bibnamefont {Lin}},\ and\
			\bibinfo {author} {\bibfnamefont {N.}~\bibnamefont {L{\"u}tkenhaus}},\
		}\bibfield  {title} {\bibinfo {title} {Dimension reduction in quantum key
				distribution for continuous-and discrete-variable protocols},\ }\href@noop {}
		{\bibfield  {journal} {\bibinfo  {journal} {PRX Quantum}\ }\textbf {\bibinfo
				{volume} {2}},\ \bibinfo {pages} {020325} (\bibinfo {year}
			{2021})}\BibitemShut {NoStop}%
		\bibitem [{\citenamefont {Kanitschar}\ \emph {et~al.}(2023)\citenamefont
			{Kanitschar}, \citenamefont {George}, \citenamefont {Lin}, \citenamefont
			{Upadhyaya},\ and\ \citenamefont {L{\"u}tkenhaus}}]{kanitschar2023finite}%
		\BibitemOpen
		\bibfield  {author} {\bibinfo {author} {\bibfnamefont {F.}~\bibnamefont
				{Kanitschar}}, \bibinfo {author} {\bibfnamefont {I.}~\bibnamefont {George}},
			\bibinfo {author} {\bibfnamefont {J.}~\bibnamefont {Lin}}, \bibinfo {author}
			{\bibfnamefont {T.}~\bibnamefont {Upadhyaya}},\ and\ \bibinfo {author}
			{\bibfnamefont {N.}~\bibnamefont {L{\"u}tkenhaus}},\ }\bibfield  {title}
		{\bibinfo {title} {Finite-size security for discrete-modulated
				continuous-variable quantum key distribution protocols},\ }\href@noop {}
		{\bibfield  {journal} {\bibinfo  {journal} {PRX Quantum}\ }\textbf {\bibinfo
				{volume} {4}},\ \bibinfo {pages} {040306} (\bibinfo {year}
			{2023})}\BibitemShut {NoStop}%
		\bibitem [{\citenamefont {Winick}\ \emph {et~al.}(2018)\citenamefont {Winick},
			\citenamefont {L{\"u}tkenhaus},\ and\ \citenamefont
			{Coles}}]{winick2018reliable}%
		\BibitemOpen
		\bibfield  {author} {\bibinfo {author} {\bibfnamefont {A.}~\bibnamefont
				{Winick}}, \bibinfo {author} {\bibfnamefont {N.}~\bibnamefont
				{L{\"u}tkenhaus}},\ and\ \bibinfo {author} {\bibfnamefont {P.~J.}\
				\bibnamefont {Coles}},\ }\bibfield  {title} {\bibinfo {title} {Reliable
				numerical key rates for quantum key distribution},\ }\href@noop {} {\bibfield
			{journal} {\bibinfo  {journal} {Quantum}\ }\textbf {\bibinfo {volume} {2}},\
			\bibinfo {pages} {77} (\bibinfo {year} {2018})}\BibitemShut {NoStop}%
		\bibitem [{\citenamefont {Devetak}\ and\ \citenamefont
			{Winter}(2005)}]{devetak2005distillation}%
		\BibitemOpen
		\bibfield  {author} {\bibinfo {author} {\bibfnamefont {I.}~\bibnamefont
				{Devetak}}\ and\ \bibinfo {author} {\bibfnamefont {A.}~\bibnamefont
				{Winter}},\ }\bibfield  {title} {\bibinfo {title} {Distillation of secret key
				and entanglement from quantum states},\ }\href@noop {} {\bibfield  {journal}
			{\bibinfo  {journal} {Proc. R. Soc. A}\ }\textbf {\bibinfo {volume} {461}},\
			\bibinfo {pages} {207} (\bibinfo {year} {2005})}\BibitemShut {NoStop}%
		\bibitem [{\citenamefont {Renner}(2008)}]{renner2008security}%
		\BibitemOpen
		\bibfield  {author} {\bibinfo {author} {\bibfnamefont {R.}~\bibnamefont
				{Renner}},\ }\bibfield  {title} {\bibinfo {title} {Security of quantum key
				distribution},\ }\href@noop {} {\bibfield  {journal} {\bibinfo  {journal}
				{Int. J. Quantum Inf.}\ }\textbf {\bibinfo {volume} {6}},\ \bibinfo {pages}
			{1} (\bibinfo {year} {2008})}\BibitemShut {NoStop}%
		\bibitem [{\citenamefont {Dupuis}\ \emph {et~al.}(2020)\citenamefont {Dupuis},
			\citenamefont {Fawzi},\ and\ \citenamefont {Renner}}]{dupuis2020entropy}%
		\BibitemOpen
		\bibfield  {author} {\bibinfo {author} {\bibfnamefont {F.}~\bibnamefont
				{Dupuis}}, \bibinfo {author} {\bibfnamefont {O.}~\bibnamefont {Fawzi}},\ and\
			\bibinfo {author} {\bibfnamefont {R.}~\bibnamefont {Renner}},\ }\bibfield
		{title} {\bibinfo {title} {Entropy accumulation},\ }\href@noop {} {\bibfield
			{journal} {\bibinfo  {journal} {Commun. in Math. Phys.}\ }\textbf {\bibinfo
				{volume} {379}},\ \bibinfo {pages} {867} (\bibinfo {year}
			{2020})}\BibitemShut {NoStop}%
		\bibitem [{\citenamefont {Arqand}\ and\ \citenamefont
			{Tan}(2026)}]{arqand2026marginal}%
		\BibitemOpen
		\bibfield  {author} {\bibinfo {author} {\bibfnamefont {A.}~\bibnamefont
				{Arqand}}\ and\ \bibinfo {author} {\bibfnamefont {E.~Y.-Z.}\ \bibnamefont
				{Tan}},\ }\bibfield  {title} {\bibinfo {title} {Marginal-constrained entropy
				accumulation theorem},\ }\href@noop {} {\bibfield  {journal} {\bibinfo
				{journal} {Quantum}\ }\textbf {\bibinfo {volume} {10}},\ \bibinfo {pages}
			{2273} (\bibinfo {year} {2026})}\BibitemShut {NoStop}%
		\bibitem [{\citenamefont {Navarro}\ \emph {et~al.}(2026)\citenamefont
			{Navarro}, \citenamefont {Ac{\'\i}n},\ and\ \citenamefont
			{Pascual-Garc{\'\i}a}}]{navarro2026effective}%
		\BibitemOpen
		\bibfield  {author} {\bibinfo {author} {\bibfnamefont {M.}~\bibnamefont
				{Navarro}}, \bibinfo {author} {\bibfnamefont {A.}~\bibnamefont {Ac{\'\i}n}},\
			and\ \bibinfo {author} {\bibfnamefont {C.}~\bibnamefont
				{Pascual-Garc{\'\i}a}},\ }\bibfield  {title} {\bibinfo {title} {Effective
				discrete-modulated continuous variable qkd under general attacks},\
		}\href@noop {} {\bibfield  {journal} {\bibinfo  {journal} {arXiv:2606.20346}\
			} (\bibinfo {year} {2026})}\BibitemShut {NoStop}%
		\bibitem [{\citenamefont {Kamin}\ \emph {et~al.}(2026)\citenamefont {Kamin},
			\citenamefont {George}, \citenamefont {Burniston},\ and\ \citenamefont
			{Kanitschar}}]{kamin2026unconditional}%
		\BibitemOpen
		\bibfield  {author} {\bibinfo {author} {\bibfnamefont {L.}~\bibnamefont
				{Kamin}}, \bibinfo {author} {\bibfnamefont {I.}~\bibnamefont {George}},
			\bibinfo {author} {\bibfnamefont {J.}~\bibnamefont {Burniston}},\ and\
			\bibinfo {author} {\bibfnamefont {F.}~\bibnamefont {Kanitschar}},\ }\bibfield
		{title} {\bibinfo {title} {Unconditional security of discrete-modulated
				cv-qkd from infinite-dimensional meat},\ }\href@noop {} {\bibfield  {journal}
			{\bibinfo  {journal} {arXiv:2609.16105}\ } (\bibinfo {year}
			{2026})}\BibitemShut {NoStop}%
	\end{thebibliography}
\end{document}